\documentclass[
  aps,
  prl,
  twocolumn,
  reprint,              superscriptaddress,   nofootinbib,
  longbibliography      ]{revtex4-2}

\usepackage{graphicx}
\usepackage{amsmath,amssymb}
\usepackage{bm}                    \usepackage[table,dvipsnames]{xcolor}       \usepackage{booktabs}
\usepackage[colorlinks=true, linkcolor=blue, citecolor=blue, urlcolor=blue]{hyperref}
\usepackage{xspace}
\usepackage{algpseudocode}

\newcommand{\dingo}{DINGO\xspace}
\newcommand{\dingou}{DINGO-Unchained\xspace}
\newcommand{\dingot}{DINGO-T1\xspace}
\newcommand{\like}{\mathcal{L}}
\newcommand{\thint}{\theta_\mathrm{int}}   \newcommand{\thext}{\theta_\mathrm{ext}}     \newcommand{\qint}{q_\mathrm{int}}   \newcommand{\qext}{q_\mathrm{ext}}   \definecolor{cout}{HTML}{2A6FDB}  \definecolor{cin}{HTML}{E8892B}   \definecolor{cwf}{HTML}{C0392B}   
\newcommand{\uisstrut}{\vrule height 9.5pt depth 4.5pt width 0pt}
\newcounter{uisline}
\newcommand{\uisline}[2]{\par\noindent\stepcounter{uisline}\hbox to \columnwidth{\uisstrut\hbox to 1.3em{\hfil\scriptsize\theuisline:\hskip 0.3em}$#1$\hfill\textit{#2}}}
\newcommand{\uisgap}{\par\vskip 1pt}
\newcommand{\uisinput}[1]{\par\noindent\hbox to \columnwidth{\uisstrut\textbf{Input:}\hskip 0.4em #1\hfill}}

\newcommand{\panellabel}[2]{{\sffamily\fontsize{7}{8}\selectfont\textbf{(#1)}\hspace{0.5em}#2}}
\newcommand{\panel}[2]{\sbox0{#2}\usebox0\llap{\raisebox{\dimexpr\ht0-\height}{\makebox[\wd0][l]{\panellabel{#1}{}}}}}

\newcommand{\affELLIS}{ELLIS Institute T\"ubingen, Maria-von-Linden-Straße 2, 72076 T\"ubingen, Germany}
\newcommand{\affMPIIS}{Max Planck Institute for Intelligent Systems, Max-Planck-Ring 4, 72076 T\"ubingen, Germany}
\newcommand{\affTueAI}{Tübingen AI Center, Tübingen, Germany}
\newcommand{\affNottingham}{School of Mathematical Sciences, University of Nottingham, University Park, Nottingham NG7 2RD, United Kingdom}
\newcommand{\affAEI}{Max Planck Institute for Gravitational Physics (Albert Einstein Institute), Am M\"uhlenberg 1, 14476 Potsdam, Germany}
\newcommand{\affUMD}{Department of Physics, University of Maryland, College Park, MD 20742, USA}
\newcommand{\affURIPhysics}{Department of Physics, East Hall, University of Rhode Island, Kingston, RI 02881, USA}
\newcommand{\affURICCR}{Institute for AI and Computational Research, Carothers Library, University of Rhode Island, Kingston, RI 02881, USA}
\newcommand{\affMLS}{Machine Learning in Science \& University of T\"ubingen, 72076 T\"ubingen, Germany}
\newcommand{\affTUM}{Technical University of Munich, Boltzmannstraße 15, 85748 Garching, Germany}
\newcommand{\affMCML}{Munich Center for Machine Learning, Mottlstraße 1, 80804 Munich, Germany}

\begin{document}

\title{Robust neural inference for gravitational waves through test-time adaptation}

\author{Maximilian Dax}
\affiliation{\affELLIS}
\affiliation{\affMPIIS}
\affiliation{\affTueAI}

\author{Stephen R. Green}
\affiliation{\affNottingham}

\author{Annalena Kofler}
\affiliation{\affMPIIS}
\affiliation{\affAEI}

\author{Nihar Gupte}
\affiliation{\affAEI}
\affiliation{\affUMD}

\author{Lorenzo Pompili}
\affiliation{\affNottingham}

\author{Alexandre Göttel}
\affiliation{\affNottingham}

\author{Michael P\"urrer}
\affiliation{\affURIPhysics}
\affiliation{\affURICCR}

\author{Aldo Gamboa}
\affiliation{\affAEI}

\author{Jonathan Gair}
\affiliation{\affAEI}

\author{Jakob H. Macke}
\affiliation{\affELLIS}
\affiliation{\affMPIIS}
\affiliation{\affTueAI}
\affiliation{\affMLS}

\author{Alessandra Buonanno}
\affiliation{\affAEI}
\affiliation{\affUMD}

\author{Bernhard Schölkopf}
\affiliation{\affELLIS}
\affiliation{\affMPIIS}

\author{Simon Buchholz}
\affiliation{\affMPIIS}
\affiliation{\affTUM}
\affiliation{\affMCML}

\begin{abstract}
    We improve the efficiency, robustness, and scope of neural gravitational-wave inference.
    Building on networks pretrained on simulations, we develop two techniques that refine their predictions at test time, using the likelihood for the specific observation of interest.
    First, we introduce unchaining, a neural framework for likelihood marginalization, which here averages out network errors on all parameters that do not enter the waveform model.
    This raises typical importance sampling efficiencies more than tenfold, to above $50\%$, enabling complete analyses with fewer than $10^4$ waveform evaluations.
    Second, test-time training optimizes the network to match its own likelihood-weighted predictions, which resolves the remaining failure cases and adapts to settings not seen in pretraining.
    The resulting \dingou approach then extends to analyses that have previously been infeasible for neural inference.
    We analyze a neutron star--black hole merger within minutes, recover a tight posterior for a simulated event with a signal-to-noise ratio of 1000, and jointly infer eccentricity, spin precession and noise glitches.
    Our results show that combining simulation-based pretraining with likelihood-based adaptation outperforms either paradigm alone.
\end{abstract}

\maketitle

\emph{Introduction.}---Gravitational-wave (GW) astronomy uses Bayesian inference to estimate source parameters $\theta$ from measured data $d$.
While conventional algorithms~\cite{Veitch:2014wba,Ashton:2018jfp} do this reliably, they typically require hours to weeks of computation for each event. 
This cost remains a challenge. 
For example, multi-messenger astronomy requires source localization within minutes~\cite{Singer:2015ema}, the interpretation of individual detections can depend on analysis choices that are expensive to fully explore~\cite{Hannam:2021pit,Payne:2022spz,Macas:2023wiw,Gupte:2024jfe}, and for next-generation detectors, even routine inference is expected to be a bottleneck~\cite{Hu:2024mvn,Evans:2021gyd,ET:2025xjr,LISA:2024hlh}.

Neural inference trades this per-event computation for a one-time cost.
A neural network is pretrained for several days on simulated data sets, but can then analyze new observations in seconds. 
Its results are approximate, but they can be corrected with importance sampling (IS), reweighting network samples with the likelihood of the physical model~\cite{Dax:2022pxd}.
The cost of this correction is set by the sample efficiency, the number of effective samples obtained per likelihood evaluation. 
High efficiency hinges on accurate proposals, and our work on the \dingo framework has therefore focused on training increasingly powerful networks~\cite{Dax:2021tsq,Dax:2021myb,Dax:2024mcn,Kofler:2025dux}.
\dingo now enters LIGO-Virgo-KAGRA (LVK)~\cite{VIRGO:2014yos,LIGOScientific:2014pky,KAGRA:2020tym} analysis pipelines~\cite{LIGOScientific:2026ifv,GWTC6:methods} and has enabled detailed studies of orbital eccentricity in binary black hole mergers~\cite{Gupte:2024jfe,Gupte:2026whi} and GW lensing~\cite{Caldarola:2025oxr,Chan:2025pdf,Chan:2025kyu}.
However, all past analyses include failure cases with prohibitively low efficiency~\cite{Dax:2022pxd,Kofler:2025dux,LIGOScientific:2026ifv,Clyne:2026ceu}, and there is no simple way to adapt to settings not seen during training.
Moreover, the most challenging analyses remain out of reach.

\begin{figure}[t]
    \centering
    \includegraphics[width=\columnwidth]{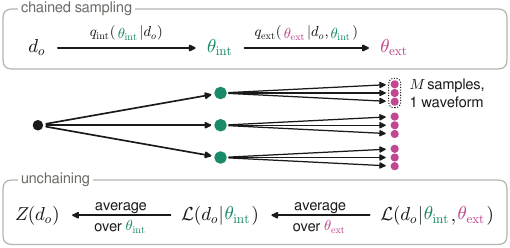}
    \caption{
    Unchaining.
    We model the posterior as a chain of two networks (top), first drawing $N$ intrinsic samples $\thint$ and then $M$ extrinsic samples $\thext$ per $\thint$.
    Unchaining (bottom) averages the importance-weighted likelihood backward.
    Averaging over $\thext$ estimates the marginalized likelihood $\like(d_o|\thint)$, and further averaging over $\thint$ the evidence $Z(d_o)$.
    The $M$ samples of each $\thint$ share one waveform, so a marginalized likelihood costs only slightly more than a single likelihood evaluation.
    }
    \label{fig:unchaining_sketch}
\end{figure}

\begin{figure}[t]
    \centering
    \includegraphics[width=\columnwidth]{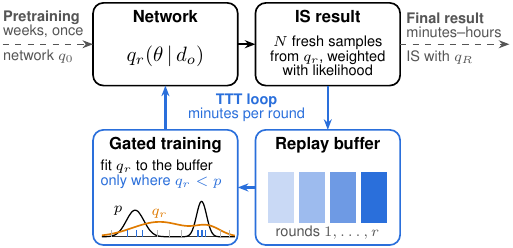}
    \caption{
    Test-time training (TTT). \dingo (black) draws from the pretrained network $q_0$ and then applies importance sampling (IS). TTT (blue) trains the network on its own IS results.
    Each round $r$ adds $N=10^4$ new weighted samples to the replay buffer and then fits the network to it.
    We use a gated loss that raises the network density $q_r$ only at samples where it underestimates the posterior $p$ (blue ticks) and ignores the others (gray ticks).
    After $R$ rounds, IS with the improved network $q_R$ gives the final result.
    }
    \label{fig:method}
\end{figure}

We here close these gaps. Instead of further improving the pretrained network, we apply two extensions that act at test time, on the specific observation $d_o$ at hand.
This mirrors the shift in machine learning from scaling pretraining to test-time computation~\cite{sun2020test,wang2021tent,wei2022chain,guo2025deepseek}. 
First, we develop \emph{unchaining} (Fig.~\ref{fig:unchaining_sketch}), a neural framework to marginalize over arbitrary parameter subsets and then reconstruct them.
For GW inference, this averages out prediction errors on all parameters that do not enter the expensive waveform model.
IS thereby acts in a reduced space, yielding higher efficiency.
Second, \emph{test-time training} (TTT; Fig.~\ref{fig:method}) adds a short training phase that optimizes the pretrained network for $d_o$~\cite{papamakarios2016fast,lueckmann2017flexible,greenberg2019automatic,deistler2022truncated,Kolmus:2024scm}. Across several rounds, the network is trained to match its own IS result, progressively improving its predictions.
Both techniques build on the idea of using the likelihood information from IS to refine network predictions before the final correction.

We combine them in \dingou, with TTT as an optional stage for cases with low initial efficiency.
On the 48 events from Ref.~\cite{Kofler:2025dux}, unchaining alone raises the median efficiency from the reported $4.5\%$ to $64\%$.
TTT resolves the three remaining events, which initially do not reach the required 5000 effective samples~\cite{LIGOScientific:2026ifv}.
\dingou further adapts to settings beyond the training distribution, including modified waveform models, detector noise spectra, and priors.
Finally, it extends to particularly demanding analyses.
For a simulated signal at signal-to-noise ratio 1000, as expected for next-generation detectors, we recover a posterior confined to $10^{-35}$ of the prior volume.
We reproduce the LVK result for the neutron star--black hole merger GW200115\_042309 within six minutes, fast enough to guide searches for electromagnetic counterparts.
For GW200129\_065458, we jointly infer spin precession, eccentricity, and a noise glitch.

\emph{Method.}---\dingo pretrains a normalizing flow $q(\theta|d)$ on simulated data to approximate the posterior $p(\theta|d)=\like(d|\theta)\pi(\theta)/Z(d)$ for any observation $d$. 
The likelihood $\like$ combines waveform and noise models, $\pi$ is the prior, and the evidence $Z$ normalizes the posterior.
At test time, for an observation $d_o$, IS corrects for network errors~\cite{Dax:2022pxd} by reweighting each of $N$ samples $\theta_i\sim q(\theta|d_o)$ with
\begin{equation}\label{eq:is}
    w_i = \frac{\like(d_o|\theta_i)\pi(\theta_i)}{q(\theta_i|d_o)}.
\end{equation}
The mean of these weights is an unbiased estimate 
\begin{equation}\label{eq:is-evidence}
    \hat{Z} = {{\sum}_i w_i}/{N}\approx Z(d_o)
\end{equation}
of the evidence, and the variance of the normalized weights $\bar w_i=w_i/\hat{Z}$ determines the effective sample size $N_\text{eff}=N/(1 + \text{Var}[\bar{w}])$.
While weighted samples are asymptotically exact for any network that covers the posterior, a poor approximation $q$ leads to highly varying weights and a prohibitively low efficiency $N_\text{eff}/N$.

\setcounter{topnumber}{1}

\emph{Unchaining} improves the IS efficiency by integrating out parameters for which repeated likelihood evaluations are cheap.
The cost of the GW likelihood is dominated by the waveform, which depends only on the intrinsic parameters $\thint$ (masses, spins, and here also inclination; 9D).
Given the waveform, the likelihood for any value of the extrinsic parameters $\thext$ (sky position, distance, time, polarization, phase; 6D) is almost free.\footnote{Unchaining applies beyond GW astronomy. We define the split by the cost structure of the likelihood, calling parameters extrinsic if they are cheap to vary and intrinsic otherwise. This differs slightly from the usual GW convention, e.g., for the inclination.}
This structure is commonly exploited by both conventional~\cite{Veitch:2014wba,Ashton:2018jfp,Pankow:2015cra,Lange:2018pyp,Yallup:2026nqc} and neural~\cite{Dax:2022pxd} samplers to reduce the dimension of the sampling problem.
The likelihood is marginalized analytically or on a grid for individual parameters~\cite{veitch2013analytic,Ashton:2018jfp,Dax:2022pxd}, or by Monte Carlo integration for several at once~\cite{Pankow:2015cra,Lange:2018pyp,Roulet:2024hwz}.
However, such integration scales poorly with dimension unless a good proposal is available.
We here develop the neural analog of such marginalization, with a pretrained network as a proposal.

The key idea is that the marginalized likelihood,
\begin{equation}\label{eq:marg}
    \like(d_o|\thint)=\int \like(d_o|\thint,\thext)\,\pi(\thext|\thint)\,\mathrm{d}\thext,
\end{equation}
is itself an evidence, for inference over $\thext$ at fixed $\thint$.
We can thus estimate it with IS through Eq.~\eqref{eq:is-evidence}, using $M$ samples from a neural proposal $\qext(\thext|d_o,\thint)$.
This estimate costs only a single waveform evaluation. 
It then serves as the likelihood for IS over $\thint$, with $N$ samples from a second network $\qint(\thint|d_o)$.
To obtain complete posterior samples, we keep one $\thext$ per $\thint$, selected in proportion to its extrinsic IS weight.

Sampling runs along the chained networks $q=\qint\qext$, from $d_o$ to $\thint$ to $\thext$. The IS steps average the importance-weighted likelihood backward, from $\like(d_o|\thint,\thext)$ to $\like(d_o|\thint)$ to $Z(d_o)$, integrating out one link of the chain at a time (Fig.~\ref{fig:unchaining_sketch}).
We therefore refer to this scheme as unchaining.
The result remains asymptotically exact for any $M$~\cite{andrieu2009the,tran2013importance}, as extrinsic IS provides an unbiased estimate of the marginalized likelihood. 
For $M=1$, the scheme reduces to standard IS.
Increasing $M$ is cheap, as it requires no additional waveforms.
For $M\gg 1$, inaccuracies of $\qext$ average out, and the efficiency is limited only by how well $\qint$ matches the lower-dimensional intrinsic posterior.
We here use $M=1024$, with $\qext$ modeling sky position, distance and time, while phase and polarization are marginalized on a grid~\cite{Dax:2022pxd}.
We additionally smooth the extrinsic weights~\cite{vehtari2024pareto}, which reduces their variance at negligible bias (Supplemental Material).

\emph{Test-time training} improves efficiency for a fixed observation $d_o$ by iteratively training the network on its own IS-reweighted samples (Fig.~\ref{fig:method}). 
We first describe TTT for a single network with standard IS, and then combine it with unchaining.
In each round $r$, we first generate $N$ new samples from the current network $\theta_i\sim q_{r-1}(\theta|d_o)$ and then optimize it to better match the weighted samples $(\theta_i,\bar w_i)$, yielding the improved network $q_r(\theta|d_o)$ for the next round.
This idea was first explored in Ref.~\cite{Kolmus:2024scm} using a $\chi^2$ loss, and we here develop an optimization scheme that better scales to challenging analyses.

In principle, we could train with the weighted maximum-likelihood loss $-\sum_i \bar w_i\log q(\theta_i|d_o)$, which minimizes the same forward Kullback-Leibler divergence as pretraining, here for fixed $d_o$.
However, likelihood evaluations dominate the cost, so samples are scarce and training must extract as much information as possible from them. We therefore apply two modifications.

First, we collect samples across rounds in a replay buffer and train on all of them, reusing earlier likelihood evaluations. Samples in the replay buffer are effectively drawn from $\frac{1}{r}\sum_{s=0}^{r-1} q_s(\theta|d_o)$. We thus replace the denominator of Eq.~\eqref{eq:is} with this mixture density~\cite{cornuet2012adaptive,owen2000safe}, which only requires cheap network evaluations.

Second, training repeatedly on the same samples risks overfitting.
Our loss
\begin{equation}\label{eq:loss}
  \ell = -\sum_i \bar w_i\, g_i \log q(\theta_i|d_o),\quad g_i = \mathbf{1}[q < \hat p],
\end{equation}
therefore includes a binary gate $g_i$ that compares the current network with the posterior estimate $\hat p=\like\pi/\hat Z$ at $\theta_i$ in every training step, with $\bar w_i$ and $\hat Z$ from the buffer.
A sample thus stops contributing once the network density exceeds the posterior there.
The loss is still minimized only by $q=p$ (Supplemental Material).

Combined with unchaining, each TTT round trains both networks.
Only $\qint$ uses a replay buffer, as extrinsic samples are abundant.
We use $N=10^4$ waveforms per round and a small learning rate of $10^{-6}$ to stay close to the pretrained networks.
One round takes 0.5--2 minutes on one B200 GPU and 64 CPUs, including IS and network training.
For challenging events, we increase the number of rounds rather than their size.
The final result is obtained by IS with fresh samples from the optimized networks, and is therefore asymptotically exact regardless of how they were trained.

\begin{figure}
    \centering
    \begin{tabular}{@{}l@{}}
    \panel{a}{\includegraphics{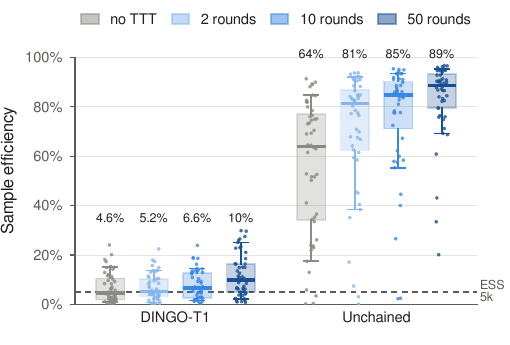}}\\
    \panel{b}{\includegraphics{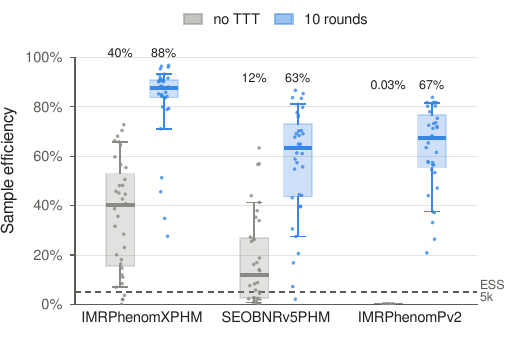}}
    \end{tabular}
    \caption{
    (a) \dingou outperforms the \dingot network on the 48 events of the original analysis~\cite{Kofler:2025dux}. After 50 TTT rounds, it reaches the target of 5000 effective samples (dashed line) for every event.
    (b) Despite being pretrained only with O3 noise and IMRPhenomXPHM, \dingou adapts to 35 events from GWTC-5.0~\cite{LIGOScientific:2026wfs} with O4b noise, updated priors and other waveform models (last two columns). Efficiencies are high after 10 TTT rounds.
    Boxes show interquartile ranges, whiskers the 10th--90th percentiles, and numbers the medians.
    }
    \label{fig:bulk}
\end{figure}

\begin{figure*}
    \centering
    \parbox[b][4.5in][t]{\columnwidth}{\raggedright
        \panellabel{a}{Simulated signal, signal-to-noise ratio 1000}\\[2pt]
        \includegraphics{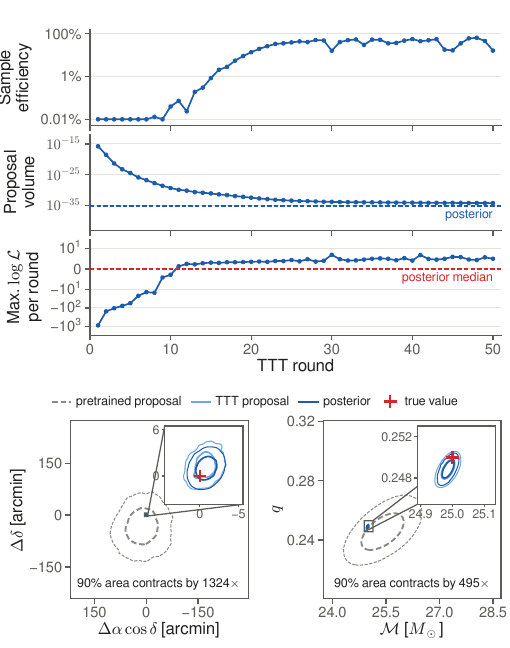}}\hfill
    \parbox[b][4.5in][s]{\columnwidth}{\raggedright
        \panellabel{b}{GW200115, neutron star--black hole merger}\\[2pt]
        \includegraphics{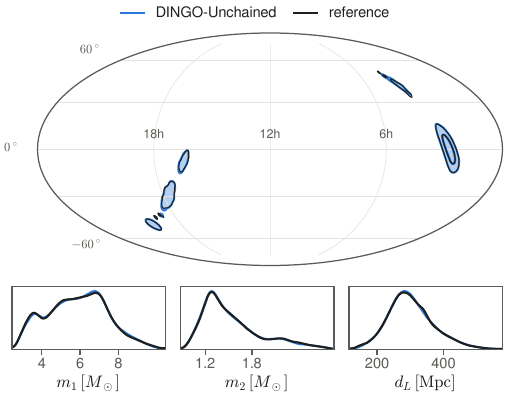}
        \vfill
        \panellabel{c}{GW200129, eccentricity and glitch}\\[2pt]
        \includegraphics{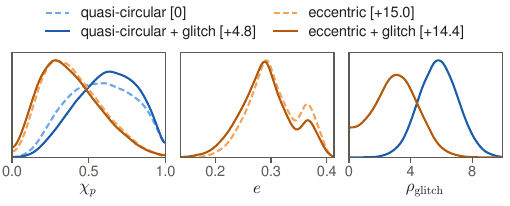}}
    \caption{
    \dingou enables analyses that were previously infeasible for neural inference.
    (a) For a simulated signal with signal-to-noise ratio 1000, TTT contracts the network prediction by a factor of about $10^{18}$ in volume, and by about $10^3$ in the two-dimensional marginals for sky position and masses.
    Training progresses although the replay buffer contains no sample with posterior-typical likelihood in the first $\sim$10 rounds (third panel, relative to posterior median).
    (b) Our posterior (blue) for the neutron star--black hole merger GW200115 matches an independent reference analysis (black), with 5000 effective samples available after six minutes.
    (c) Posteriors for GW200129 with quasi-circular (blue) and eccentric (orange) waveform models, without (dashed) and with (solid) a model for a noise glitch.
    The eccentric model recovers less precession ($\chi_p$) and a lower glitch signal-to-noise ratio $\rho_\mathrm{glitch}$.
    The log Bayes factors (brackets, relative to the quasi-circular analysis without glitch) favor the glitch model only without eccentricity, and the eccentric model overall.
    Eccentricity and spins are defined at $10$~Hz.
    }
    \label{fig:high_snr}\label{fig:results_new}
\end{figure*}

\emph{Results.}---We first benchmark \dingou on standard analyses consistent with pretraining. 
We pretrain networks with settings similar to \dingot~\cite{Kofler:2025dux} and then repeat its main analysis.
This covers 48 binary black hole mergers from the third LVK observing run (O3)~\cite{KAGRA:2023pio,LIGOScientific:2021usb,KAGRA:2021vkt}, analyzed with the waveform model IMRPhenomXPHM~\cite{Pratten:2020ceb,Colleoni:2024knd} (Fig.~\ref{fig:bulk}a).
\dingou achieves an initial median efficiency of 64\%, reaching 5000 effective samples within one minute for most events.
TTT is only needed for three events, raising the lowest efficiency from 0.24\% to 20\% in 50 rounds.

We next consider settings that deviate from pretraining, applying the same networks to 35 events from GWTC-5.0~\cite{LIGOScientific:2026wfs} (Fig.~\ref{fig:bulk}b).
These differ in noise spectra (O4b~\cite{LIGOScientific:2026jgl}), priors (e.g., uniform in comoving volume), and waveform model (SEOBNRv5PHM~\cite{Ramos-Buades:2023ehm,Pompili:2023tna,Mihaylov:2023bkc,Estelles:2025zah} and IMRPhenomPv2~\cite{Khan:2015jqa,Hannam:2013oca}, in addition to IMRPhenomXPHM).
With ten rounds of TTT, \dingou reaches median efficiencies of 63\% or more for all three waveform models.
We find close quantitative agreement with GWTC-5.0 posteriors (Supplemental Material).
While such analyses would be cheaper with dedicated pretrained networks, this flexibility enables inference even when no suitable network is available.

Finally, we turn to three analyses beyond the reach of current pretrained networks.
Each probes a different limit: extremely tight posteriors, long and complex signals, and extended parameter spaces.
We deliberately pretrain without any techniques tailored to these challenges, to isolate the effect of unchaining and TTT.
First, we consider a strongly precessing simulated signal with signal-to-noise ratio 1000 (Fig.~\ref{fig:high_snr}a).
Such loud signals are challenging for neural inference, since their posteriors are extremely narrow.
Indeed, the initial estimate of the pretrained network is too broad by almost 20 orders of magnitude in volume.
TTT contracts it within 50 rounds, recovering the tight posterior.

Second, we analyze the neutron star--black hole merger GW200115~\cite{LIGOScientific:2021qlt} (Fig.~\ref{fig:results_new}b).
Such signals are complex, combining a long duration with precession and higher modes.
While \dingo can handle long signals of binary neutron stars with an adaptive compression~\cite{Dax:2024mcn}, this approach was not designed for higher modes.
We pretrain without any specialized compression.
\dingou with five rounds of TTT achieves 24\% efficiency.
With settings optimized for low latency and compilation done ahead of time, the full analysis takes six minutes, fast enough to inform searches for electromagnetic counterparts.

Finally, we revisit GW200129 (Fig.~\ref{fig:results_new}c), an event contaminated with a noise glitch in the LIGO Livingston detector, which affects its interpretation~\cite{Hannam:2021pit,Payne:2022spz,Macas:2023wiw,Hoy:2026dkr,Cheung:2026myt,Gupte:2024jfe}.
Glitches are usually subtracted from the data before the final analysis, based on a joint fit of glitch and signal with a fast but simplified waveform model~\cite{Hourihane:2022doe,LIGOScientific:2026ifv}.
Physical effects that this model lacks can then be absorbed by the glitch and removed with it.
For GW200129, this subtraction reduces the evidence for eccentricity~\cite{Pompili:2026tbd}.
Following Ref.~\cite{Pompili:2026tbd}, we instead model the glitch as a wavelet within the final analysis, together with eccentricity and spin precession.
We pretrain with SEOBNRv6EPHM~\cite{Gamboa:2026ybr}, including the two eccentricity parameters in the intrinsic network.
To show that new parameters can be added at test time, we model the glitch parameters with a new extrinsic flow, trained from scratch during TTT.
With eccentricity included, the support for precession decreases and the glitch model is no longer favored.
Such analyses can change the conclusions drawn from an event, but with conventional methods they are too expensive to be applied routinely ($\approx$ 1 week on 128 CPUs~\cite{Pompili:2026tbd}).
\dingou reduces this to a few hours, and would likely become much cheaper with dedicated pretraining.

\emph{Conclusions.}---\dingou augments pretrained inference networks with unchaining and TTT.
Unchaining alone greatly improves efficiency, in most cases enabling a full analysis within 1 minute.
TTT then adapts the networks to settings not seen in pretraining.
Combined, these techniques enable complex analyses, from neutron star--black hole mergers within minutes to very loud or glitch-contaminated signals within hours.

These results open up several directions.
First, entire catalogs can be analyzed without conventional samplers as a fallback.
Second, neural inference can scale to more complex and higher-dimensional problems, in particular when additional parameters are cheap to vary.
Finally, unchaining could be used within conventional samplers to estimate marginalized likelihoods.

Accurate initial networks nevertheless remain essential.
Unchaining is limited by the intrinsic network, and TTT builds on the posterior structure learned in pretraining.
Better networks also shorten TTT.
Advances in pretraining and architecture therefore carry over directly, for example specialized methods for neutron star--black hole binaries or next-generation detectors.
Accurate pretraining is particularly important for data-driven noise models with intractable likelihoods, where unchaining and TTT do not directly apply.

Both techniques adapt neural predictions to the specific observation, guided by the likelihood.
Unchaining selects the extrinsic parameters based on their fit to the data, and TTT uses the likelihood as feedback to improve the network itself.
These extensions are broadly applicable to neural inference.
TTT only requires a tractable likelihood, and unchaining additionally that some parameters are cheap to vary.
While simulation-based and likelihood-based inference are often viewed as alternative approaches, our results show that their combination reaches further than either alone.

\begin{acknowledgments}
\emph{Acknowledgments.}---We thank Jose Mar\'{\i}a Ezquiaga, Cedric Ewen, Heinrich von Campe and Manish Prasad for useful discussions and comments on the paper.  
S.R.G. is supported by a UKRI Future Leaders Fellowship (grant number MR/Y018060/1).
A.K. thanks the International Max Planck Research School for Intelligent Systems~(IMPRS-IS) for support. 
M.P. is supported by NSF Grants AST-2407453 and PHY-2512902.
A.B.'s research is supported in part by the European Research Council~(ERC) Horizon Synergy Grant “Making Sense of the Unexpected in the Gravitational-Wave Sky” grant agreement no. GWSky–101167314.
S.B.’s work on this project was partially funded by the Deutsche Forschungsgemeinschaft (DFG, German Research Foundation) – Project number 572961712. 
J.H.M. and B.S. are members of the CoE ``Machine Learning: New Perspectives for Science''  (DFG, EXC number 2064/1). 
The computational work for this Letter was performed on the Atlas cluster at the Max Planck Institute for Intelligent Systems. 
This research has made use of data or software obtained from the Gravitational Wave Open Science Center (gwosc.org), a service of the LIGO Scientific Collaboration, the Virgo Collaboration, and KAGRA. 
This material is based upon work supported by NSF's LIGO Laboratory which is a major facility fully funded by the National Science Foundation, as well as the Science and Technology Facilities Council~(STFC) of the United Kingdom, the Max-Planck-Society~(MPS), and the State of Niedersachsen/Germany for support of the construction of Advanced LIGO and construction and operation of the GEO600 detector. Additional support for Advanced LIGO was provided by the Australian Research Council. Virgo is funded through the European Gravitational Observatory~(EGO), by the French Centre National de Recherche Scientifique~(CNRS), the Italian Istituto Nazionale di Fisica Nucleare~(INFN) and the Dutch Nikhef, with contributions by institutions from Belgium, Germany, Greece, Hungary, Ireland, Japan, Monaco, Poland, Portugal, Spain. KAGRA is supported by Ministry of Education, Culture, Sports, Science and Technology~(MEXT), Japan Society for the Promotion of Science~(JSPS) in Japan; National Research Foundation~(NRF) and Ministry of Science and ICT~(MSIT) in Korea; Academia Sinica (AS) and National Science and Technology Council~(NSTC) in Taiwan.
\end{acknowledgments}

\emph{Data and code availability.}---The code and trained neural networks will be made publicly available soon.

\bibliography{references}

%apsrev4-2.bst 2019-01-14 (MD) hand-edited version of apsrev4-1.bst
%Control: key (0)
%Control: author (8) initials jnrlst
%Control: editor formatted (1) identically to author
%Control: production of article title (0) allowed
%Control: page (0) single
%Control: year (1) truncated
%Control: production of eprint (0) enabled
\begin{thebibliography}{96}%
\makeatletter
\providecommand \@ifxundefined [1]{%
 \@ifx{#1\undefined}
}%
\providecommand \@ifnum [1]{%
 \ifnum #1\expandafter \@firstoftwo
 \else \expandafter \@secondoftwo
 \fi
}%
\providecommand \@ifx [1]{%
 \ifx #1\expandafter \@firstoftwo
 \else \expandafter \@secondoftwo
 \fi
}%
\providecommand \natexlab [1]{#1}%
\providecommand \enquote  [1]{``#1''}%
\providecommand \bibnamefont  [1]{#1}%
\providecommand \bibfnamefont [1]{#1}%
\providecommand \citenamefont [1]{#1}%
\providecommand \href@noop [0]{\@secondoftwo}%
\providecommand \href [0]{\begingroup \@sanitize@url \@href}%
\providecommand \@href[1]{\@@startlink{#1}\@@href}%
\providecommand \@@href[1]{\endgroup#1\@@endlink}%
\providecommand \@sanitize@url [0]{\catcode `\\12\catcode `\$12\catcode
  `\&12\catcode `\#12\catcode `\^12\catcode `\_12\catcode `\%12\relax}%
\providecommand \@@startlink[1]{}%
\providecommand \@@endlink[0]{}%
\providecommand \url  [0]{\begingroup\@sanitize@url \@url }%
\providecommand \@url [1]{\endgroup\@href {#1}{\urlprefix }}%
\providecommand \urlprefix  [0]{URL }%
\providecommand \Eprint [0]{\href }%
\providecommand \doibase [0]{https://doi.org/}%
\providecommand \selectlanguage [0]{\@gobble}%
\providecommand \bibinfo  [0]{\@secondoftwo}%
\providecommand \bibfield  [0]{\@secondoftwo}%
\providecommand \translation [1]{[#1]}%
\providecommand \BibitemOpen [0]{}%
\providecommand \bibitemStop [0]{}%
\providecommand \bibitemNoStop [0]{.\EOS\space}%
\providecommand \EOS [0]{\spacefactor3000\relax}%
\providecommand \BibitemShut  [1]{\csname bibitem#1\endcsname}%
\let\auto@bib@innerbib\@empty
%</preamble>
\bibitem [{\citenamefont {Veitch}\ \emph {et~al.}(2015)\citenamefont {Veitch},
  \citenamefont {Raymond}, \citenamefont {Farr}, \citenamefont {Farr},
  \citenamefont {Graff}, \citenamefont {Vitale} \emph
  {et~al.}}]{Veitch:2014wba}%
  \BibitemOpen
  \bibfield  {author} {\bibinfo {author} {\bibfnamefont {J.}~\bibnamefont
  {Veitch}}, \bibinfo {author} {\bibfnamefont {V.}~\bibnamefont {Raymond}},
  \bibinfo {author} {\bibfnamefont {B.}~\bibnamefont {Farr}}, \bibinfo {author}
  {\bibfnamefont {W.}~\bibnamefont {Farr}}, \bibinfo {author} {\bibfnamefont
  {P.}~\bibnamefont {Graff}}, \bibinfo {author} {\bibfnamefont
  {S.}~\bibnamefont {Vitale}}, \emph {et~al.},\ }\bibfield  {title} {\bibinfo
  {title} {{Parameter estimation for compact binaries with ground-based
  gravitational-wave observations using the LALInference software library}},\
  }\href {https://doi.org/10.1103/PhysRevD.91.042003} {\bibfield  {journal}
  {\bibinfo  {journal} {Phys. Rev.}\ }\textbf {\bibinfo {volume} {D91}},\
  \bibinfo {pages} {042003} (\bibinfo {year} {2015})},\ \Eprint
  {https://arxiv.org/abs/1409.7215} {arXiv:1409.7215 [gr-qc]} \BibitemShut
  {NoStop}%
%%CITATION = ARXIV:1409.7215;%%
\bibitem [{\citenamefont {Ashton}\ \emph {et~al.}(2019)\citenamefont {Ashton}
  \emph {et~al.}}]{Ashton:2018jfp}%
  \BibitemOpen
  \bibfield  {author} {\bibinfo {author} {\bibfnamefont {G.}~\bibnamefont
  {Ashton}} \emph {et~al.},\ }\bibfield  {title} {\bibinfo {title} {{BILBY: A
  user-friendly Bayesian inference library for gravitational-wave astronomy}},\
  }\href {https://doi.org/10.3847/1538-4365/ab06fc} {\bibfield  {journal}
  {\bibinfo  {journal} {Astrophys. J. Suppl.}\ }\textbf {\bibinfo {volume}
  {241}},\ \bibinfo {pages} {27} (\bibinfo {year} {2019})},\ \Eprint
  {https://arxiv.org/abs/1811.02042} {arXiv:1811.02042 [astro-ph.IM]}
  \BibitemShut {NoStop}%
\bibitem [{\citenamefont {Singer}\ and\ \citenamefont
  {Price}(2016)}]{Singer:2015ema}%
  \BibitemOpen
  \bibfield  {author} {\bibinfo {author} {\bibfnamefont {L.~P.}\ \bibnamefont
  {Singer}}\ and\ \bibinfo {author} {\bibfnamefont {L.~R.}\ \bibnamefont
  {Price}},\ }\bibfield  {title} {\bibinfo {title} {{Rapid Bayesian position
  reconstruction for gravitational-wave transients}},\ }\href
  {https://doi.org/10.1103/PhysRevD.93.024013} {\bibfield  {journal} {\bibinfo
  {journal} {Phys. Rev. D}\ }\textbf {\bibinfo {volume} {93}},\ \bibinfo
  {pages} {024013} (\bibinfo {year} {2016})},\ \Eprint
  {https://arxiv.org/abs/1508.03634} {arXiv:1508.03634 [gr-qc]} \BibitemShut
  {NoStop}%
\bibitem [{\citenamefont {Hannam}\ \emph {et~al.}(2022)\citenamefont {Hannam}
  \emph {et~al.}}]{Hannam:2021pit}%
  \BibitemOpen
  \bibfield  {author} {\bibinfo {author} {\bibfnamefont {M.}~\bibnamefont
  {Hannam}} \emph {et~al.},\ }\bibfield  {title} {\bibinfo {title}
  {{General-relativistic precession in a black-hole binary}},\ }\href
  {https://doi.org/10.1038/s41586-022-05212-z} {\bibfield  {journal} {\bibinfo
  {journal} {Nature}\ }\textbf {\bibinfo {volume} {610}},\ \bibinfo {pages}
  {652} (\bibinfo {year} {2022})},\ \Eprint {https://arxiv.org/abs/2112.11300}
  {arXiv:2112.11300 [gr-qc]} \BibitemShut {NoStop}%
\bibitem [{\citenamefont {Payne}\ \emph {et~al.}(2022)\citenamefont {Payne},
  \citenamefont {Hourihane}, \citenamefont {Golomb}, \citenamefont {Udall},
  \citenamefont {Davis},\ and\ \citenamefont {Chatziioannou}}]{Payne:2022spz}%
  \BibitemOpen
  \bibfield  {author} {\bibinfo {author} {\bibfnamefont {E.}~\bibnamefont
  {Payne}}, \bibinfo {author} {\bibfnamefont {S.}~\bibnamefont {Hourihane}},
  \bibinfo {author} {\bibfnamefont {J.}~\bibnamefont {Golomb}}, \bibinfo
  {author} {\bibfnamefont {R.}~\bibnamefont {Udall}}, \bibinfo {author}
  {\bibfnamefont {D.}~\bibnamefont {Davis}},\ and\ \bibinfo {author}
  {\bibfnamefont {K.}~\bibnamefont {Chatziioannou}},\ }\bibfield  {title}
  {\bibinfo {title} {{Curious case of GW200129: Interplay between
  spin-precession inference and data-quality issues}},\ }\href
  {https://doi.org/10.1103/PhysRevD.106.104017} {\bibfield  {journal} {\bibinfo
   {journal} {Phys. Rev. D}\ }\textbf {\bibinfo {volume} {106}},\ \bibinfo
  {pages} {104017} (\bibinfo {year} {2022})},\ \Eprint
  {https://arxiv.org/abs/2206.11932} {arXiv:2206.11932 [gr-qc]} \BibitemShut
  {NoStop}%
\bibitem [{\citenamefont {Macas}\ \emph {et~al.}(2024)\citenamefont {Macas},
  \citenamefont {Lundgren},\ and\ \citenamefont {Ashton}}]{Macas:2023wiw}%
  \BibitemOpen
  \bibfield  {author} {\bibinfo {author} {\bibfnamefont {R.}~\bibnamefont
  {Macas}}, \bibinfo {author} {\bibfnamefont {A.}~\bibnamefont {Lundgren}},\
  and\ \bibinfo {author} {\bibfnamefont {G.}~\bibnamefont {Ashton}},\
  }\bibfield  {title} {\bibinfo {title} {{Revisiting the evidence for
  precession in GW200129 with machine learning noise mitigation}},\ }\href
  {https://doi.org/10.1103/PhysRevD.109.062006} {\bibfield  {journal} {\bibinfo
   {journal} {Phys. Rev. D}\ }\textbf {\bibinfo {volume} {109}},\ \bibinfo
  {pages} {062006} (\bibinfo {year} {2024})},\ \Eprint
  {https://arxiv.org/abs/2311.09921} {arXiv:2311.09921 [gr-qc]} \BibitemShut
  {NoStop}%
\bibitem [{\citenamefont {Gupte}\ \emph {et~al.}(2025)\citenamefont {Gupte}
  \emph {et~al.}}]{Gupte:2024jfe}%
  \BibitemOpen
  \bibfield  {author} {\bibinfo {author} {\bibfnamefont {N.}~\bibnamefont
  {Gupte}} \emph {et~al.},\ }\bibfield  {title} {\bibinfo {title} {{Evidence
  for eccentricity in the population of binary black holes observed by
  LIGO-Virgo-KAGRA}},\ }\href {https://doi.org/10.1103/vpyp-nvfp} {\bibfield
  {journal} {\bibinfo  {journal} {Phys. Rev. D}\ }\textbf {\bibinfo {volume}
  {112}},\ \bibinfo {pages} {104045} (\bibinfo {year} {2025})},\ \Eprint
  {https://arxiv.org/abs/2404.14286} {arXiv:2404.14286 [gr-qc]} \BibitemShut
  {NoStop}%
\bibitem [{\citenamefont {Hu}\ and\ \citenamefont {Veitch}(2025)}]{Hu:2024mvn}%
  \BibitemOpen
  \bibfield  {author} {\bibinfo {author} {\bibfnamefont {Q.}~\bibnamefont
  {Hu}}\ and\ \bibinfo {author} {\bibfnamefont {J.}~\bibnamefont {Veitch}},\
  }\bibfield  {title} {\bibinfo {title} {{Costs of Bayesian parameter
  estimation in third-generation gravitational wave detectors: An assessment of
  current acceleration methods}},\ }\href {https://doi.org/10.1103/dj7k-tk37}
  {\bibfield  {journal} {\bibinfo  {journal} {Phys. Rev. D}\ }\textbf {\bibinfo
  {volume} {112}},\ \bibinfo {pages} {084039} (\bibinfo {year} {2025})},\
  \Eprint {https://arxiv.org/abs/2412.02651} {arXiv:2412.02651 [gr-qc]}
  \BibitemShut {NoStop}%
\bibitem [{\citenamefont {Evans}\ \emph {et~al.}(2021)\citenamefont {Evans}
  \emph {et~al.}}]{Evans:2021gyd}%
  \BibitemOpen
  \bibfield  {author} {\bibinfo {author} {\bibfnamefont {M.}~\bibnamefont
  {Evans}} \emph {et~al.},\ }\bibfield  {title} {\bibinfo {title} {{A Horizon
  Study for Cosmic Explorer: Science, Observatories, and Community}},\
  }\href@noop {} {\  (\bibinfo {year} {2021})},\ \Eprint
  {https://arxiv.org/abs/2109.09882} {arXiv:2109.09882 [astro-ph.IM]}
  \BibitemShut {NoStop}%
\bibitem [{\citenamefont {Abac}\ \emph
  {et~al.}(2026{\natexlab{a}})\citenamefont {Abac} \emph
  {et~al.}}]{ET:2025xjr}%
  \BibitemOpen
  \bibfield  {author} {\bibinfo {author} {\bibfnamefont {A.}~\bibnamefont
  {Abac}} \emph {et~al.} (\bibinfo {collaboration} {ET}),\ }\bibfield  {title}
  {\bibinfo {title} {{The Science of the Einstein Telescope}},\ }\href
  {https://doi.org/10.1088/1475-7516/2026/03/081} {\bibfield  {journal}
  {\bibinfo  {journal} {JCAP}\ }\textbf {\bibinfo {volume} {03}},\ \bibinfo
  {pages} {081}},\ \Eprint {https://arxiv.org/abs/2503.12263} {arXiv:2503.12263
  [gr-qc]} \BibitemShut {NoStop}%
\bibitem [{\citenamefont {Colpi}\ \emph {et~al.}(2024)\citenamefont {Colpi}
  \emph {et~al.}}]{LISA:2024hlh}%
  \BibitemOpen
  \bibfield  {author} {\bibinfo {author} {\bibfnamefont {M.}~\bibnamefont
  {Colpi}} \emph {et~al.} (\bibinfo {collaboration} {LISA}),\ }\bibfield
  {title} {\bibinfo {title} {{LISA Definition Study Report}},\ }\href@noop {}
  {\  (\bibinfo {year} {2024})},\ \Eprint {https://arxiv.org/abs/2402.07571}
  {arXiv:2402.07571 [astro-ph.CO]} \BibitemShut {NoStop}%
\bibitem [{\citenamefont {Dax}\ \emph {et~al.}(2023)\citenamefont {Dax},
  \citenamefont {Green}, \citenamefont {Gair}, \citenamefont {P\"urrer},
  \citenamefont {Wildberger}, \citenamefont {Macke}, \citenamefont {Buonanno},\
  and\ \citenamefont {Sch\"olkopf}}]{Dax:2022pxd}%
  \BibitemOpen
  \bibfield  {author} {\bibinfo {author} {\bibfnamefont {M.}~\bibnamefont
  {Dax}}, \bibinfo {author} {\bibfnamefont {S.~R.}\ \bibnamefont {Green}},
  \bibinfo {author} {\bibfnamefont {J.}~\bibnamefont {Gair}}, \bibinfo {author}
  {\bibfnamefont {M.}~\bibnamefont {P\"urrer}}, \bibinfo {author}
  {\bibfnamefont {J.}~\bibnamefont {Wildberger}}, \bibinfo {author}
  {\bibfnamefont {J.~H.}\ \bibnamefont {Macke}}, \bibinfo {author}
  {\bibfnamefont {A.}~\bibnamefont {Buonanno}},\ and\ \bibinfo {author}
  {\bibfnamefont {B.}~\bibnamefont {Sch\"olkopf}},\ }\bibfield  {title}
  {\bibinfo {title} {{Neural Importance Sampling for Rapid and Reliable
  Gravitational-Wave Inference}},\ }\href
  {https://doi.org/10.1103/PhysRevLett.130.171403} {\bibfield  {journal}
  {\bibinfo  {journal} {Phys. Rev. Lett.}\ }\textbf {\bibinfo {volume} {130}},\
  \bibinfo {pages} {171403} (\bibinfo {year} {2023})},\ \Eprint
  {https://arxiv.org/abs/2210.05686} {arXiv:2210.05686 [gr-qc]} \BibitemShut
  {NoStop}%
\bibitem [{\citenamefont {Dax}\ \emph {et~al.}(2021)\citenamefont {Dax},
  \citenamefont {Green}, \citenamefont {Gair}, \citenamefont {Macke},
  \citenamefont {Buonanno},\ and\ \citenamefont {Sch\"olkopf}}]{Dax:2021tsq}%
  \BibitemOpen
  \bibfield  {author} {\bibinfo {author} {\bibfnamefont {M.}~\bibnamefont
  {Dax}}, \bibinfo {author} {\bibfnamefont {S.~R.}\ \bibnamefont {Green}},
  \bibinfo {author} {\bibfnamefont {J.}~\bibnamefont {Gair}}, \bibinfo {author}
  {\bibfnamefont {J.~H.}\ \bibnamefont {Macke}}, \bibinfo {author}
  {\bibfnamefont {A.}~\bibnamefont {Buonanno}},\ and\ \bibinfo {author}
  {\bibfnamefont {B.}~\bibnamefont {Sch\"olkopf}},\ }\bibfield  {title}
  {\bibinfo {title} {{Real-Time Gravitational Wave Science with Neural
  Posterior Estimation}},\ }\href
  {https://doi.org/10.1103/PhysRevLett.127.241103} {\bibfield  {journal}
  {\bibinfo  {journal} {Phys. Rev. Lett.}\ }\textbf {\bibinfo {volume} {127}},\
  \bibinfo {pages} {241103} (\bibinfo {year} {2021})},\ \Eprint
  {https://arxiv.org/abs/2106.12594} {arXiv:2106.12594 [gr-qc]} \BibitemShut
  {NoStop}%
\bibitem [{\citenamefont {Dax}\ \emph {et~al.}(2022)\citenamefont {Dax},
  \citenamefont {Green}, \citenamefont {Gair}, \citenamefont {Deistler},
  \citenamefont {Sch\"olkopf},\ and\ \citenamefont {Macke}}]{Dax:2021myb}%
  \BibitemOpen
  \bibfield  {author} {\bibinfo {author} {\bibfnamefont {M.}~\bibnamefont
  {Dax}}, \bibinfo {author} {\bibfnamefont {S.~R.}\ \bibnamefont {Green}},
  \bibinfo {author} {\bibfnamefont {J.}~\bibnamefont {Gair}}, \bibinfo {author}
  {\bibfnamefont {M.}~\bibnamefont {Deistler}}, \bibinfo {author}
  {\bibfnamefont {B.}~\bibnamefont {Sch\"olkopf}},\ and\ \bibinfo {author}
  {\bibfnamefont {J.~H.}\ \bibnamefont {Macke}},\ }\bibfield  {title} {\bibinfo
  {title} {{Group equivariant neural posterior estimation}},\ }in\ \href@noop
  {} {\emph {\bibinfo {booktitle} {International Conference on Learning
  Representations}}}\ (\bibinfo {year} {2022})\ \Eprint
  {https://arxiv.org/abs/2111.13139} {arXiv:2111.13139 [cs.LG]} \BibitemShut
  {NoStop}%
\bibitem [{\citenamefont {Dax}\ \emph {et~al.}(2025)\citenamefont {Dax},
  \citenamefont {Green}, \citenamefont {Gair}, \citenamefont {Gupte},
  \citenamefont {P{\"u}rrer}, \citenamefont {Raymond}, \citenamefont
  {Wildberger}, \citenamefont {Macke}, \citenamefont {Buonanno},\ and\
  \citenamefont {Sch{\"o}lkopf}}]{Dax:2024mcn}%
  \BibitemOpen
  \bibfield  {author} {\bibinfo {author} {\bibfnamefont {M.}~\bibnamefont
  {Dax}}, \bibinfo {author} {\bibfnamefont {S.~R.}\ \bibnamefont {Green}},
  \bibinfo {author} {\bibfnamefont {J.}~\bibnamefont {Gair}}, \bibinfo {author}
  {\bibfnamefont {N.}~\bibnamefont {Gupte}}, \bibinfo {author} {\bibfnamefont
  {M.}~\bibnamefont {P{\"u}rrer}}, \bibinfo {author} {\bibfnamefont
  {V.}~\bibnamefont {Raymond}}, \bibinfo {author} {\bibfnamefont
  {J.}~\bibnamefont {Wildberger}}, \bibinfo {author} {\bibfnamefont {J.~H.}\
  \bibnamefont {Macke}}, \bibinfo {author} {\bibfnamefont {A.}~\bibnamefont
  {Buonanno}},\ and\ \bibinfo {author} {\bibfnamefont {B.}~\bibnamefont
  {Sch{\"o}lkopf}},\ }\bibfield  {title} {\bibinfo {title} {{Real-time
  inference for binary neutron star mergers using machine learning}},\ }\href
  {https://doi.org/10.1038/s41586-025-08593-z} {\bibfield  {journal} {\bibinfo
  {journal} {Nature}\ }\textbf {\bibinfo {volume} {639}},\ \bibinfo {pages}
  {49} (\bibinfo {year} {2025})},\ \Eprint {https://arxiv.org/abs/2407.09602}
  {arXiv:2407.09602 [gr-qc]} \BibitemShut {NoStop}%
\bibitem [{\citenamefont {Kofler}\ \emph {et~al.}(2026)\citenamefont {Kofler},
  \citenamefont {Dax}, \citenamefont {Green}, \citenamefont {Wildberger},
  \citenamefont {Gupte}, \citenamefont {Macke}, \citenamefont {Gair},
  \citenamefont {Buonanno},\ and\ \citenamefont
  {Sch{\"o}lkopf}}]{Kofler:2025dux}%
  \BibitemOpen
  \bibfield  {author} {\bibinfo {author} {\bibfnamefont {A.}~\bibnamefont
  {Kofler}}, \bibinfo {author} {\bibfnamefont {M.}~\bibnamefont {Dax}},
  \bibinfo {author} {\bibfnamefont {S.~R.}\ \bibnamefont {Green}}, \bibinfo
  {author} {\bibfnamefont {J.}~\bibnamefont {Wildberger}}, \bibinfo {author}
  {\bibfnamefont {N.}~\bibnamefont {Gupte}}, \bibinfo {author} {\bibfnamefont
  {J.~H.}\ \bibnamefont {Macke}}, \bibinfo {author} {\bibfnamefont
  {J.}~\bibnamefont {Gair}}, \bibinfo {author} {\bibfnamefont {A.}~\bibnamefont
  {Buonanno}},\ and\ \bibinfo {author} {\bibfnamefont {B.}~\bibnamefont
  {Sch{\"o}lkopf}},\ }\bibfield  {title} {\bibinfo {title} {{Flexible
  Gravitational-Wave Parameter Estimation with Transformers}},\ }\href
  {https://doi.org/10.1103/n3ld-b4wv} {\bibfield  {journal} {\bibinfo
  {journal} {Phys. Rev. Lett.}\ }\textbf {\bibinfo {volume} {136}},\ \bibinfo
  {pages} {251401} (\bibinfo {year} {2026})},\ \Eprint
  {https://arxiv.org/abs/2512.02968} {arXiv:2512.02968 [gr-qc]} \BibitemShut
  {NoStop}%
\bibitem [{\citenamefont {Acernese}\ \emph {et~al.}(2015)\citenamefont
  {Acernese} \emph {et~al.}}]{VIRGO:2014yos}%
  \BibitemOpen
  \bibfield  {author} {\bibinfo {author} {\bibfnamefont {F.}~\bibnamefont
  {Acernese}} \emph {et~al.} (\bibinfo {collaboration} {VIRGO}),\ }\bibfield
  {title} {\bibinfo {title} {{Advanced Virgo: a second-generation
  interferometric gravitational wave detector}},\ }\href
  {https://doi.org/10.1088/0264-9381/32/2/024001} {\bibfield  {journal}
  {\bibinfo  {journal} {Class. Quant. Grav.}\ }\textbf {\bibinfo {volume}
  {32}},\ \bibinfo {pages} {024001} (\bibinfo {year} {2015})},\ \Eprint
  {https://arxiv.org/abs/1408.3978} {arXiv:1408.3978 [gr-qc]} \BibitemShut
  {NoStop}%
\bibitem [{\citenamefont {Aasi}\ \emph {et~al.}(2015)\citenamefont {Aasi} \emph
  {et~al.}}]{LIGOScientific:2014pky}%
  \BibitemOpen
  \bibfield  {author} {\bibinfo {author} {\bibfnamefont {J.}~\bibnamefont
  {Aasi}} \emph {et~al.} (\bibinfo {collaboration} {LIGO Scientific}),\
  }\bibfield  {title} {\bibinfo {title} {{Advanced LIGO}},\ }\href
  {https://doi.org/10.1088/0264-9381/32/7/074001} {\bibfield  {journal}
  {\bibinfo  {journal} {Class. Quant. Grav.}\ }\textbf {\bibinfo {volume}
  {32}},\ \bibinfo {pages} {074001} (\bibinfo {year} {2015})},\ \Eprint
  {https://arxiv.org/abs/1411.4547} {arXiv:1411.4547 [gr-qc]} \BibitemShut
  {NoStop}%
\bibitem [{\citenamefont {Akutsu}\ \emph {et~al.}(2021)\citenamefont {Akutsu}
  \emph {et~al.}}]{KAGRA:2020tym}%
  \BibitemOpen
  \bibfield  {author} {\bibinfo {author} {\bibfnamefont {T.}~\bibnamefont
  {Akutsu}} \emph {et~al.} (\bibinfo {collaboration} {KAGRA}),\ }\bibfield
  {title} {\bibinfo {title} {{Overview of KAGRA: Detector design and
  construction history}},\ }\href {https://doi.org/10.1093/ptep/ptaa125}
  {\bibfield  {journal} {\bibinfo  {journal} {PTEP}\ }\textbf {\bibinfo
  {volume} {2021}},\ \bibinfo {pages} {05A101} (\bibinfo {year} {2021})},\
  \Eprint {https://arxiv.org/abs/2005.05574} {arXiv:2005.05574
  [physics.ins-det]} \BibitemShut {NoStop}%
\bibitem [{\citenamefont {Abac}\ \emph
  {et~al.}(2026{\natexlab{b}})\citenamefont {Abac} \emph
  {et~al.}}]{LIGOScientific:2026ifv}%
  \BibitemOpen
  \bibfield  {author} {\bibinfo {author} {\bibfnamefont {A.~G.}\ \bibnamefont
  {Abac}} \emph {et~al.} (\bibinfo {collaboration} {LIGO Scientific, VIRGO,
  KAGRA}),\ }\bibfield  {title} {\bibinfo {title} {{GWTC-5.0: Methods for
  Identifying and Characterizing Gravitational-wave Transients}},\ }\href@noop
  {} {\  (\bibinfo {year} {2026}{\natexlab{b}})},\ \Eprint
  {https://arxiv.org/abs/2605.27224} {arXiv:2605.27224 [gr-qc]} \BibitemShut
  {NoStop}%
\bibitem [{\citenamefont {Abac}\ \emph
  {et~al.}(2026{\natexlab{c}})\citenamefont {Abac} \emph
  {et~al.}}]{GWTC6:methods}%
  \BibitemOpen
  \bibfield  {author} {\bibinfo {author} {\bibfnamefont {A.~G.}\ \bibnamefont
  {Abac}} \emph {et~al.} (\bibinfo {collaboration} {LIGO Scientific, VIRGO,
  KAGRA}),\ }\bibfield  {title} {\bibinfo {title} {{GWTC-6.0: Methods for
  Identifying and Characterizing Gravitational-wave Transients}},\ }\href@noop
  {} {\  (\bibinfo {year} {2026}{\natexlab{c}})},\ \bibinfo {note}
  {https://dcc.ligo.org/LIGO-P2600205/public}\BibitemShut {NoStop}%
\bibitem [{\citenamefont {Gupte}\ \emph {et~al.}(2026)\citenamefont {Gupte}
  \emph {et~al.}}]{Gupte:2026whi}%
  \BibitemOpen
  \bibfield  {author} {\bibinfo {author} {\bibfnamefont {N.}~\bibnamefont
  {Gupte}} \emph {et~al.},\ }\bibfield  {title} {\bibinfo {title}
  {{Eccentricity Constraints Disfavor Single-Single Capture in Nuclear Star
  Clusters as the Origin of all LIGO-Virgo-KAGRA Binary Black Holes}},\ }\href
  {https://doi.org/10.3847/1538-4357/ae9479} {\bibfield  {journal} {\bibinfo
  {journal} {Astrophys. J.}\ }\textbf {\bibinfo {volume} {1009}},\ \bibinfo
  {pages} {90} (\bibinfo {year} {2026})},\ \Eprint
  {https://arxiv.org/abs/2603.29019} {arXiv:2603.29019 [astro-ph.HE]}
  \BibitemShut {NoStop}%
\bibitem [{\citenamefont {Caldarola}\ \emph {et~al.}(2026)\citenamefont
  {Caldarola}, \citenamefont {Goyal}, \citenamefont {Gupte}, \citenamefont
  {Green},\ and\ \citenamefont {Zumalac{\'a}rregui}}]{Caldarola:2025oxr}%
  \BibitemOpen
  \bibfield  {author} {\bibinfo {author} {\bibfnamefont {M.}~\bibnamefont
  {Caldarola}}, \bibinfo {author} {\bibfnamefont {S.}~\bibnamefont {Goyal}},
  \bibinfo {author} {\bibfnamefont {N.}~\bibnamefont {Gupte}}, \bibinfo
  {author} {\bibfnamefont {S.~R.}\ \bibnamefont {Green}},\ and\ \bibinfo
  {author} {\bibfnamefont {M.}~\bibnamefont {Zumalac{\'a}rregui}},\ }\bibfield
  {title} {\bibinfo {title} {{Accelerated inference of microlensed
  gravitational waves with machine learning}},\ }\href
  {https://doi.org/10.1103/lvwm-d7fm} {\bibfield  {journal} {\bibinfo
  {journal} {Phys. Rev. D}\ }\textbf {\bibinfo {volume} {113}},\ \bibinfo
  {pages} {104073} (\bibinfo {year} {2026})},\ \Eprint
  {https://arxiv.org/abs/2511.08486} {arXiv:2511.08486 [astro-ph.CO]}
  \BibitemShut {NoStop}%
\bibitem [{\citenamefont {Chan}\ \emph
  {et~al.}(2026{\natexlab{a}})\citenamefont {Chan}, \citenamefont
  {Maga{\~n}a~Zertuche}, \citenamefont {Ezquiaga}, \citenamefont {Lo},
  \citenamefont {Vujeva},\ and\ \citenamefont {Bowman}}]{Chan:2025pdf}%
  \BibitemOpen
  \bibfield  {author} {\bibinfo {author} {\bibfnamefont {J.~C.~L.}\
  \bibnamefont {Chan}}, \bibinfo {author} {\bibfnamefont {L.}~\bibnamefont
  {Maga{\~n}a~Zertuche}}, \bibinfo {author} {\bibfnamefont {J.~M.}\
  \bibnamefont {Ezquiaga}}, \bibinfo {author} {\bibfnamefont {R.~K.~L.}\
  \bibnamefont {Lo}}, \bibinfo {author} {\bibfnamefont {L.}~\bibnamefont
  {Vujeva}},\ and\ \bibinfo {author} {\bibfnamefont {J.}~\bibnamefont
  {Bowman}},\ }\bibfield  {title} {\bibinfo {title} {{Identification and
  characterization of distorted gravitational waves by lensing using deep
  learning}},\ }\href {https://doi.org/10.1103/8cz1-kl6n} {\bibfield  {journal}
  {\bibinfo  {journal} {Phys. Rev. D}\ }\textbf {\bibinfo {volume} {113}},\
  \bibinfo {pages} {024041} (\bibinfo {year} {2026}{\natexlab{a}})},\ \Eprint
  {https://arxiv.org/abs/2511.07186} {arXiv:2511.07186 [gr-qc]} \BibitemShut
  {NoStop}%
\bibitem [{\citenamefont {Chan}\ \emph
  {et~al.}(2026{\natexlab{b}})\citenamefont {Chan}, \citenamefont {Ezquiaga},
  \citenamefont {Lo}, \citenamefont {Bowman}, \citenamefont
  {Maga{\~n}a~Zertuche},\ and\ \citenamefont {Vujeva}}]{Chan:2025kyu}%
  \BibitemOpen
  \bibfield  {author} {\bibinfo {author} {\bibfnamefont {J.~C.~L.}\
  \bibnamefont {Chan}}, \bibinfo {author} {\bibfnamefont {J.~M.}\ \bibnamefont
  {Ezquiaga}}, \bibinfo {author} {\bibfnamefont {R.~K.~L.}\ \bibnamefont {Lo}},
  \bibinfo {author} {\bibfnamefont {J.}~\bibnamefont {Bowman}}, \bibinfo
  {author} {\bibfnamefont {L.}~\bibnamefont {Maga{\~n}a~Zertuche}},\ and\
  \bibinfo {author} {\bibfnamefont {L.}~\bibnamefont {Vujeva}},\ }\bibfield
  {title} {\bibinfo {title} {{Discovering gravitational waveform distortions
  from lensing: A deep dive into GW231123}},\ }\href
  {https://doi.org/10.1103/5292-948q} {\bibfield  {journal} {\bibinfo
  {journal} {Phys. Rev. D}\ }\textbf {\bibinfo {volume} {114}},\ \bibinfo
  {pages} {L021502} (\bibinfo {year} {2026}{\natexlab{b}})},\ \Eprint
  {https://arxiv.org/abs/2512.16916} {arXiv:2512.16916 [gr-qc]} \BibitemShut
  {NoStop}%
\bibitem [{\citenamefont {Clyne}\ \emph {et~al.}(2026)\citenamefont {Clyne},
  \citenamefont {P{\"u}rrer}, \citenamefont {Gupte}, \citenamefont {Green},
  \citenamefont {Pompili},\ and\ \citenamefont {Kofler}}]{Clyne:2026ceu}%
  \BibitemOpen
  \bibfield  {author} {\bibinfo {author} {\bibfnamefont {S.}~\bibnamefont
  {Clyne}}, \bibinfo {author} {\bibfnamefont {M.}~\bibnamefont {P{\"u}rrer}},
  \bibinfo {author} {\bibfnamefont {N.}~\bibnamefont {Gupte}}, \bibinfo
  {author} {\bibfnamefont {S.~R.}\ \bibnamefont {Green}}, \bibinfo {author}
  {\bibfnamefont {L.}~\bibnamefont {Pompili}},\ and\ \bibinfo {author}
  {\bibfnamefont {A.}~\bibnamefont {Kofler}},\ }\bibfield  {title} {\bibinfo
  {title} {{Mapping Systematic Biases in Gravitational-Wave Parameter
  Estimation}},\ }\href@noop {} {\  (\bibinfo {year} {2026})},\ \Eprint
  {https://arxiv.org/abs/2612.04523} {arXiv:2612.04523 [gr-qc]} \BibitemShut
  {NoStop}%
\bibitem [{\citenamefont {Sun}\ \emph {et~al.}(2020)\citenamefont {Sun},
  \citenamefont {Wang}, \citenamefont {Liu}, \citenamefont {Miller},
  \citenamefont {Efros},\ and\ \citenamefont {Hardt}}]{sun2020test}%
  \BibitemOpen
  \bibfield  {author} {\bibinfo {author} {\bibfnamefont {Y.}~\bibnamefont
  {Sun}}, \bibinfo {author} {\bibfnamefont {X.}~\bibnamefont {Wang}}, \bibinfo
  {author} {\bibfnamefont {Z.}~\bibnamefont {Liu}}, \bibinfo {author}
  {\bibfnamefont {J.}~\bibnamefont {Miller}}, \bibinfo {author} {\bibfnamefont
  {A.}~\bibnamefont {Efros}},\ and\ \bibinfo {author} {\bibfnamefont
  {M.}~\bibnamefont {Hardt}},\ }\bibfield  {title} {\bibinfo {title} {Test-time
  training with self-supervision for generalization under distribution
  shifts},\ }in\ \href {https://proceedings.mlr.press/v119/sun20b.html} {\emph
  {\bibinfo {booktitle} {Proceedings of the 37th International Conference on
  Machine Learning}}},\ \bibinfo {series} {Proceedings of Machine Learning
  Research}, Vol.\ \bibinfo {volume} {119},\ \bibinfo {editor} {edited by\
  \bibinfo {editor} {\bibfnamefont {H.~D.}\ \bibnamefont {III}}\ and\ \bibinfo
  {editor} {\bibfnamefont {A.}~\bibnamefont {Singh}}}\ (\bibinfo  {publisher}
  {PMLR},\ \bibinfo {year} {2020})\ pp.\ \bibinfo {pages}
  {9229--9248}\BibitemShut {NoStop}%
\bibitem [{\citenamefont {Wang}\ \emph {et~al.}(2021)\citenamefont {Wang},
  \citenamefont {Shelhamer}, \citenamefont {Liu}, \citenamefont {Olshausen},\
  and\ \citenamefont {Darrell}}]{wang2021tent}%
  \BibitemOpen
  \bibfield  {author} {\bibinfo {author} {\bibfnamefont {D.}~\bibnamefont
  {Wang}}, \bibinfo {author} {\bibfnamefont {E.}~\bibnamefont {Shelhamer}},
  \bibinfo {author} {\bibfnamefont {S.}~\bibnamefont {Liu}}, \bibinfo {author}
  {\bibfnamefont {B.}~\bibnamefont {Olshausen}},\ and\ \bibinfo {author}
  {\bibfnamefont {T.}~\bibnamefont {Darrell}},\ }\bibfield  {title} {\bibinfo
  {title} {Tent: Fully test-time adaptation by entropy minimization},\ }in\
  \href {https://openreview.net/forum?id=uXl3bZLkr3c} {\emph {\bibinfo
  {booktitle} {International Conference on Learning Representations}}}\
  (\bibinfo {year} {2021})\BibitemShut {NoStop}%
\bibitem [{\citenamefont {Wei}\ \emph {et~al.}(2022)\citenamefont {Wei},
  \citenamefont {Wang}, \citenamefont {Schuurmans}, \citenamefont {Bosma},
  \citenamefont {Ichter}, \citenamefont {Xia}, \citenamefont {Chi},
  \citenamefont {Le},\ and\ \citenamefont {Zhou}}]{wei2022chain}%
  \BibitemOpen
  \bibfield  {author} {\bibinfo {author} {\bibfnamefont {J.}~\bibnamefont
  {Wei}}, \bibinfo {author} {\bibfnamefont {X.}~\bibnamefont {Wang}}, \bibinfo
  {author} {\bibfnamefont {D.}~\bibnamefont {Schuurmans}}, \bibinfo {author}
  {\bibfnamefont {M.}~\bibnamefont {Bosma}}, \bibinfo {author} {\bibfnamefont
  {B.}~\bibnamefont {Ichter}}, \bibinfo {author} {\bibfnamefont
  {F.}~\bibnamefont {Xia}}, \bibinfo {author} {\bibfnamefont {E.}~\bibnamefont
  {Chi}}, \bibinfo {author} {\bibfnamefont {Q.~V.}\ \bibnamefont {Le}},\ and\
  \bibinfo {author} {\bibfnamefont {D.}~\bibnamefont {Zhou}},\ }\bibfield
  {title} {\bibinfo {title} {Chain-of-thought prompting elicits reasoning in
  large language models},\ }in\ \href {https://doi.org/10.52202/068431-1800}
  {\emph {\bibinfo {booktitle} {Advances in Neural Information Processing
  Systems}}},\ Vol.~\bibinfo {volume} {35},\ \bibinfo {editor} {edited by\
  \bibinfo {editor} {\bibfnamefont {S.}~\bibnamefont {Koyejo}}, \bibinfo
  {editor} {\bibfnamefont {S.}~\bibnamefont {Mohamed}}, \bibinfo {editor}
  {\bibfnamefont {A.}~\bibnamefont {Agarwal}}, \bibinfo {editor} {\bibfnamefont
  {D.}~\bibnamefont {Belgrave}}, \bibinfo {editor} {\bibfnamefont
  {K.}~\bibnamefont {Cho}},\ and\ \bibinfo {editor} {\bibfnamefont
  {A.}~\bibnamefont {Oh}}}\ (\bibinfo  {publisher} {Curran Associates, Inc.},\
  \bibinfo {year} {2022})\ pp.\ \bibinfo {pages} {24824--24837}\BibitemShut
  {NoStop}%
\bibitem [{\citenamefont {Guo}\ \emph {et~al.}(2025)\citenamefont {Guo},
  \citenamefont {Yang}, \citenamefont {Zhang}, \citenamefont {Song},
  \citenamefont {Wang}, \citenamefont {Zhu}, \citenamefont {Xu}, \citenamefont
  {Zhang}, \citenamefont {Ma}, \citenamefont {Bi} \emph
  {et~al.}}]{guo2025deepseek}%
  \BibitemOpen
  \bibfield  {author} {\bibinfo {author} {\bibfnamefont {D.}~\bibnamefont
  {Guo}}, \bibinfo {author} {\bibfnamefont {D.}~\bibnamefont {Yang}}, \bibinfo
  {author} {\bibfnamefont {H.}~\bibnamefont {Zhang}}, \bibinfo {author}
  {\bibfnamefont {J.}~\bibnamefont {Song}}, \bibinfo {author} {\bibfnamefont
  {P.}~\bibnamefont {Wang}}, \bibinfo {author} {\bibfnamefont {Q.}~\bibnamefont
  {Zhu}}, \bibinfo {author} {\bibfnamefont {R.}~\bibnamefont {Xu}}, \bibinfo
  {author} {\bibfnamefont {R.}~\bibnamefont {Zhang}}, \bibinfo {author}
  {\bibfnamefont {S.}~\bibnamefont {Ma}}, \bibinfo {author} {\bibfnamefont
  {X.}~\bibnamefont {Bi}}, \emph {et~al.},\ }\bibfield  {title} {\bibinfo
  {title} {Deepseek-r1 incentivizes reasoning in llms through reinforcement
  learning},\ }\href@noop {} {\bibfield  {journal} {\bibinfo  {journal}
  {Nature}\ }\textbf {\bibinfo {volume} {645}},\ \bibinfo {pages} {633}
  (\bibinfo {year} {2025})}\BibitemShut {NoStop}%
\bibitem [{\citenamefont {Papamakarios}\ and\ \citenamefont
  {Murray}(2016)}]{papamakarios2016fast}%
  \BibitemOpen
  \bibfield  {author} {\bibinfo {author} {\bibfnamefont {G.}~\bibnamefont
  {Papamakarios}}\ and\ \bibinfo {author} {\bibfnamefont {I.}~\bibnamefont
  {Murray}},\ }\bibfield  {title} {\bibinfo {title} {Fast $\varepsilon$-free
  inference of simulation models with bayesian conditional density
  estimation},\ }in\ \href@noop {} {\emph {\bibinfo {booktitle} {Advances in
  neural information processing systems}}}\ (\bibinfo {year} {2016})\ \Eprint
  {https://arxiv.org/abs/1605.06376} {arXiv:1605.06376 [stat.ML]} \BibitemShut
  {NoStop}%
\bibitem [{\citenamefont {Lueckmann}\ \emph {et~al.}(2017)\citenamefont
  {Lueckmann}, \citenamefont {Gon{\c{c}}alves}, \citenamefont {Bassetto},
  \citenamefont {{\"O}cal}, \citenamefont {Nonnenmacher},\ and\ \citenamefont
  {Macke}}]{lueckmann2017flexible}%
  \BibitemOpen
  \bibfield  {author} {\bibinfo {author} {\bibfnamefont {J.-M.}\ \bibnamefont
  {Lueckmann}}, \bibinfo {author} {\bibfnamefont {P.~J.}\ \bibnamefont
  {Gon{\c{c}}alves}}, \bibinfo {author} {\bibfnamefont {G.}~\bibnamefont
  {Bassetto}}, \bibinfo {author} {\bibfnamefont {K.}~\bibnamefont {{\"O}cal}},
  \bibinfo {author} {\bibfnamefont {M.}~\bibnamefont {Nonnenmacher}},\ and\
  \bibinfo {author} {\bibfnamefont {J.~H.}\ \bibnamefont {Macke}},\ }\bibfield
  {title} {\bibinfo {title} {Flexible statistical inference for mechanistic
  models of neural dynamics},\ }in\ \href@noop {} {\emph {\bibinfo {booktitle}
  {Proceedings of the 31st International Conference on Neural Information
  Processing Systems}}}\ (\bibinfo {year} {2017})\ pp.\ \bibinfo {pages}
  {1289--1299}\BibitemShut {NoStop}%
\bibitem [{\citenamefont {Greenberg}\ \emph {et~al.}(2019)\citenamefont
  {Greenberg}, \citenamefont {Nonnenmacher},\ and\ \citenamefont
  {Macke}}]{greenberg2019automatic}%
  \BibitemOpen
  \bibfield  {author} {\bibinfo {author} {\bibfnamefont {D.}~\bibnamefont
  {Greenberg}}, \bibinfo {author} {\bibfnamefont {M.}~\bibnamefont
  {Nonnenmacher}},\ and\ \bibinfo {author} {\bibfnamefont {J.}~\bibnamefont
  {Macke}},\ }\bibfield  {title} {\bibinfo {title} {Automatic posterior
  transformation for likelihood-free inference},\ }in\ \href@noop {} {\emph
  {\bibinfo {booktitle} {International Conference on Machine Learning}}}\
  (\bibinfo {organization} {PMLR},\ \bibinfo {year} {2019})\ pp.\ \bibinfo
  {pages} {2404--2414}\BibitemShut {NoStop}%
\bibitem [{\citenamefont {Deistler}\ \emph {et~al.}(2022)\citenamefont
  {Deistler}, \citenamefont {Goncalves},\ and\ \citenamefont
  {Macke}}]{deistler2022truncated}%
  \BibitemOpen
  \bibfield  {author} {\bibinfo {author} {\bibfnamefont {M.}~\bibnamefont
  {Deistler}}, \bibinfo {author} {\bibfnamefont {P.~J.}\ \bibnamefont
  {Goncalves}},\ and\ \bibinfo {author} {\bibfnamefont {J.~H.}\ \bibnamefont
  {Macke}},\ }\bibfield  {title} {\bibinfo {title} {Truncated proposals for
  scalable and hassle-free simulation-based inference},\ }\href@noop {}
  {\bibfield  {journal} {\bibinfo  {journal} {Advances in Neural Information
  Processing Systems}\ }\textbf {\bibinfo {volume} {35}},\ \bibinfo {pages}
  {23135} (\bibinfo {year} {2022})}\BibitemShut {NoStop}%
\bibitem [{\citenamefont {Kolmus}\ \emph {et~al.}(2024)\citenamefont {Kolmus},
  \citenamefont {Janquart}, \citenamefont {Baka}, \citenamefont {van
  Laarhoven}, \citenamefont {Van Den~Broeck},\ and\ \citenamefont
  {Heskes}}]{Kolmus:2024scm}%
  \BibitemOpen
  \bibfield  {author} {\bibinfo {author} {\bibfnamefont {A.}~\bibnamefont
  {Kolmus}}, \bibinfo {author} {\bibfnamefont {J.}~\bibnamefont {Janquart}},
  \bibinfo {author} {\bibfnamefont {T.}~\bibnamefont {Baka}}, \bibinfo {author}
  {\bibfnamefont {T.}~\bibnamefont {van Laarhoven}}, \bibinfo {author}
  {\bibfnamefont {C.}~\bibnamefont {Van Den~Broeck}},\ and\ \bibinfo {author}
  {\bibfnamefont {T.}~\bibnamefont {Heskes}},\ }\bibfield  {title} {\bibinfo
  {title} {{Tuning neural posterior estimation for gravitational wave
  inference}},\ }\href@noop {} {\  (\bibinfo {year} {2024})},\ \Eprint
  {https://arxiv.org/abs/2403.02443} {arXiv:2403.02443 [astro-ph.IM]}
  \BibitemShut {NoStop}%
\bibitem [{\citenamefont {Pankow}\ \emph {et~al.}(2015)\citenamefont {Pankow},
  \citenamefont {Brady}, \citenamefont {Ochsner},\ and\ \citenamefont
  {O'Shaughnessy}}]{Pankow:2015cra}%
  \BibitemOpen
  \bibfield  {author} {\bibinfo {author} {\bibfnamefont {C.}~\bibnamefont
  {Pankow}}, \bibinfo {author} {\bibfnamefont {P.}~\bibnamefont {Brady}},
  \bibinfo {author} {\bibfnamefont {E.}~\bibnamefont {Ochsner}},\ and\ \bibinfo
  {author} {\bibfnamefont {R.}~\bibnamefont {O'Shaughnessy}},\ }\bibfield
  {title} {\bibinfo {title} {{Novel scheme for rapid parallel parameter
  estimation of gravitational waves from compact binary coalescences}},\ }\href
  {https://doi.org/10.1103/PhysRevD.92.023002} {\bibfield  {journal} {\bibinfo
  {journal} {Phys. Rev. D}\ }\textbf {\bibinfo {volume} {92}},\ \bibinfo
  {pages} {023002} (\bibinfo {year} {2015})},\ \Eprint
  {https://arxiv.org/abs/1502.04370} {arXiv:1502.04370 [gr-qc]} \BibitemShut
  {NoStop}%
\bibitem [{\citenamefont {Lange}\ \emph {et~al.}(2018)\citenamefont {Lange},
  \citenamefont {O'Shaughnessy},\ and\ \citenamefont {Rizzo}}]{Lange:2018pyp}%
  \BibitemOpen
  \bibfield  {author} {\bibinfo {author} {\bibfnamefont {J.}~\bibnamefont
  {Lange}}, \bibinfo {author} {\bibfnamefont {R.}~\bibnamefont
  {O'Shaughnessy}},\ and\ \bibinfo {author} {\bibfnamefont {M.}~\bibnamefont
  {Rizzo}},\ }\bibfield  {title} {\bibinfo {title} {{Rapid and accurate
  parameter inference for coalescing, precessing compact binaries}},\
  }\href@noop {} {\  (\bibinfo {year} {2018})},\ \Eprint
  {https://arxiv.org/abs/1805.10457} {arXiv:1805.10457 [gr-qc]} \BibitemShut
  {NoStop}%
\bibitem [{\citenamefont {Yallup}\ \emph {et~al.}(2026)\citenamefont {Yallup},
  \citenamefont {Prathaban}, \citenamefont {Alvey}, \citenamefont {Ng},
  \citenamefont {Wouters}, \citenamefont {Sarin},\ and\ \citenamefont
  {Handley}}]{Yallup:2026nqc}%
  \BibitemOpen
  \bibfield  {author} {\bibinfo {author} {\bibfnamefont {D.}~\bibnamefont
  {Yallup}}, \bibinfo {author} {\bibfnamefont {M.}~\bibnamefont {Prathaban}},
  \bibinfo {author} {\bibfnamefont {J.}~\bibnamefont {Alvey}}, \bibinfo
  {author} {\bibfnamefont {T.~C.~K.}\ \bibnamefont {Ng}}, \bibinfo {author}
  {\bibfnamefont {T.}~\bibnamefont {Wouters}}, \bibinfo {author} {\bibfnamefont
  {N.}~\bibnamefont {Sarin}},\ and\ \bibinfo {author} {\bibfnamefont
  {W.}~\bibnamefont {Handley}},\ }\bibfield  {title} {\bibinfo {title} {{Ab
  Initio Real-Time Gravitational-Wave Parameter Estimation}},\ }\href@noop {}
  {\  (\bibinfo {year} {2026})},\ \Eprint {https://arxiv.org/abs/2607.28265}
  {arXiv:2607.28265 [gr-qc]} \BibitemShut {NoStop}%
\bibitem [{\citenamefont {Veitch}\ and\ \citenamefont
  {Del~Pozzo}(2013)}]{veitch2013analytic}%
  \BibitemOpen
  \bibfield  {author} {\bibinfo {author} {\bibfnamefont {J.}~\bibnamefont
  {Veitch}}\ and\ \bibinfo {author} {\bibfnamefont {W.}~\bibnamefont
  {Del~Pozzo}},\ }\bibfield  {title} {\bibinfo {title} {Analytic
  marginalisation of phase parameter},\ }\href@noop {} {\bibfield  {journal}
  {\bibinfo  {journal} {URL: https://dcc.ligo.org/LIGO-T1300326/public}\ }
  (\bibinfo {year} {2013})}\BibitemShut {NoStop}%
\bibitem [{\citenamefont {Roulet}\ \emph {et~al.}(2024)\citenamefont {Roulet},
  \citenamefont {Mushkin}, \citenamefont {Wadekar}, \citenamefont {Venumadhav},
  \citenamefont {Zackay},\ and\ \citenamefont {Zaldarriaga}}]{Roulet:2024hwz}%
  \BibitemOpen
  \bibfield  {author} {\bibinfo {author} {\bibfnamefont {J.}~\bibnamefont
  {Roulet}}, \bibinfo {author} {\bibfnamefont {J.}~\bibnamefont {Mushkin}},
  \bibinfo {author} {\bibfnamefont {D.}~\bibnamefont {Wadekar}}, \bibinfo
  {author} {\bibfnamefont {T.}~\bibnamefont {Venumadhav}}, \bibinfo {author}
  {\bibfnamefont {B.}~\bibnamefont {Zackay}},\ and\ \bibinfo {author}
  {\bibfnamefont {M.}~\bibnamefont {Zaldarriaga}},\ }\bibfield  {title}
  {\bibinfo {title} {{Fast marginalization algorithm for optimizing
  gravitational wave detection, parameter estimation, and sky localization}},\
  }\href {https://doi.org/10.1103/PhysRevD.110.044010} {\bibfield  {journal}
  {\bibinfo  {journal} {Phys. Rev. D}\ }\textbf {\bibinfo {volume} {110}},\
  \bibinfo {pages} {044010} (\bibinfo {year} {2024})},\ \Eprint
  {https://arxiv.org/abs/2404.02435} {arXiv:2404.02435 [gr-qc]} \BibitemShut
  {NoStop}%
\bibitem [{\citenamefont {Andrieu}\ and\ \citenamefont
  {Roberts}(2009)}]{andrieu2009the}%
  \BibitemOpen
  \bibfield  {author} {\bibinfo {author} {\bibfnamefont {C.}~\bibnamefont
  {Andrieu}}\ and\ \bibinfo {author} {\bibfnamefont {G.}~\bibnamefont
  {Roberts}},\ }\bibfield  {title} {\bibinfo {title} {The pseudo-marginal
  approach for efficient monte carlo computations},\ }\href
  {https://doi.org/10.1214/07-AOS574} {\bibfield  {journal} {\bibinfo
  {journal} {The Annals of Statistics}\ }\textbf {\bibinfo {volume} {37}},\
  \bibinfo {pages} {697} (\bibinfo {year} {2009})}\BibitemShut {NoStop}%
\bibitem [{\citenamefont {Tran}\ \emph {et~al.}(2013)\citenamefont {Tran},
  \citenamefont {Scharth}, \citenamefont {Pitt},\ and\ \citenamefont
  {Kohn}}]{tran2013importance}%
  \BibitemOpen
  \bibfield  {author} {\bibinfo {author} {\bibfnamefont {M.-N.}\ \bibnamefont
  {Tran}}, \bibinfo {author} {\bibfnamefont {M.}~\bibnamefont {Scharth}},
  \bibinfo {author} {\bibfnamefont {M.~K.}\ \bibnamefont {Pitt}},\ and\
  \bibinfo {author} {\bibfnamefont {R.}~\bibnamefont {Kohn}},\ }\bibfield
  {title} {\bibinfo {title} {Importance sampling squared for bayesian inference
  in latent variable models},\ }\href@noop {} {\bibfield  {journal} {\bibinfo
  {journal} {arXiv preprint arXiv:1309.3339}\ } (\bibinfo {year}
  {2013})}\BibitemShut {NoStop}%
\bibitem [{\citenamefont {Vehtari}\ \emph {et~al.}(2024)\citenamefont
  {Vehtari}, \citenamefont {Simpson}, \citenamefont {Gelman}, \citenamefont
  {Yao},\ and\ \citenamefont {Gabry}}]{vehtari2024pareto}%
  \BibitemOpen
  \bibfield  {author} {\bibinfo {author} {\bibfnamefont {A.}~\bibnamefont
  {Vehtari}}, \bibinfo {author} {\bibfnamefont {D.}~\bibnamefont {Simpson}},
  \bibinfo {author} {\bibfnamefont {A.}~\bibnamefont {Gelman}}, \bibinfo
  {author} {\bibfnamefont {Y.}~\bibnamefont {Yao}},\ and\ \bibinfo {author}
  {\bibfnamefont {J.}~\bibnamefont {Gabry}},\ }\bibfield  {title} {\bibinfo
  {title} {Pareto smoothed importance sampling},\ }\href@noop {} {\bibfield
  {journal} {\bibinfo  {journal} {Journal of Machine Learning Research}\
  }\textbf {\bibinfo {volume} {25}},\ \bibinfo {pages} {1} (\bibinfo {year}
  {2024})}\BibitemShut {NoStop}%
\bibitem [{\citenamefont {CORNUET}\ \emph {et~al.}(2012)\citenamefont
  {CORNUET}, \citenamefont {MARIN}, \citenamefont {Mira},\ and\ \citenamefont
  {Robert}}]{cornuet2012adaptive}%
  \BibitemOpen
  \bibfield  {author} {\bibinfo {author} {\bibfnamefont {J.-M.}\ \bibnamefont
  {CORNUET}}, \bibinfo {author} {\bibfnamefont {J.-M.}\ \bibnamefont {MARIN}},
  \bibinfo {author} {\bibfnamefont {A.}~\bibnamefont {Mira}},\ and\ \bibinfo
  {author} {\bibfnamefont {C.~P.}\ \bibnamefont {Robert}},\ }\bibfield  {title}
  {\bibinfo {title} {Adaptive multiple importance sampling},\ }\href@noop {}
  {\bibfield  {journal} {\bibinfo  {journal} {Scandinavian Journal of
  Statistics}\ }\textbf {\bibinfo {volume} {39}},\ \bibinfo {pages} {798}
  (\bibinfo {year} {2012})}\BibitemShut {NoStop}%
\bibitem [{\citenamefont {Owen}\ and\ \citenamefont
  {Zhou}(2000)}]{owen2000safe}%
  \BibitemOpen
  \bibfield  {author} {\bibinfo {author} {\bibfnamefont {A.}~\bibnamefont
  {Owen}}\ and\ \bibinfo {author} {\bibfnamefont {Y.}~\bibnamefont {Zhou}},\
  }\bibfield  {title} {\bibinfo {title} {Safe and effective importance
  sampling},\ }\href@noop {} {\bibfield  {journal} {\bibinfo  {journal}
  {Journal of the American Statistical Association}\ }\textbf {\bibinfo
  {volume} {95}},\ \bibinfo {pages} {135} (\bibinfo {year} {2000})}\BibitemShut
  {NoStop}%
\bibitem [{\citenamefont {Abac}\ \emph
  {et~al.}(2026{\natexlab{d}})\citenamefont {Abac} \emph
  {et~al.}}]{LIGOScientific:2026wfs}%
  \BibitemOpen
  \bibfield  {author} {\bibinfo {author} {\bibfnamefont {A.~G.}\ \bibnamefont
  {Abac}} \emph {et~al.} (\bibinfo {collaboration} {LIGO Scientific, VIRGO,
  KAGRA}),\ }\bibfield  {title} {\bibinfo {title} {{GWTC-5.0: Observations from
  the Second Part of the Fourth LIGO-Virgo-KAGRA Observing Run and Updates to
  the Gravitational-Wave Transient Catalog}},\ }\href@noop {} {\  (\bibinfo
  {year} {2026}{\natexlab{d}})},\ \Eprint {https://arxiv.org/abs/2605.27225}
  {arXiv:2605.27225 [gr-qc]} \BibitemShut {NoStop}%
\bibitem [{\citenamefont {Abbott}\ \emph
  {et~al.}(2023{\natexlab{a}})\citenamefont {Abbott} \emph
  {et~al.}}]{KAGRA:2023pio}%
  \BibitemOpen
  \bibfield  {author} {\bibinfo {author} {\bibfnamefont {R.}~\bibnamefont
  {Abbott}} \emph {et~al.} (\bibinfo {collaboration} {KAGRA, VIRGO, LIGO
  Scientific}),\ }\bibfield  {title} {\bibinfo {title} {{Open Data from the
  Third Observing Run of LIGO, Virgo, KAGRA, and GEO}},\ }\href
  {https://doi.org/10.3847/1538-4365/acdc9f} {\bibfield  {journal} {\bibinfo
  {journal} {Astrophys. J. Suppl.}\ }\textbf {\bibinfo {volume} {267}},\
  \bibinfo {pages} {29} (\bibinfo {year} {2023}{\natexlab{a}})},\ \Eprint
  {https://arxiv.org/abs/2302.03676} {arXiv:2302.03676 [gr-qc]} \BibitemShut
  {NoStop}%
\bibitem [{\citenamefont {Abbott}\ \emph {et~al.}(2024)\citenamefont {Abbott}
  \emph {et~al.}}]{LIGOScientific:2021usb}%
  \BibitemOpen
  \bibfield  {author} {\bibinfo {author} {\bibfnamefont {R.}~\bibnamefont
  {Abbott}} \emph {et~al.} (\bibinfo {collaboration} {LIGO Scientific,
  VIRGO}),\ }\bibfield  {title} {\bibinfo {title} {{GWTC-2.1: Deep extended
  catalog of compact binary coalescences observed by LIGO and Virgo during the
  first half of the third observing run}},\ }\href
  {https://doi.org/10.1103/PhysRevD.109.022001} {\bibfield  {journal} {\bibinfo
   {journal} {Phys. Rev. D}\ }\textbf {\bibinfo {volume} {109}},\ \bibinfo
  {pages} {022001} (\bibinfo {year} {2024})},\ \Eprint
  {https://arxiv.org/abs/2108.01045} {arXiv:2108.01045 [gr-qc]} \BibitemShut
  {NoStop}%
\bibitem [{\citenamefont {Abbott}\ \emph
  {et~al.}(2023{\natexlab{b}})\citenamefont {Abbott} \emph
  {et~al.}}]{KAGRA:2021vkt}%
  \BibitemOpen
  \bibfield  {author} {\bibinfo {author} {\bibfnamefont {R.}~\bibnamefont
  {Abbott}} \emph {et~al.} (\bibinfo {collaboration} {KAGRA, VIRGO, LIGO
  Scientific}),\ }\bibfield  {title} {\bibinfo {title} {{GWTC-3: Compact Binary
  Coalescences Observed by LIGO and Virgo during the Second Part of the Third
  Observing Run}},\ }\href {https://doi.org/10.1103/PhysRevX.13.041039}
  {\bibfield  {journal} {\bibinfo  {journal} {Phys. Rev. X}\ }\textbf {\bibinfo
  {volume} {13}},\ \bibinfo {pages} {041039} (\bibinfo {year}
  {2023}{\natexlab{b}})},\ \Eprint {https://arxiv.org/abs/2111.03606}
  {arXiv:2111.03606 [gr-qc]} \BibitemShut {NoStop}%
\bibitem [{\citenamefont {Pratten}\ \emph {et~al.}(2021)\citenamefont {Pratten}
  \emph {et~al.}}]{Pratten:2020ceb}%
  \BibitemOpen
  \bibfield  {author} {\bibinfo {author} {\bibfnamefont {G.}~\bibnamefont
  {Pratten}} \emph {et~al.},\ }\bibfield  {title} {\bibinfo {title}
  {{Computationally efficient models for the dominant and subdominant harmonic
  modes of precessing binary black holes}},\ }\href
  {https://doi.org/10.1103/PhysRevD.103.104056} {\bibfield  {journal} {\bibinfo
   {journal} {Phys. Rev. D}\ }\textbf {\bibinfo {volume} {103}},\ \bibinfo
  {pages} {104056} (\bibinfo {year} {2021})},\ \Eprint
  {https://arxiv.org/abs/2004.06503} {arXiv:2004.06503 [gr-qc]} \BibitemShut
  {NoStop}%
\bibitem [{\citenamefont {Colleoni}\ \emph {et~al.}(2025)\citenamefont
  {Colleoni}, \citenamefont {Vidal}, \citenamefont {Garc{\'\i}a-Quir{\'o}s},
  \citenamefont {Ak{\c{c}}ay},\ and\ \citenamefont {Bera}}]{Colleoni:2024knd}%
  \BibitemOpen
  \bibfield  {author} {\bibinfo {author} {\bibfnamefont {M.}~\bibnamefont
  {Colleoni}}, \bibinfo {author} {\bibfnamefont {F.~A.~R.}\ \bibnamefont
  {Vidal}}, \bibinfo {author} {\bibfnamefont {C.}~\bibnamefont
  {Garc{\'\i}a-Quir{\'o}s}}, \bibinfo {author} {\bibfnamefont {S.}~\bibnamefont
  {Ak{\c{c}}ay}},\ and\ \bibinfo {author} {\bibfnamefont {S.}~\bibnamefont
  {Bera}},\ }\bibfield  {title} {\bibinfo {title} {{Fast frequency-domain
  gravitational waveforms for precessing binaries with a new twist}},\ }\href
  {https://doi.org/10.1103/PhysRevD.111.104019} {\bibfield  {journal} {\bibinfo
   {journal} {Phys. Rev. D}\ }\textbf {\bibinfo {volume} {111}},\ \bibinfo
  {pages} {104019} (\bibinfo {year} {2025})},\ \Eprint
  {https://arxiv.org/abs/2412.16721} {arXiv:2412.16721 [gr-qc]} \BibitemShut
  {NoStop}%
\bibitem [{\citenamefont {Abac}\ \emph
  {et~al.}(2026{\natexlab{e}})\citenamefont {Abac} \emph
  {et~al.}}]{LIGOScientific:2026jgl}%
  \BibitemOpen
  \bibfield  {author} {\bibinfo {author} {\bibfnamefont {A.~G.}\ \bibnamefont
  {Abac}} \emph {et~al.} (\bibinfo {collaboration} {LIGO Scientific, VIRGO,
  KAGRA}),\ }\bibfield  {title} {\bibinfo {title} {{Open Data from LIGO, Virgo,
  and KAGRA through the Second Part of the Fourth Observing Run}},\ }\href@noop
  {} {\  (\bibinfo {year} {2026}{\natexlab{e}})},\ \Eprint
  {https://arxiv.org/abs/2605.27090} {arXiv:2605.27090 [gr-qc]} \BibitemShut
  {NoStop}%
\bibitem [{\citenamefont {Ramos-Buades}\ \emph {et~al.}(2023)\citenamefont
  {Ramos-Buades}, \citenamefont {Buonanno}, \citenamefont {Estell{\'e}s},
  \citenamefont {Khalil}, \citenamefont {Mihaylov}, \citenamefont {Ossokine},
  \citenamefont {Pompili},\ and\ \citenamefont
  {Shiferaw}}]{Ramos-Buades:2023ehm}%
  \BibitemOpen
  \bibfield  {author} {\bibinfo {author} {\bibfnamefont {A.}~\bibnamefont
  {Ramos-Buades}}, \bibinfo {author} {\bibfnamefont {A.}~\bibnamefont
  {Buonanno}}, \bibinfo {author} {\bibfnamefont {H.}~\bibnamefont
  {Estell{\'e}s}}, \bibinfo {author} {\bibfnamefont {M.}~\bibnamefont
  {Khalil}}, \bibinfo {author} {\bibfnamefont {D.~P.}\ \bibnamefont
  {Mihaylov}}, \bibinfo {author} {\bibfnamefont {S.}~\bibnamefont {Ossokine}},
  \bibinfo {author} {\bibfnamefont {L.}~\bibnamefont {Pompili}},\ and\ \bibinfo
  {author} {\bibfnamefont {M.}~\bibnamefont {Shiferaw}},\ }\bibfield  {title}
  {\bibinfo {title} {{Next generation of accurate and efficient multipolar
  precessing-spin effective-one-body waveforms for binary black holes}},\
  }\href {https://doi.org/10.1103/PhysRevD.108.124037} {\bibfield  {journal}
  {\bibinfo  {journal} {Phys. Rev. D}\ }\textbf {\bibinfo {volume} {108}},\
  \bibinfo {pages} {124037} (\bibinfo {year} {2023})},\ \Eprint
  {https://arxiv.org/abs/2303.18046} {arXiv:2303.18046 [gr-qc]} \BibitemShut
  {NoStop}%
\bibitem [{\citenamefont {Pompili}\ \emph {et~al.}(2023)\citenamefont {Pompili}
  \emph {et~al.}}]{Pompili:2023tna}%
  \BibitemOpen
  \bibfield  {author} {\bibinfo {author} {\bibfnamefont {L.}~\bibnamefont
  {Pompili}} \emph {et~al.},\ }\bibfield  {title} {\bibinfo {title} {{Laying
  the foundation of the effective-one-body waveform models SEOBNRv5: Improved
  accuracy and efficiency for spinning nonprecessing binary black holes}},\
  }\href {https://doi.org/10.1103/PhysRevD.108.124035} {\bibfield  {journal}
  {\bibinfo  {journal} {Phys. Rev. D}\ }\textbf {\bibinfo {volume} {108}},\
  \bibinfo {pages} {124035} (\bibinfo {year} {2023})},\ \Eprint
  {https://arxiv.org/abs/2303.18039} {arXiv:2303.18039 [gr-qc]} \BibitemShut
  {NoStop}%
\bibitem [{\citenamefont {Mihaylov}\ \emph {et~al.}(2023)\citenamefont
  {Mihaylov}, \citenamefont {Ossokine}, \citenamefont {Buonanno}, \citenamefont
  {Estelles}, \citenamefont {Pompili}, \citenamefont {P{\"u}rrer},\ and\
  \citenamefont {Ramos-Buades}}]{Mihaylov:2023bkc}%
  \BibitemOpen
  \bibfield  {author} {\bibinfo {author} {\bibfnamefont {D.~P.}\ \bibnamefont
  {Mihaylov}}, \bibinfo {author} {\bibfnamefont {S.}~\bibnamefont {Ossokine}},
  \bibinfo {author} {\bibfnamefont {A.}~\bibnamefont {Buonanno}}, \bibinfo
  {author} {\bibfnamefont {H.}~\bibnamefont {Estelles}}, \bibinfo {author}
  {\bibfnamefont {L.}~\bibnamefont {Pompili}}, \bibinfo {author} {\bibfnamefont
  {M.}~\bibnamefont {P{\"u}rrer}},\ and\ \bibinfo {author} {\bibfnamefont
  {A.}~\bibnamefont {Ramos-Buades}},\ }\bibfield  {title} {\bibinfo {title}
  {{pySEOBNR: a software package for the next generation of effective-one-body
  multipolar waveform models}},\ }\href@noop {} {\  (\bibinfo {year} {2023})},\
  \Eprint {https://arxiv.org/abs/2303.18203} {arXiv:2303.18203 [gr-qc]}
  \BibitemShut {NoStop}%
\bibitem [{\citenamefont {Estell{\'e}s}\ \emph {et~al.}(2026)\citenamefont
  {Estell{\'e}s}, \citenamefont {Buonanno}, \citenamefont {Enficiaud},
  \citenamefont {Foo},\ and\ \citenamefont {Pompili}}]{Estelles:2025zah}%
  \BibitemOpen
  \bibfield  {author} {\bibinfo {author} {\bibfnamefont {H.}~\bibnamefont
  {Estell{\'e}s}}, \bibinfo {author} {\bibfnamefont {A.}~\bibnamefont
  {Buonanno}}, \bibinfo {author} {\bibfnamefont {R.}~\bibnamefont {Enficiaud}},
  \bibinfo {author} {\bibfnamefont {C.}~\bibnamefont {Foo}},\ and\ \bibinfo
  {author} {\bibfnamefont {L.}~\bibnamefont {Pompili}},\ }\bibfield  {title}
  {\bibinfo {title} {{Adding equatorial-asymmetric effects for spin-precessing
  binaries into the seobnrv5phm waveform model}},\ }\href
  {https://doi.org/10.1103/pjbd-pjxn} {\bibfield  {journal} {\bibinfo
  {journal} {Phys. Rev. D}\ }\textbf {\bibinfo {volume} {113}},\ \bibinfo
  {pages} {044049} (\bibinfo {year} {2026})},\ \Eprint
  {https://arxiv.org/abs/2506.19911} {arXiv:2506.19911 [gr-qc]} \BibitemShut
  {NoStop}%
\bibitem [{\citenamefont {Khan}\ \emph {et~al.}(2016)\citenamefont {Khan},
  \citenamefont {Husa}, \citenamefont {Hannam}, \citenamefont {Ohme},
  \citenamefont {P\"urrer}, \citenamefont {Forteza},\ and\ \citenamefont
  {Boh\'e}}]{Khan:2015jqa}%
  \BibitemOpen
  \bibfield  {author} {\bibinfo {author} {\bibfnamefont {S.}~\bibnamefont
  {Khan}}, \bibinfo {author} {\bibfnamefont {S.}~\bibnamefont {Husa}}, \bibinfo
  {author} {\bibfnamefont {M.}~\bibnamefont {Hannam}}, \bibinfo {author}
  {\bibfnamefont {F.}~\bibnamefont {Ohme}}, \bibinfo {author} {\bibfnamefont
  {M.}~\bibnamefont {P\"urrer}}, \bibinfo {author} {\bibfnamefont {X.~J.}\
  \bibnamefont {Forteza}},\ and\ \bibinfo {author} {\bibfnamefont
  {A.}~\bibnamefont {Boh\'e}},\ }\bibfield  {title} {\bibinfo {title}
  {{Frequency-domain gravitational waves from nonprecessing black-hole
  binaries. II. A phenomenological model for the advanced detector era}},\
  }\href {https://doi.org/10.1103/PhysRevD.93.044007} {\bibfield  {journal}
  {\bibinfo  {journal} {Phys. Rev.}\ }\textbf {\bibinfo {volume} {D93}},\
  \bibinfo {pages} {044007} (\bibinfo {year} {2016})},\ \Eprint
  {https://arxiv.org/abs/1508.07253} {arXiv:1508.07253 [gr-qc]} \BibitemShut
  {NoStop}%
%%CITATION = ARXIV:1508.07253;%%
\bibitem [{\citenamefont {Hannam}\ \emph {et~al.}(2014)\citenamefont {Hannam},
  \citenamefont {Schmidt}, \citenamefont {Boh\'e}, \citenamefont {Haegel},
  \citenamefont {Husa}, \citenamefont {Ohme}, \citenamefont {Pratten},\ and\
  \citenamefont {P\"urrer}}]{Hannam:2013oca}%
  \BibitemOpen
  \bibfield  {author} {\bibinfo {author} {\bibfnamefont {M.}~\bibnamefont
  {Hannam}}, \bibinfo {author} {\bibfnamefont {P.}~\bibnamefont {Schmidt}},
  \bibinfo {author} {\bibfnamefont {A.}~\bibnamefont {Boh\'e}}, \bibinfo
  {author} {\bibfnamefont {L.}~\bibnamefont {Haegel}}, \bibinfo {author}
  {\bibfnamefont {S.}~\bibnamefont {Husa}}, \bibinfo {author} {\bibfnamefont
  {F.}~\bibnamefont {Ohme}}, \bibinfo {author} {\bibfnamefont {G.}~\bibnamefont
  {Pratten}},\ and\ \bibinfo {author} {\bibfnamefont {M.}~\bibnamefont
  {P\"urrer}},\ }\bibfield  {title} {\bibinfo {title} {Simple model of complete
  precessing black-hole-binary gravitational waveforms},\ }\href
  {https://doi.org/10.1103/PhysRevLett.113.151101} {\bibfield  {journal}
  {\bibinfo  {journal} {Phys. Rev. Lett.}\ }\textbf {\bibinfo {volume} {113}},\
  \bibinfo {pages} {151101} (\bibinfo {year} {2014})}\BibitemShut {NoStop}%
\bibitem [{\citenamefont {Abbott}\ \emph {et~al.}(2021)\citenamefont {Abbott}
  \emph {et~al.}}]{LIGOScientific:2021qlt}%
  \BibitemOpen
  \bibfield  {author} {\bibinfo {author} {\bibfnamefont {R.}~\bibnamefont
  {Abbott}} \emph {et~al.} (\bibinfo {collaboration} {LIGO Scientific, KAGRA,
  VIRGO}),\ }\bibfield  {title} {\bibinfo {title} {{Observation of
  Gravitational Waves from Two Neutron Star{\textendash}Black Hole
  Coalescences}},\ }\href {https://doi.org/10.3847/2041-8213/ac082e} {\bibfield
   {journal} {\bibinfo  {journal} {Astrophys. J. Lett.}\ }\textbf {\bibinfo
  {volume} {915}},\ \bibinfo {pages} {L5} (\bibinfo {year} {2021})},\ \Eprint
  {https://arxiv.org/abs/2106.15163} {arXiv:2106.15163 [astro-ph.HE]}
  \BibitemShut {NoStop}%
\bibitem [{\citenamefont {Hoy}\ \emph {et~al.}(2026)\citenamefont {Hoy},
  \citenamefont {Bondarescu}, \citenamefont {Lundgren},\ and\ \citenamefont
  {Nuttall}}]{Hoy:2026dkr}%
  \BibitemOpen
  \bibfield  {author} {\bibinfo {author} {\bibfnamefont {C.}~\bibnamefont
  {Hoy}}, \bibinfo {author} {\bibfnamefont {R.}~\bibnamefont {Bondarescu}},
  \bibinfo {author} {\bibfnamefont {A.}~\bibnamefont {Lundgren}},\ and\
  \bibinfo {author} {\bibfnamefont {L.~K.}\ \bibnamefont {Nuttall}},\
  }\bibfield  {title} {\bibinfo {title} {{A parametric signal plus noise
  inference framework for short duration non-Gaussian noise transients}},\
  }\href@noop {} {\  (\bibinfo {year} {2026})},\ \Eprint
  {https://arxiv.org/abs/2606.31304} {arXiv:2606.31304 [gr-qc]} \BibitemShut
  {NoStop}%
\bibitem [{\citenamefont {Cheung}\ \emph {et~al.}(2026)\citenamefont {Cheung},
  \citenamefont {Udall}, \citenamefont {Davis}, \citenamefont {Lasky},\ and\
  \citenamefont {Thrane}}]{Cheung:2026myt}%
  \BibitemOpen
  \bibfield  {author} {\bibinfo {author} {\bibfnamefont {S.~Y.}\ \bibnamefont
  {Cheung}}, \bibinfo {author} {\bibfnamefont {R.}~\bibnamefont {Udall}},
  \bibinfo {author} {\bibfnamefont {D.}~\bibnamefont {Davis}}, \bibinfo
  {author} {\bibfnamefont {P.~D.}\ \bibnamefont {Lasky}},\ and\ \bibinfo
  {author} {\bibfnamefont {E.}~\bibnamefont {Thrane}},\ }\bibfield  {title}
  {\bibinfo {title} {{Joint inference for gravitational-wave signal and noise
  glitch: Method and application}},\ }\href {https://doi.org/10.1103/hml4-nlg8}
  {\bibfield  {journal} {\bibinfo  {journal} {Phys. Rev. D}\ }\textbf {\bibinfo
  {volume} {114}},\ \bibinfo {pages} {123013} (\bibinfo {year} {2026})},\
  \Eprint {https://arxiv.org/abs/2607.09111} {arXiv:2607.09111 [gr-qc]}
  \BibitemShut {NoStop}%
\bibitem [{\citenamefont {Hourihane}\ \emph {et~al.}(2022)\citenamefont
  {Hourihane}, \citenamefont {Chatziioannou}, \citenamefont {Wijngaarden},
  \citenamefont {Davis}, \citenamefont {Littenberg},\ and\ \citenamefont
  {Cornish}}]{Hourihane:2022doe}%
  \BibitemOpen
  \bibfield  {author} {\bibinfo {author} {\bibfnamefont {S.}~\bibnamefont
  {Hourihane}}, \bibinfo {author} {\bibfnamefont {K.}~\bibnamefont
  {Chatziioannou}}, \bibinfo {author} {\bibfnamefont {M.}~\bibnamefont
  {Wijngaarden}}, \bibinfo {author} {\bibfnamefont {D.}~\bibnamefont {Davis}},
  \bibinfo {author} {\bibfnamefont {T.}~\bibnamefont {Littenberg}},\ and\
  \bibinfo {author} {\bibfnamefont {N.}~\bibnamefont {Cornish}},\ }\bibfield
  {title} {\bibinfo {title} {{Accurate modeling and mitigation of overlapping
  signals and glitches in gravitational-wave data}},\ }\href
  {https://doi.org/10.1103/PhysRevD.106.042006} {\bibfield  {journal} {\bibinfo
   {journal} {Phys. Rev. D}\ }\textbf {\bibinfo {volume} {106}},\ \bibinfo
  {pages} {042006} (\bibinfo {year} {2022})},\ \Eprint
  {https://arxiv.org/abs/2205.13580} {arXiv:2205.13580 [gr-qc]} \BibitemShut
  {NoStop}%
\bibitem [{\citenamefont {Pompili}\ \emph {et~al.}(2026)\citenamefont
  {Pompili}, \citenamefont {Gupte}, \citenamefont {Gamboa}, \citenamefont
  {Udall},\ and\ \citenamefont {Buonanno}}]{Pompili:2026tbd}%
  \BibitemOpen
  \bibfield  {author} {\bibinfo {author} {\bibfnamefont {L.}~\bibnamefont
  {Pompili}}, \bibinfo {author} {\bibfnamefont {N.}~\bibnamefont {Gupte}},
  \bibinfo {author} {\bibfnamefont {A.}~\bibnamefont {Gamboa}}, \bibinfo
  {author} {\bibfnamefont {R.}~\bibnamefont {Udall}},\ and\ \bibinfo {author}
  {\bibfnamefont {A.}~\bibnamefont {Buonanno}},\ }\bibfield  {title} {\bibinfo
  {title} {{Robust evidence for orbital eccentricity in GW200129}},\
  }\href@noop {} {\  (\bibinfo {year} {2026})},\ \Eprint
  {https://arxiv.org/abs/2612.24350} {arXiv:2612.24350 [gr-qc]} \BibitemShut
  {NoStop}%
\bibitem [{\citenamefont {Gamboa}\ \emph {et~al.}(2026)\citenamefont {Gamboa},
  \citenamefont {Pompili}, \citenamefont {Buonanno}, \citenamefont
  {Sebastiani}, \citenamefont {Enficiaud}, \citenamefont {Boyle}, \citenamefont
  {Kidder}, \citenamefont {Pfeiffer}, \citenamefont {Ramos-Buades},\ and\
  \citenamefont {Scheel}}]{Gamboa:2026ybr}%
  \BibitemOpen
  \bibfield  {author} {\bibinfo {author} {\bibfnamefont {A.}~\bibnamefont
  {Gamboa}}, \bibinfo {author} {\bibfnamefont {L.}~\bibnamefont {Pompili}},
  \bibinfo {author} {\bibfnamefont {A.}~\bibnamefont {Buonanno}}, \bibinfo
  {author} {\bibfnamefont {L.}~\bibnamefont {Sebastiani}}, \bibinfo {author}
  {\bibfnamefont {R.}~\bibnamefont {Enficiaud}}, \bibinfo {author}
  {\bibfnamefont {M.}~\bibnamefont {Boyle}}, \bibinfo {author} {\bibfnamefont
  {L.~E.}\ \bibnamefont {Kidder}}, \bibinfo {author} {\bibfnamefont {H.~P.}\
  \bibnamefont {Pfeiffer}}, \bibinfo {author} {\bibfnamefont {A.}~\bibnamefont
  {Ramos-Buades}},\ and\ \bibinfo {author} {\bibfnamefont {M.~A.}\ \bibnamefont
  {Scheel}},\ }\bibfield  {title} {\bibinfo {title} {{Enabling
  gravitational-wave astronomy with spin-precessing black holes on generic
  orbits}},\ }\href@noop {} {\  (\bibinfo {year} {2026})},\ \Eprint
  {https://arxiv.org/abs/2609.01568} {arXiv:2609.01568 [gr-qc]} \BibitemShut
  {NoStop}%
\bibitem [{\citenamefont {M{\"u}ller}\ \emph {et~al.}(2019)\citenamefont
  {M{\"u}ller}, \citenamefont {McWilliams}, \citenamefont {Rousselle},
  \citenamefont {Gross},\ and\ \citenamefont {Nov{\'a}k}}]{muller2019neural}%
  \BibitemOpen
  \bibfield  {author} {\bibinfo {author} {\bibfnamefont {T.}~\bibnamefont
  {M{\"u}ller}}, \bibinfo {author} {\bibfnamefont {B.}~\bibnamefont
  {McWilliams}}, \bibinfo {author} {\bibfnamefont {F.}~\bibnamefont
  {Rousselle}}, \bibinfo {author} {\bibfnamefont {M.}~\bibnamefont {Gross}},\
  and\ \bibinfo {author} {\bibfnamefont {J.}~\bibnamefont {Nov{\'a}k}},\
  }\bibfield  {title} {\bibinfo {title} {Neural importance sampling},\
  }\href@noop {} {\bibfield  {journal} {\bibinfo  {journal} {ACM Transactions
  on Graphics (TOG)}\ }\textbf {\bibinfo {volume} {38}},\ \bibinfo {pages} {1}
  (\bibinfo {year} {2019})}\BibitemShut {NoStop}%
\bibitem [{\citenamefont {Midgley}\ \emph {et~al.}(2022)\citenamefont
  {Midgley}, \citenamefont {Stimper}, \citenamefont {Simm}, \citenamefont
  {Sch{\"o}lkopf},\ and\ \citenamefont
  {Hern{\'a}ndez-Lobato}}]{midgley2022flow}%
  \BibitemOpen
  \bibfield  {author} {\bibinfo {author} {\bibfnamefont {L.~I.}\ \bibnamefont
  {Midgley}}, \bibinfo {author} {\bibfnamefont {V.}~\bibnamefont {Stimper}},
  \bibinfo {author} {\bibfnamefont {G.~N.}\ \bibnamefont {Simm}}, \bibinfo
  {author} {\bibfnamefont {B.}~\bibnamefont {Sch{\"o}lkopf}},\ and\ \bibinfo
  {author} {\bibfnamefont {J.~M.}\ \bibnamefont {Hern{\'a}ndez-Lobato}},\
  }\bibfield  {title} {\bibinfo {title} {Flow annealed importance sampling
  bootstrap},\ }\href@noop {} {\bibfield  {journal} {\bibinfo  {journal} {arXiv
  preprint arXiv:2208.01893}\ } (\bibinfo {year} {2022})}\BibitemShut {NoStop}%
\bibitem [{\citenamefont {Gabbard}\ \emph {et~al.}(2022)\citenamefont
  {Gabbard}, \citenamefont {Messenger}, \citenamefont {Heng}, \citenamefont
  {Tonolini},\ and\ \citenamefont {Murray-Smith}}]{Gabbard:2019rde}%
  \BibitemOpen
  \bibfield  {author} {\bibinfo {author} {\bibfnamefont {H.}~\bibnamefont
  {Gabbard}}, \bibinfo {author} {\bibfnamefont {C.}~\bibnamefont {Messenger}},
  \bibinfo {author} {\bibfnamefont {I.~S.}\ \bibnamefont {Heng}}, \bibinfo
  {author} {\bibfnamefont {F.}~\bibnamefont {Tonolini}},\ and\ \bibinfo
  {author} {\bibfnamefont {R.}~\bibnamefont {Murray-Smith}},\ }\bibfield
  {title} {\bibinfo {title} {{Bayesian parameter estimation using conditional
  variational autoencoders for gravitational-wave astronomy}},\ }\href
  {https://doi.org/10.1038/s41567-021-01425-7} {\bibfield  {journal} {\bibinfo
  {journal} {Nature Phys.}\ }\textbf {\bibinfo {volume} {18}},\ \bibinfo
  {pages} {112} (\bibinfo {year} {2022})},\ \Eprint
  {https://arxiv.org/abs/1909.06296} {arXiv:1909.06296 [astro-ph.IM]}
  \BibitemShut {NoStop}%
\bibitem [{\citenamefont {Green}\ \emph {et~al.}(2020)\citenamefont {Green},
  \citenamefont {Simpson},\ and\ \citenamefont {Gair}}]{Green:2020hst}%
  \BibitemOpen
  \bibfield  {author} {\bibinfo {author} {\bibfnamefont {S.~R.}\ \bibnamefont
  {Green}}, \bibinfo {author} {\bibfnamefont {C.}~\bibnamefont {Simpson}},\
  and\ \bibinfo {author} {\bibfnamefont {J.}~\bibnamefont {Gair}},\ }\bibfield
  {title} {\bibinfo {title} {{Gravitational-wave parameter estimation with
  autoregressive neural network flows}},\ }\href
  {https://doi.org/10.1103/PhysRevD.102.104057} {\bibfield  {journal} {\bibinfo
   {journal} {Phys. Rev. D}\ }\textbf {\bibinfo {volume} {102}},\ \bibinfo
  {pages} {104057} (\bibinfo {year} {2020})},\ \Eprint
  {https://arxiv.org/abs/2002.07656} {arXiv:2002.07656 [astro-ph.IM]}
  \BibitemShut {NoStop}%
\bibitem [{\citenamefont {Delaunoy}\ \emph {et~al.}(2020)\citenamefont
  {Delaunoy}, \citenamefont {Wehenkel}, \citenamefont {Hinderer}, \citenamefont
  {Nissanke}, \citenamefont {Weniger}, \citenamefont {Williamson},\ and\
  \citenamefont {Louppe}}]{Delaunoy:2020zcu}%
  \BibitemOpen
  \bibfield  {author} {\bibinfo {author} {\bibfnamefont {A.}~\bibnamefont
  {Delaunoy}}, \bibinfo {author} {\bibfnamefont {A.}~\bibnamefont {Wehenkel}},
  \bibinfo {author} {\bibfnamefont {T.}~\bibnamefont {Hinderer}}, \bibinfo
  {author} {\bibfnamefont {S.}~\bibnamefont {Nissanke}}, \bibinfo {author}
  {\bibfnamefont {C.}~\bibnamefont {Weniger}}, \bibinfo {author} {\bibfnamefont
  {A.~R.}\ \bibnamefont {Williamson}},\ and\ \bibinfo {author} {\bibfnamefont
  {G.}~\bibnamefont {Louppe}},\ }\bibfield  {title} {\bibinfo {title}
  {{Lightning-Fast Gravitational Wave Parameter Inference through Neural
  Amortization}},\ }in\ \href@noop {} {\emph {\bibinfo {booktitle} {Third
  Workshop on Machine Learning and the Physical Sciences}}}\ (\bibinfo {year}
  {2020})\ \Eprint {https://arxiv.org/abs/2010.12931} {arXiv:2010.12931
  [astro-ph.IM]} \BibitemShut {NoStop}%
\bibitem [{\citenamefont {Green}\ and\ \citenamefont
  {Gair}(2021)}]{Green:2020dnx}%
  \BibitemOpen
  \bibfield  {author} {\bibinfo {author} {\bibfnamefont {S.~R.}\ \bibnamefont
  {Green}}\ and\ \bibinfo {author} {\bibfnamefont {J.}~\bibnamefont {Gair}},\
  }\bibfield  {title} {\bibinfo {title} {{Complete parameter inference for
  GW150914 using deep learning}},\ }\href
  {https://doi.org/10.1088/2632-2153/abfaed} {\bibfield  {journal} {\bibinfo
  {journal} {Mach. Learn. Sci. Tech.}\ }\textbf {\bibinfo {volume} {2}},\
  \bibinfo {pages} {03LT01} (\bibinfo {year} {2021})},\ \Eprint
  {https://arxiv.org/abs/2008.03312} {arXiv:2008.03312 [astro-ph.IM]}
  \BibitemShut {NoStop}%
\bibitem [{\citenamefont {Williams}\ \emph {et~al.}(2021)\citenamefont
  {Williams}, \citenamefont {Veitch},\ and\ \citenamefont
  {Messenger}}]{Williams:2021qyt}%
  \BibitemOpen
  \bibfield  {author} {\bibinfo {author} {\bibfnamefont {M.~J.}\ \bibnamefont
  {Williams}}, \bibinfo {author} {\bibfnamefont {J.}~\bibnamefont {Veitch}},\
  and\ \bibinfo {author} {\bibfnamefont {C.}~\bibnamefont {Messenger}},\
  }\bibfield  {title} {\bibinfo {title} {{Nested sampling with normalizing
  flows for gravitational-wave inference}},\ }\href
  {https://doi.org/10.1103/PhysRevD.103.103006} {\bibfield  {journal} {\bibinfo
   {journal} {Phys. Rev. D}\ }\textbf {\bibinfo {volume} {103}},\ \bibinfo
  {pages} {103006} (\bibinfo {year} {2021})},\ \Eprint
  {https://arxiv.org/abs/2102.11056} {arXiv:2102.11056 [gr-qc]} \BibitemShut
  {NoStop}%
\bibitem [{\citenamefont {Alvey}\ \emph {et~al.}(2023)\citenamefont {Alvey},
  \citenamefont {Bhardwaj}, \citenamefont {Nissanke},\ and\ \citenamefont
  {Weniger}}]{Alvey:2023naa}%
  \BibitemOpen
  \bibfield  {author} {\bibinfo {author} {\bibfnamefont {J.}~\bibnamefont
  {Alvey}}, \bibinfo {author} {\bibfnamefont {U.}~\bibnamefont {Bhardwaj}},
  \bibinfo {author} {\bibfnamefont {S.}~\bibnamefont {Nissanke}},\ and\
  \bibinfo {author} {\bibfnamefont {C.}~\bibnamefont {Weniger}},\ }\bibfield
  {title} {\bibinfo {title} {{What to do when things get crowded? Scalable
  joint analysis of overlapping gravitational wave signals}},\ }\href@noop {}
  {\  (\bibinfo {year} {2023})},\ \Eprint {https://arxiv.org/abs/2308.06318}
  {arXiv:2308.06318 [gr-qc]} \BibitemShut {NoStop}%
\bibitem [{\citenamefont {Crisostomi}\ \emph {et~al.}(2023)\citenamefont
  {Crisostomi}, \citenamefont {Dey}, \citenamefont {Barausse},\ and\
  \citenamefont {Trotta}}]{Crisostomi:2023tle}%
  \BibitemOpen
  \bibfield  {author} {\bibinfo {author} {\bibfnamefont {M.}~\bibnamefont
  {Crisostomi}}, \bibinfo {author} {\bibfnamefont {K.}~\bibnamefont {Dey}},
  \bibinfo {author} {\bibfnamefont {E.}~\bibnamefont {Barausse}},\ and\
  \bibinfo {author} {\bibfnamefont {R.}~\bibnamefont {Trotta}},\ }\bibfield
  {title} {\bibinfo {title} {{Neural posterior estimation with guaranteed exact
  coverage: The ringdown of GW150914}},\ }\href
  {https://doi.org/10.1103/PhysRevD.108.044029} {\bibfield  {journal} {\bibinfo
   {journal} {Phys. Rev. D}\ }\textbf {\bibinfo {volume} {108}},\ \bibinfo
  {pages} {044029} (\bibinfo {year} {2023})},\ \Eprint
  {https://arxiv.org/abs/2305.18528} {arXiv:2305.18528 [gr-qc]} \BibitemShut
  {NoStop}%
\bibitem [{\citenamefont {Bhardwaj}\ \emph {et~al.}(2023)\citenamefont
  {Bhardwaj}, \citenamefont {Alvey}, \citenamefont {Miller}, \citenamefont
  {Nissanke},\ and\ \citenamefont {Weniger}}]{Bhardwaj:2023xph}%
  \BibitemOpen
  \bibfield  {author} {\bibinfo {author} {\bibfnamefont {U.}~\bibnamefont
  {Bhardwaj}}, \bibinfo {author} {\bibfnamefont {J.}~\bibnamefont {Alvey}},
  \bibinfo {author} {\bibfnamefont {B.~K.}\ \bibnamefont {Miller}}, \bibinfo
  {author} {\bibfnamefont {S.}~\bibnamefont {Nissanke}},\ and\ \bibinfo
  {author} {\bibfnamefont {C.}~\bibnamefont {Weniger}},\ }\bibfield  {title}
  {\bibinfo {title} {{Sequential simulation-based inference for gravitational
  wave signals}},\ }\href {https://doi.org/10.1103/PhysRevD.108.042004}
  {\bibfield  {journal} {\bibinfo  {journal} {Phys. Rev. D}\ }\textbf {\bibinfo
  {volume} {108}},\ \bibinfo {pages} {042004} (\bibinfo {year} {2023})},\
  \Eprint {https://arxiv.org/abs/2304.02035} {arXiv:2304.02035 [gr-qc]}
  \BibitemShut {NoStop}%
\bibitem [{\citenamefont {Wildberger}\ \emph {et~al.}(2023)\citenamefont
  {Wildberger}, \citenamefont {Dax}, \citenamefont {Buchholz}, \citenamefont
  {Green}, \citenamefont {Macke},\ and\ \citenamefont
  {Sch{\"o}lkopf}}]{Wildberger2023flow}%
  \BibitemOpen
  \bibfield  {author} {\bibinfo {author} {\bibfnamefont {J.}~\bibnamefont
  {Wildberger}}, \bibinfo {author} {\bibfnamefont {M.}~\bibnamefont {Dax}},
  \bibinfo {author} {\bibfnamefont {S.}~\bibnamefont {Buchholz}}, \bibinfo
  {author} {\bibfnamefont {S.~R.}\ \bibnamefont {Green}}, \bibinfo {author}
  {\bibfnamefont {J.~H.}\ \bibnamefont {Macke}},\ and\ \bibinfo {author}
  {\bibfnamefont {B.}~\bibnamefont {Sch{\"o}lkopf}},\ }\bibfield  {title}
  {\bibinfo {title} {Flow matching for scalable simulation-based inference},\
  }\href@noop {} {\bibfield  {journal} {\bibinfo  {journal} {NeurIPS 2023}\ }
  (\bibinfo {year} {2023})},\ \Eprint {https://arxiv.org/abs/2305.17161}
  {arXiv:2305.17161} \BibitemShut {NoStop}%
\bibitem [{\citenamefont {Chatterjee}\ \emph {et~al.}(2024)\citenamefont
  {Chatterjee} \emph {et~al.}}]{Chatterjee:2024pbj}%
  \BibitemOpen
  \bibfield  {author} {\bibinfo {author} {\bibfnamefont {D.}~\bibnamefont
  {Chatterjee}} \emph {et~al.},\ }\bibfield  {title} {\bibinfo {title} {{Rapid
  likelihood free inference of compact binary coalescences using accelerated
  hardware}},\ }\href {https://doi.org/10.1088/2632-2153/ad8982} {\bibfield
  {journal} {\bibinfo  {journal} {Mach. Learn. Sci. Tech.}\ }\textbf {\bibinfo
  {volume} {5}},\ \bibinfo {pages} {045030} (\bibinfo {year} {2024})},\ \Eprint
  {https://arxiv.org/abs/2407.19048} {arXiv:2407.19048 [gr-qc]} \BibitemShut
  {NoStop}%
\bibitem [{\citenamefont {van Straalen}\ \emph {et~al.}(2024)\citenamefont {van
  Straalen}, \citenamefont {Kolmus}, \citenamefont {Janquart},\ and\
  \citenamefont {Van Den~Broeck}}]{vanStraalen:2024xiq}%
  \BibitemOpen
  \bibfield  {author} {\bibinfo {author} {\bibfnamefont {W.}~\bibnamefont {van
  Straalen}}, \bibinfo {author} {\bibfnamefont {A.}~\bibnamefont {Kolmus}},
  \bibinfo {author} {\bibfnamefont {J.}~\bibnamefont {Janquart}},\ and\
  \bibinfo {author} {\bibfnamefont {C.}~\bibnamefont {Van Den~Broeck}},\
  }\bibfield  {title} {\bibinfo {title} {{Pre-Merger Detection and
  Characterization of Inspiraling Binary Neutron Stars Derived from Neural
  Posterior Estimation}},\ }\href@noop {} {\  (\bibinfo {year} {2024})},\
  \Eprint {https://arxiv.org/abs/2407.10263} {arXiv:2407.10263 [gr-qc]}
  \BibitemShut {NoStop}%
\bibitem [{\citenamefont {Roulet}\ \emph {et~al.}(2026)\citenamefont {Roulet},
  \citenamefont {Crisostomi}, \citenamefont {Thomas},\ and\ \citenamefont
  {Chatziioannou}}]{Roulet:2026mzz}%
  \BibitemOpen
  \bibfield  {author} {\bibinfo {author} {\bibfnamefont {J.}~\bibnamefont
  {Roulet}}, \bibinfo {author} {\bibfnamefont {M.}~\bibnamefont {Crisostomi}},
  \bibinfo {author} {\bibfnamefont {L.~M.}\ \bibnamefont {Thomas}},\ and\
  \bibinfo {author} {\bibfnamefont {K.}~\bibnamefont {Chatziioannou}},\
  }\bibfield  {title} {\bibinfo {title} {{Domain-optimized machine-learning
  tool for gravitational-wave inference}},\ }\href
  {https://doi.org/10.1103/2l59-vly4} {\bibfield  {journal} {\bibinfo
  {journal} {Phys. Rev. D}\ }\textbf {\bibinfo {volume} {114}},\ \bibinfo
  {pages} {024080} (\bibinfo {year} {2026})},\ \Eprint
  {https://arxiv.org/abs/2604.08897} {arXiv:2604.08897 [gr-qc]} \BibitemShut
  {NoStop}%
\bibitem [{\citenamefont {Pinchbeck}\ \emph {et~al.}(2026)\citenamefont
  {Pinchbeck}, \citenamefont {Thrane}, \citenamefont {Balazs},\ and\
  \citenamefont {Lasky}}]{Pinchbeck:2026hup}%
  \BibitemOpen
  \bibfield  {author} {\bibinfo {author} {\bibfnamefont {L.}~\bibnamefont
  {Pinchbeck}}, \bibinfo {author} {\bibfnamefont {E.}~\bibnamefont {Thrane}},
  \bibinfo {author} {\bibfnamefont {C.}~\bibnamefont {Balazs}},\ and\ \bibinfo
  {author} {\bibfnamefont {P.~D.}\ \bibnamefont {Lasky}},\ }\bibfield  {title}
  {\bibinfo {title} {{BilbyFlow : User-friendly Neural Posterior Estimation for
  Gravitational-wave Astronomy}},\ }\href
  {https://doi.org/10.3847/1538-4365/aeb372} {\bibfield  {journal} {\bibinfo
  {journal} {Astrophys. J. Suppl.}\ }\textbf {\bibinfo {volume} {287}},\
  \bibinfo {pages} {47} (\bibinfo {year} {2026})},\ \Eprint
  {https://arxiv.org/abs/2609.00766} {arXiv:2609.00766 [astro-ph.IM]}
  \BibitemShut {NoStop}%
\bibitem [{\citenamefont {Williams}\ \emph {et~al.}(2023)\citenamefont
  {Williams}, \citenamefont {Veitch},\ and\ \citenamefont
  {Messenger}}]{Williams:2023ppp}%
  \BibitemOpen
  \bibfield  {author} {\bibinfo {author} {\bibfnamefont {M.~J.}\ \bibnamefont
  {Williams}}, \bibinfo {author} {\bibfnamefont {J.}~\bibnamefont {Veitch}},\
  and\ \bibinfo {author} {\bibfnamefont {C.}~\bibnamefont {Messenger}},\
  }\bibfield  {title} {\bibinfo {title} {{Importance nested sampling with
  normalising flows}},\ }\href {https://doi.org/10.1088/2632-2153/acd5aa}
  {\bibfield  {journal} {\bibinfo  {journal} {Mach. Learn. Sci. Tech.}\
  }\textbf {\bibinfo {volume} {4}},\ \bibinfo {pages} {035011} (\bibinfo {year}
  {2023})},\ \Eprint {https://arxiv.org/abs/2302.08526} {arXiv:2302.08526
  [astro-ph.IM]} \BibitemShut {NoStop}%
\bibitem [{\citenamefont {Wong}\ \emph
  {et~al.}(2023{\natexlab{a}})\citenamefont {Wong}, \citenamefont {Gabri\'e},\
  and\ \citenamefont {Foreman-Mackey}}]{Wong:2022xvh}%
  \BibitemOpen
  \bibfield  {author} {\bibinfo {author} {\bibfnamefont {K.~W.~k.}\
  \bibnamefont {Wong}}, \bibinfo {author} {\bibfnamefont {M.}~\bibnamefont
  {Gabri\'e}},\ and\ \bibinfo {author} {\bibfnamefont {D.}~\bibnamefont
  {Foreman-Mackey}},\ }\bibfield  {title} {\bibinfo {title} {{flowMC:
  Normalizing flow enhanced sampling package for probabilistic inference in
  JAX}},\ }\href {https://doi.org/10.21105/joss.05021} {\bibfield  {journal}
  {\bibinfo  {journal} {J. Open Source Softw.}\ }\textbf {\bibinfo {volume}
  {8}},\ \bibinfo {pages} {5021} (\bibinfo {year} {2023}{\natexlab{a}})},\
  \Eprint {https://arxiv.org/abs/2211.06397} {arXiv:2211.06397 [astro-ph.IM]}
  \BibitemShut {NoStop}%
\bibitem [{\citenamefont {Wong}\ \emph
  {et~al.}(2023{\natexlab{b}})\citenamefont {Wong}, \citenamefont {Isi},\ and\
  \citenamefont {Edwards}}]{Wong:2023lgb}%
  \BibitemOpen
  \bibfield  {author} {\bibinfo {author} {\bibfnamefont {K.~W.~K.}\
  \bibnamefont {Wong}}, \bibinfo {author} {\bibfnamefont {M.}~\bibnamefont
  {Isi}},\ and\ \bibinfo {author} {\bibfnamefont {T.~D.~P.}\ \bibnamefont
  {Edwards}},\ }\bibfield  {title} {\bibinfo {title} {{Fast Gravitational-wave
  Parameter Estimation without Compromises}},\ }\href
  {https://doi.org/10.3847/1538-4357/acf5cd} {\bibfield  {journal} {\bibinfo
  {journal} {Astrophys. J.}\ }\textbf {\bibinfo {volume} {958}},\ \bibinfo
  {pages} {129} (\bibinfo {year} {2023}{\natexlab{b}})},\ \Eprint
  {https://arxiv.org/abs/2302.05333} {arXiv:2302.05333 [astro-ph.IM]}
  \BibitemShut {NoStop}%
\bibitem [{\citenamefont {Williams}(2026)}]{Williams:2025aar}%
  \BibitemOpen
  \bibfield  {author} {\bibinfo {author} {\bibfnamefont {M.~J.}\ \bibnamefont
  {Williams}},\ }\bibfield  {title} {\bibinfo {title} {{Accelerated Sequential
  Posterior Inference via Reuse for Gravitational-Wave Analyses}},\ }\href
  {https://doi.org/10.1103/5hvn-3lmh} {\bibfield  {journal} {\bibinfo
  {journal} {Phys. Rev. Lett.}\ }\textbf {\bibinfo {volume} {137}},\ \bibinfo
  {pages} {021410} (\bibinfo {year} {2026})},\ \Eprint
  {https://arxiv.org/abs/2511.04218} {arXiv:2511.04218 [hep-ex]} \BibitemShut
  {NoStop}%
\bibitem [{\citenamefont {Cranmer}\ \emph {et~al.}(2020)\citenamefont
  {Cranmer}, \citenamefont {Brehmer},\ and\ \citenamefont
  {Louppe}}]{cranmer2020frontier}%
  \BibitemOpen
  \bibfield  {author} {\bibinfo {author} {\bibfnamefont {K.}~\bibnamefont
  {Cranmer}}, \bibinfo {author} {\bibfnamefont {J.}~\bibnamefont {Brehmer}},\
  and\ \bibinfo {author} {\bibfnamefont {G.}~\bibnamefont {Louppe}},\
  }\bibfield  {title} {\bibinfo {title} {The frontier of simulation-based
  inference},\ }\href@noop {} {\bibfield  {journal} {\bibinfo  {journal}
  {Proceedings of the National Academy of Sciences}\ }\textbf {\bibinfo
  {volume} {117}},\ \bibinfo {pages} {30055} (\bibinfo {year}
  {2020})}\BibitemShut {NoStop}%
\bibitem [{\citenamefont {Deistler}\ \emph {et~al.}(2025)\citenamefont
  {Deistler}, \citenamefont {Boelts}, \citenamefont {Steinbach}, \citenamefont
  {Moss}, \citenamefont {Moreau}, \citenamefont {Gloeckler}, \citenamefont
  {Rodrigues}, \citenamefont {Linhart}, \citenamefont {Lappalainen},
  \citenamefont {Miller} \emph {et~al.}}]{deistler2025simulation}%
  \BibitemOpen
  \bibfield  {author} {\bibinfo {author} {\bibfnamefont {M.}~\bibnamefont
  {Deistler}}, \bibinfo {author} {\bibfnamefont {J.}~\bibnamefont {Boelts}},
  \bibinfo {author} {\bibfnamefont {P.}~\bibnamefont {Steinbach}}, \bibinfo
  {author} {\bibfnamefont {G.}~\bibnamefont {Moss}}, \bibinfo {author}
  {\bibfnamefont {T.}~\bibnamefont {Moreau}}, \bibinfo {author} {\bibfnamefont
  {M.}~\bibnamefont {Gloeckler}}, \bibinfo {author} {\bibfnamefont {P.~L.}\
  \bibnamefont {Rodrigues}}, \bibinfo {author} {\bibfnamefont {J.}~\bibnamefont
  {Linhart}}, \bibinfo {author} {\bibfnamefont {J.~K.}\ \bibnamefont
  {Lappalainen}}, \bibinfo {author} {\bibfnamefont {B.~K.}\ \bibnamefont
  {Miller}}, \emph {et~al.},\ }\bibfield  {title} {\bibinfo {title}
  {Simulation-based inference: A practical guide},\ }\href@noop {} {\bibfield
  {journal} {\bibinfo  {journal} {arXiv preprint arXiv:2508.12939}\ } (\bibinfo
  {year} {2025})}\BibitemShut {NoStop}%
\bibitem [{\citenamefont {Schmitt}\ \emph {et~al.}(2024)\citenamefont
  {Schmitt}, \citenamefont {Ivanova}, \citenamefont {Habermann}, \citenamefont
  {K{\"o}the}, \citenamefont {B{\"u}rkner},\ and\ \citenamefont
  {Radev}}]{schmitt2024selfconsistency}%
  \BibitemOpen
  \bibfield  {author} {\bibinfo {author} {\bibfnamefont {M.}~\bibnamefont
  {Schmitt}}, \bibinfo {author} {\bibfnamefont {D.~R.}\ \bibnamefont
  {Ivanova}}, \bibinfo {author} {\bibfnamefont {D.}~\bibnamefont {Habermann}},
  \bibinfo {author} {\bibfnamefont {U.}~\bibnamefont {K{\"o}the}}, \bibinfo
  {author} {\bibfnamefont {P.-C.}\ \bibnamefont {B{\"u}rkner}},\ and\ \bibinfo
  {author} {\bibfnamefont {S.~T.}\ \bibnamefont {Radev}},\ }\bibfield  {title}
  {\bibinfo {title} {Leveraging self-consistency for data-efficient amortized
  bayesian inference},\ }in\ \href {https://openreview.net/forum?id=6wVlH96oMX}
  {\emph {\bibinfo {booktitle} {Forty-first International Conference on Machine
  Learning (ICML)}}}\ (\bibinfo {year} {2024})\BibitemShut {NoStop}%
\bibitem [{\citenamefont {Mishra}\ \emph {et~al.}(2026)\citenamefont {Mishra},
  \citenamefont {Habermann}, \citenamefont {Schmitt}, \citenamefont {Radev},\
  and\ \citenamefont {B{\"u}rkner}}]{mishra2026robust}%
  \BibitemOpen
  \bibfield  {author} {\bibinfo {author} {\bibfnamefont {A.}~\bibnamefont
  {Mishra}}, \bibinfo {author} {\bibfnamefont {D.}~\bibnamefont {Habermann}},
  \bibinfo {author} {\bibfnamefont {M.}~\bibnamefont {Schmitt}}, \bibinfo
  {author} {\bibfnamefont {S.~T.}\ \bibnamefont {Radev}},\ and\ \bibinfo
  {author} {\bibfnamefont {P.-C.}\ \bibnamefont {B{\"u}rkner}},\ }\bibfield
  {title} {\bibinfo {title} {Robust amortized bayesian inference with
  self-consistency losses on unlabeled data},\ }in\ \href
  {https://openreview.net/forum?id=E1dANKwo4I} {\emph {\bibinfo {booktitle}
  {The Fourteenth International Conference on Learning Representations}}}\
  (\bibinfo {year} {2026})\BibitemShut {NoStop}%
\bibitem [{\citenamefont {Romero-Shaw}\ \emph {et~al.}(2020)\citenamefont
  {Romero-Shaw} \emph {et~al.}}]{Romero-Shaw:2020owr}%
  \BibitemOpen
  \bibfield  {author} {\bibinfo {author} {\bibfnamefont {I.~M.}\ \bibnamefont
  {Romero-Shaw}} \emph {et~al.},\ }\bibfield  {title} {\bibinfo {title}
  {{Bayesian inference for compact binary coalescences with bilby: validation
  and application to the first LIGO\textendash{}Virgo gravitational-wave
  transient catalogue}},\ }\href {https://doi.org/10.1093/mnras/staa2850}
  {\bibfield  {journal} {\bibinfo  {journal} {Mon. Not. Roy. Astron. Soc.}\
  }\textbf {\bibinfo {volume} {499}},\ \bibinfo {pages} {3295} (\bibinfo {year}
  {2020})},\ \Eprint {https://arxiv.org/abs/2006.00714} {arXiv:2006.00714
  [astro-ph.IM]} \BibitemShut {NoStop}%
\bibitem [{\citenamefont {Farr}(2014)}]{farr2014marginalisation}%
  \BibitemOpen
  \bibfield  {author} {\bibinfo {author} {\bibfnamefont {W.~M.}\ \bibnamefont
  {Farr}},\ }\bibfield  {title} {\bibinfo {title} {Marginalisation of the time
  and phase parameters in {CBC} parameter estimation},\ }\href@noop {}
  {\bibfield  {journal} {\bibinfo  {journal} {URL:
  https://dcc.ligo.org/LIGO-T1400460/public}\ } (\bibinfo {year}
  {2014})}\BibitemShut {NoStop}%
\bibitem [{\citenamefont {Thrane}\ and\ \citenamefont
  {Talbot}(2019)}]{Thrane:2018qnx}%
  \BibitemOpen
  \bibfield  {author} {\bibinfo {author} {\bibfnamefont {E.}~\bibnamefont
  {Thrane}}\ and\ \bibinfo {author} {\bibfnamefont {C.}~\bibnamefont
  {Talbot}},\ }\bibfield  {title} {\bibinfo {title} {{An introduction to
  Bayesian inference in gravitational-wave astronomy: parameter estimation,
  model selection, and hierarchical models}},\ }\href
  {https://doi.org/10.1017/pasa.2019.2} {\bibfield  {journal} {\bibinfo
  {journal} {Publ. Astron. Soc. Austral.}\ }\textbf {\bibinfo {volume} {36}},\
  \bibinfo {pages} {e010} (\bibinfo {year} {2019})},\ \bibinfo {note}
  {[Erratum: Publ.Astron.Soc.Austral. 37, e036 (2020)]},\ \Eprint
  {https://arxiv.org/abs/1809.02293} {arXiv:1809.02293 [astro-ph.IM]}
  \BibitemShut {NoStop}%
\bibitem [{\citenamefont {Roulet}\ \emph {et~al.}(2022)\citenamefont {Roulet},
  \citenamefont {Olsen}, \citenamefont {Mushkin}, \citenamefont {Islam},
  \citenamefont {Venumadhav}, \citenamefont {Zackay},\ and\ \citenamefont
  {Zaldarriaga}}]{Roulet:2022kot}%
  \BibitemOpen
  \bibfield  {author} {\bibinfo {author} {\bibfnamefont {J.}~\bibnamefont
  {Roulet}}, \bibinfo {author} {\bibfnamefont {S.}~\bibnamefont {Olsen}},
  \bibinfo {author} {\bibfnamefont {J.}~\bibnamefont {Mushkin}}, \bibinfo
  {author} {\bibfnamefont {T.}~\bibnamefont {Islam}}, \bibinfo {author}
  {\bibfnamefont {T.}~\bibnamefont {Venumadhav}}, \bibinfo {author}
  {\bibfnamefont {B.}~\bibnamefont {Zackay}},\ and\ \bibinfo {author}
  {\bibfnamefont {M.}~\bibnamefont {Zaldarriaga}},\ }\bibfield  {title}
  {\bibinfo {title} {{Removing degeneracy and multimodality in gravitational
  wave source parameters}},\ }\href
  {https://doi.org/10.1103/PhysRevD.106.123015} {\bibfield  {journal} {\bibinfo
   {journal} {Phys. Rev. D}\ }\textbf {\bibinfo {volume} {106}},\ \bibinfo
  {pages} {123015} (\bibinfo {year} {2022})},\ \Eprint
  {https://arxiv.org/abs/2207.03508} {arXiv:2207.03508 [gr-qc]} \BibitemShut
  {NoStop}%
\bibitem [{\citenamefont {Islam}\ \emph {et~al.}(2022)\citenamefont {Islam},
  \citenamefont {Roulet},\ and\ \citenamefont {Venumadhav}}]{Islam:2022afg}%
  \BibitemOpen
  \bibfield  {author} {\bibinfo {author} {\bibfnamefont {T.}~\bibnamefont
  {Islam}}, \bibinfo {author} {\bibfnamefont {J.}~\bibnamefont {Roulet}},\ and\
  \bibinfo {author} {\bibfnamefont {T.}~\bibnamefont {Venumadhav}},\ }\bibfield
   {title} {\bibinfo {title} {{Factorized Parameter Estimation for Real-Time
  Gravitational Wave Inference}},\ }\href@noop {} {\  (\bibinfo {year}
  {2022})},\ \Eprint {https://arxiv.org/abs/2210.16278} {arXiv:2210.16278
  [gr-qc]} \BibitemShut {NoStop}%
\bibitem [{\citenamefont {Durkan}\ \emph {et~al.}(2019)\citenamefont {Durkan},
  \citenamefont {Bekasov}, \citenamefont {Murray},\ and\ \citenamefont
  {Papamakarios}}]{durkan2019neural}%
  \BibitemOpen
  \bibfield  {author} {\bibinfo {author} {\bibfnamefont {C.}~\bibnamefont
  {Durkan}}, \bibinfo {author} {\bibfnamefont {A.}~\bibnamefont {Bekasov}},
  \bibinfo {author} {\bibfnamefont {I.}~\bibnamefont {Murray}},\ and\ \bibinfo
  {author} {\bibfnamefont {G.}~\bibnamefont {Papamakarios}},\ }\bibfield
  {title} {\bibinfo {title} {Neural spline flows},\ }in\ \href@noop {} {\emph
  {\bibinfo {booktitle} {Advances in Neural Information Processing Systems}}}\
  (\bibinfo {year} {2019})\ pp.\ \bibinfo {pages} {7509--7520},\ \Eprint
  {https://arxiv.org/abs/1906.04032} {arXiv:1906.04032 [stat.ML]} \BibitemShut
  {NoStop}%
\bibitem [{\citenamefont {Vinciguerra}\ \emph {et~al.}(2017)\citenamefont
  {Vinciguerra}, \citenamefont {Veitch},\ and\ \citenamefont
  {Mandel}}]{Vinciguerra:2017ngf}%
  \BibitemOpen
  \bibfield  {author} {\bibinfo {author} {\bibfnamefont {S.}~\bibnamefont
  {Vinciguerra}}, \bibinfo {author} {\bibfnamefont {J.}~\bibnamefont
  {Veitch}},\ and\ \bibinfo {author} {\bibfnamefont {I.}~\bibnamefont
  {Mandel}},\ }\bibfield  {title} {\bibinfo {title} {{Accelerating
  gravitational wave parameter estimation with multi-band template
  interpolation}},\ }\href {https://doi.org/10.1088/1361-6382/aa6d44}
  {\bibfield  {journal} {\bibinfo  {journal} {Class. Quant. Grav.}\ }\textbf
  {\bibinfo {volume} {34}},\ \bibinfo {pages} {115006} (\bibinfo {year}
  {2017})},\ \Eprint {https://arxiv.org/abs/1703.02062} {arXiv:1703.02062
  [gr-qc]} \BibitemShut {NoStop}%
\bibitem [{\citenamefont {Morisaki}(2021)}]{Morisaki:2021ngj}%
  \BibitemOpen
  \bibfield  {author} {\bibinfo {author} {\bibfnamefont {S.}~\bibnamefont
  {Morisaki}},\ }\bibfield  {title} {\bibinfo {title} {{Accelerating parameter
  estimation of gravitational waves from compact binary coalescence using
  adaptive frequency resolutions}},\ }\href
  {https://doi.org/10.1103/PhysRevD.104.044062} {\bibfield  {journal} {\bibinfo
   {journal} {Phys. Rev. D}\ }\textbf {\bibinfo {volume} {104}},\ \bibinfo
  {pages} {044062} (\bibinfo {year} {2021})},\ \Eprint
  {https://arxiv.org/abs/2104.07813} {arXiv:2104.07813 [gr-qc]} \BibitemShut
  {NoStop}%
\bibitem [{\citenamefont {Kingma}\ and\ \citenamefont
  {Ba}(2015)}]{Kingma:2014vow}%
  \BibitemOpen
  \bibfield  {author} {\bibinfo {author} {\bibfnamefont {D.~P.}\ \bibnamefont
  {Kingma}}\ and\ \bibinfo {author} {\bibfnamefont {J.}~\bibnamefont {Ba}},\
  }\bibfield  {title} {\bibinfo {title} {{Adam: A Method for Stochastic
  Optimization}},\ }in\ \href@noop {} {\emph {\bibinfo {booktitle}
  {International Conference on Learning Representations}}}\ (\bibinfo {year}
  {2015})\ \Eprint {https://arxiv.org/abs/1412.6980} {arXiv:1412.6980 [cs.LG]}
  \BibitemShut {NoStop}%
%%CITATION = ARXIV:1412.6980;%%
\end{thebibliography}%

\clearpage
\begin{center}
  \large
  \textbf{Supplemental Material}
\end{center}
\twocolumngrid

\section{Reconstruction of phase and polarization}

In past work, we marginalized and reconstructed the phase $\phi_c$ numerically~\cite{Dax:2022pxd}.
Here, we extend this approach to the polarization angle $\psi$.
Our networks estimate the posterior $p(\theta_{13\mathrm{D}}|d)$ of the remaining 13 parameters.
During IS, we evaluate the likelihood for each sample on a two-dimensional grid of $(\phi_c,\psi)$, which is cheap as it only requires a single set of waveform modes.
The average over the grid is the marginalized likelihood $\like(d|\theta_{13\mathrm{D}})$, and $(\phi_c,\psi)$ is recovered by drawing a single sample from the conditional distribution $p(\phi_c,\psi|d,\theta_{13\mathrm{D}})$, which we interpolate linearly between grid points.
Errors from the finite grid can be removed by treating the grid as a proposal for $(\phi_c,\psi)$ and reweighting the completed samples with the exact likelihood (see below).
Unchaining and TTT operate on $\theta_{13\mathrm{D}}$ with the marginalized likelihood.

\begin{figure}[b]
    \centering
    \includegraphics{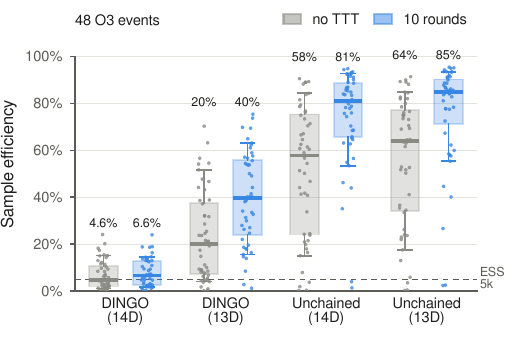}
    \caption{
    Numerically marginalizing the polarization angle reduces the parameter dimension from 14D to 13D and improves efficiencies.
    Plain \dingo networks benefit most, while \dingou already marginalizes this parameter with its extrinsic samples and gains less.
    Boxes show interquartile ranges, whiskers the 10th--90th percentiles, and numbers the medians.
    }
    \label{fig:eff_bulk_networks}
\end{figure}

This reconstruction improves efficiency, as $p(\phi_c,\psi|d,\theta_{13\mathrm{D}})$ can be very narrow and depend strongly on $\theta_{13\mathrm{D}}$, and is thus hard to learn for neural networks.
Marginalizing $\psi$ increases the median efficiency of a \dingo baseline by a factor of about 4.4 (Fig.~\ref{fig:eff_bulk_networks}).
The effect is much smaller for \dingou, since $\psi$ is an extrinsic parameter and thus sampled $M$ times even without numeric reconstruction. 

\begin{figure}[b]
\hrule\vspace{2pt}
    \footnotesize\setcounter{uisline}{0}

    \uisinput{networks $\qint$, $\qext$; likelihood $\like$; prior $\pi$; observation $d_o$}
\uisline{\thint^n\sim\qint(\thint|d_o),\quad\thext^{nm}\sim\qext(\thext|d_o,\thint^n)}{sample}
    \uisgap
    \uisline{\like^{nm}=\like(d_o|h(\thint^n),\thext^{nm})}{likelihood}
\uisline{w_\mathrm{ext}^{nm}=\like^{nm}\,\pi_\mathrm{ext}^{nm}/\qext^{nm},\quad \hat Z^n=\tfrac{1}{M}\textstyle\sum_m w_\mathrm{ext}^{nm}}{extrinsic IS}
\uisline{w_\mathrm{int}^n=\hat Z^n\,\pi_\mathrm{int}^n/\qint^n,\quad \hat Z=\tfrac{1}{N}\textstyle\sum_n w_\mathrm{int}^n}{intrinsic IS}
\uisline{m^n\sim w_\mathrm{ext}^{nm}/(M\hat Z^n)}{select extrinsic samples}
\uisline{\{(\thint^n,\thext^{n\,m^n}),\,w_\mathrm{int}^n\},~\hat Z}{result}
    \vspace{-2.5pt}\hrule
    \caption{
    Unchaining performs IS in the reduced space of the intrinsic parameters $\thint$ that enter the expensive waveform model, marginalizing over the extrinsic parameters $\thext$.
    We (1) draw $N$ intrinsic samples and $M$ extrinsic samples for each of them, and (2) evaluate all $NM$ likelihoods with only $N$ waveforms $h(\thint^n)$.
    IS over the extrinsic samples (3) yields an estimate $\hat Z^n$ of the marginalized likelihood for each intrinsic sample, which then enables IS over the intrinsic samples (4).
    To recover the extrinsic parameters, we (5) select one extrinsic sample per intrinsic sample in proportion to its weight.
    The result (6) is a weighted set of $N$ samples of all parameters and an estimate $\hat Z$ of the evidence.
    Superscripts denote evaluation at the corresponding samples, e.g., $\qext^{nm}=\qext(\thext^{nm}|d_o,\thint^n)$.
    }
    \label{fig:unchaining}
\end{figure}

\section{Unchaining}
\emph{Exactness.}
In the limit of large $M$, unchaining (Fig.~\ref{fig:unchaining}) is IS in the intrinsic space, followed by a reconstruction of the extrinsic parameters.
It remains exact at any finite $M$, provided that $\qext$ covers the conditional posterior of $\thext$.
To see this, note that each of the $NM$ pairs $\theta^{nm}=(\thint^n,\thext^{nm})$ is a sample from the chain $\qint\,\qext$, with the standard IS weight $w^{nm}=\like^{nm}\pi^{nm}/(\qint^n\,\qext^{nm})$.
Unchaining assigns each intrinsic sample the mean weight of its pairs, $w_\mathrm{int}^n=\frac{1}{M}\sum_m w^{nm}$, and keeps one of them, selected with probability $w^{nm}/(M w_\mathrm{int}^n)$.
For any function $f$ of the parameters, averaging over this selection gives
\begin{equation}
\begin{split}
    \mathbb{E}\big[w_\mathrm{int}^n f(\theta^{n m^n})\big]
    =\mathbb{E}\Big[\frac{1}{M}\sum_{m}w^{nm}f(\theta^{nm})\Big]\\
    =\frac{1}{M}\sum_{m}\mathbb{E}\Big[w^{nm}f(\theta^{nm})\Big]
    =Z\,\mathbb{E}_{p}[f],
\label{eq:unchained_identity}
\end{split}
\end{equation}
where the last step is standard IS for each pair, with the evidence $Z$ and the posterior $p$. 
The selected pairs with weights $w_\mathrm{int}^n$ thus behave like standard IS samples for any $M$.
Their mean weight is an unbiased estimate of $Z$ ($f=1$), and weighted averages converge to posterior expectations for large $N$.
Equivalently, $w_\mathrm{int}^n=\hat Z^n\,\pi(\thint^n)/\qint^n$, where $\hat Z^n$ is a noisy but unbiased estimate of the marginalized likelihood, as in pseudo-marginal methods~\cite{andrieu2009the,tran2013importance}.

\begin{figure*}
    \centering
\parbox[t]{0.33\textwidth}{\raggedright
        \panel{a}{\includegraphics{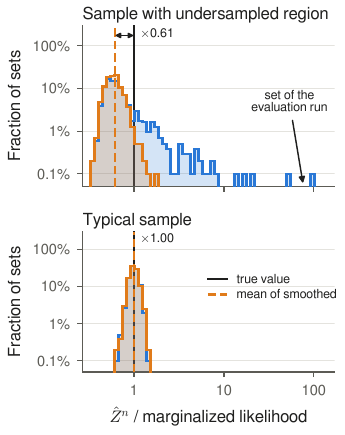}}}\hfill
    \parbox[t]{0.66\textwidth}{\raggedright
        \panel{b}{\includegraphics{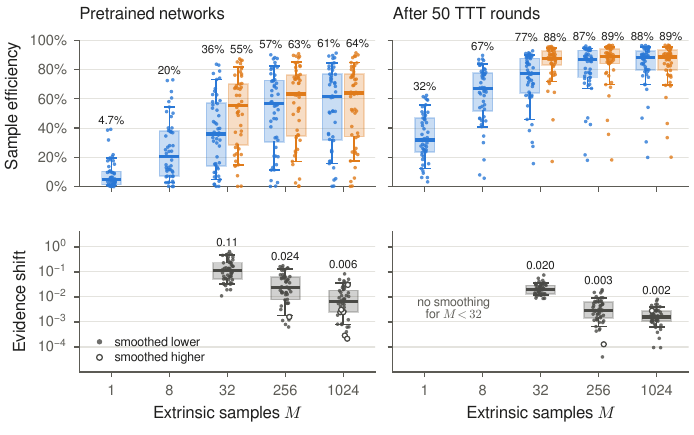}}}
    \caption{
    Unchained IS with raw (blue) and Pareto-smoothed (orange) extrinsic weights.
    (a) Distribution of the extrinsic estimate $\hat Z^n$ over 1024 sets of $M=1024$ extrinsic samples each, relative to the marginalized likelihood (estimated from all $2^{20}$ extrinsic samples).
    Top: an intrinsic sample of GW191204 for which the pretrained extrinsic network undersamples a region of the conditional posterior. Most sets slightly underestimate the marginalized likelihood, with rare sets greatly overestimating it.
    The set drawn during the evaluation run (arrow) yields an intrinsic weight much larger than with the exact marginalized likelihood.
    Smoothing removes such overestimates, at the cost of a potential bias. Here, the smoothed estimate is on average 0.61 times the true value.
    Bottom: for a typical intrinsic sample, smoothing leaves the average unchanged.
(b) Varying number of extrinsic samples $M$ for the 48 O3 events, with the pretrained networks (left) and after 50 TTT rounds (right).
    We display sample efficiency (top) and shift of the log evidence caused by the smoothing (bottom). 
    Larger $M$ increases the overall efficiency and decreases the smoothing bias, with a saturating effect at around $M=1024$.
    Boxes span the quartiles and whiskers the 10th to 90th percentiles, points mark individual events and numbers are medians. 
    The estimates at each $M$ use the first $M$ of the 1024 extrinsic samples of the same evaluation.
}
    \label{fig:eff_m}
\end{figure*}

\emph{Scaling with $M$.}
The extrinsic estimate $\hat Z^n$ scatters around the marginalized likelihood with relative variance $\chi^2_n/M$, where $\chi^2_n=\chi^2\big(p(\thext|d_o,\thint^n)\,\|\,\qext\big)$ measures the mismatch between the extrinsic network and the conditional posterior.
This scatter adds to the variance of the intrinsic weights and reduces the efficiency $\epsilon=\lim_{N\to\infty}N_\mathrm{eff}/N$ to
\begin{equation}\label{eq:eff_m}
    \epsilon_M=\frac{\epsilon_\infty}{1+\overline{\chi^2}/M},
\end{equation}
where $\epsilon_\infty$ is the efficiency with the exact marginalized likelihood, and $\overline{\chi^2}$ is the average of $\chi^2_n$ over the intrinsic samples, weighted by their squared exact weights.
To derive this, we write $w_\mathrm{int}^n=w_\infty^n\,r^n$, where $w_\infty^n$ is the weight with the exact marginalized likelihood and $r^n$ is the ratio of $\hat Z^n$ to the marginalized likelihood, with mean one and variance $\chi^2_n/M$.
The mean weight is then unchanged, while the second moment becomes $\mathbb{E}[w_\mathrm{int}^2]=\mathbb{E}\big[w_\infty^2\,(1+\chi^2_n/M)\big]$, and Eq.~\eqref{eq:eff_m} follows from $\epsilon=\mathbb{E}[w_\mathrm{int}]^2/\mathbb{E}[w_\mathrm{int}^2]$.

The choice of $M$ thus affects only the efficiency, not the exactness of the result.
The efficiency interpolates between that of the chain at $M=1$ and that of the intrinsic network alone for $M\gg\overline{\chi^2}$.
We use $M=1024$ by default.
This only moderately increases the run time compared to $M=1$, as the likelihoods of the extrinsic samples are evaluated in large batches on the GPU while the CPUs generate waveforms.
Larger $M$ yields little further gain (Fig.~\ref{fig:eff_m}b).

\emph{Smoothing of the extrinsic weights.}
A small fraction of the intrinsic samples can dominate the loss of efficiency in Eq.~\eqref{eq:eff_m}.
Consider an intrinsic sample $\thint^n$ for which $\qext$ is slightly too narrow, such that it undersamples a region of the conditional posterior.
Most sets of $M$ extrinsic samples miss this region, and $\hat Z^n$ slightly underestimates the marginalized likelihood.
These underestimates are balanced by rare sets that contain a sample from this region, for which $\hat Z^n$ is too large, sometimes by orders of magnitude (Fig.~\ref{fig:eff_m}a).
The intrinsic weight inherits this factor and can dominate the effective sample size of a run.
A final evaluation draws $NM\approx10^8$ extrinsic samples, so such sets may occur even for well-trained networks, where the undersampled posterior mass is negligible.

We therefore Pareto-smooth the $M$ extrinsic weights of each intrinsic sample before averaging them to $\hat Z^n$~\cite{vehtari2024pareto}.
Smoothing replaces the largest weights by quantiles of a generalized Pareto distribution fitted to their tail, which suppresses the rare overestimates.
This introduces a bias toward low $\hat Z^n$ that decreases with $M$.
In practice, this bias is small. At $M=1024$, raw and smoothed estimates of the log evidence differ by less than $0.1$ with the pretrained networks and by less than $0.01$ after 50 TTT rounds for all events in Fig.~\ref{fig:eff_m}b. The Jensen--Shannon divergence (JSD) between the marginal posteriors with raw and smoothed weights is below $3\times10^{-3}$~nat with the pretrained networks and below $10^{-3}$~nat after 50 TTT rounds, for all events and parameters.
Our results therefore use the smoothed weights, which reduce the variance of the estimate at negligible bias. With raw weights, the median efficiency for the 48 O3 events would be $61\%$ instead of $64\%$ with the pretrained networks and $88\%$ instead of $89\%$ after 50 TTT rounds.

\emph{Generality.}
Unchaining is not specific to the split into intrinsic and extrinsic parameters used here.
More generally, the proposal can be a chain of $K$ conditional networks, $q(\theta|d_o)=\prod_{k=1}^K q_k(\theta_k|d_o,\theta_{<k})$.
The likelihood is then marginalized backward one block at a time, applying the steps of Fig.~\ref{fig:unchaining} recursively, from the last block to the first.
Each block draws several samples per sample of the preceding block, and is integrated out by averaging their weights, which remains exact by Eq.~\eqref{eq:unchained_identity}.
The scheme is useful when the cost of the likelihood decreases along the chain, such that the additional samples of later blocks are cheap.
The reconstruction of $(\phi_c,\psi)$ could be viewed as a third block, with a uniform grid in place of a network.

\section{Test-time training}
\emph{Loss.}
TTT trains the network on weighted samples $(\theta_i,\bar w_i)$ with gradients of the form
\begin{equation}\label{eq:grad}
  \nabla\ell = -\sum_i \bar w_i\, c_i\, \nabla\log q(\theta_i|d_o),
\end{equation}
where the choice of $c_i$ defines the loss. With $c_i=1$, this corresponds to
the forward Kullback-Leibler divergence, as in pretraining, but for the fixed
observation $d_o$.
Repeated training on a finite set, however, concentrates the network density at the individual samples, starting with those of largest weight.
The gate $c_i=g_i=\mathbf{1}[q<\hat p]$ of Eq.~\eqref{eq:loss} prevents such overfitting by switching each sample off once the network density exceeds the posterior estimate $\hat p=\like\pi/\hat Z$ there.
It is re-evaluated at every training step and not differentiated. 
The resulting loss
\begin{equation}\label{eq:gated_kl}
  \ell_\mathrm{gate} = \mathbb{E}_{p}\!\left[\max\!\left(0,\,\log\frac{\hat p}{q}\right)\right]
\end{equation}
is the positive part of the forward Kullback-Leibler divergence if $\hat Z=Z$.
It is then non-negative and vanishes only if $q\geq p$ wherever $p>0$. 
Since both densities are normalized, it is minimized only by $q=p$.
An underestimated $\hat Z$ leaves the minimum at $q=p$, but the gate closes later and protects less against overfitting. 
With an overestimate, the loss vanishes for any $q\geq(Z/\hat Z)\,p$, so the minimum is no longer unique. Every such $q$ still has importance weights below $\hat Z/Z$ and thus an efficiency above $Z/\hat Z$.
As for any loss estimated with network samples, uncovered posterior regions contribute neither to the training signal nor to $\hat Z$, which is then underestimated.

Refs.~\cite{muller2019neural,Kolmus:2024scm} instead minimize the $\chi^2$ divergence, which corresponds to $c_i=\hat p/q$ in Eq.~\eqref{eq:grad}. 
This directly targets the sample efficiency, which approaches $1/(1+\chi^2(p\,\|\,q))$ for large $N$.
With samples from $q$, however, each sample enters with its squared importance weight, which increases the variance of the gradient. 
A lower-variance estimate could be obtained with samples from $p^2/q$~\cite{midgley2022flow}, but such samples cost many additional likelihood evaluations.
Moreover, when training repeatedly on a finite set of samples, the $\chi^2$ factor $c_i$ only adjusts their relative weighting and never fully switches a sample off.

\begin{figure}
    \centering
\includegraphics{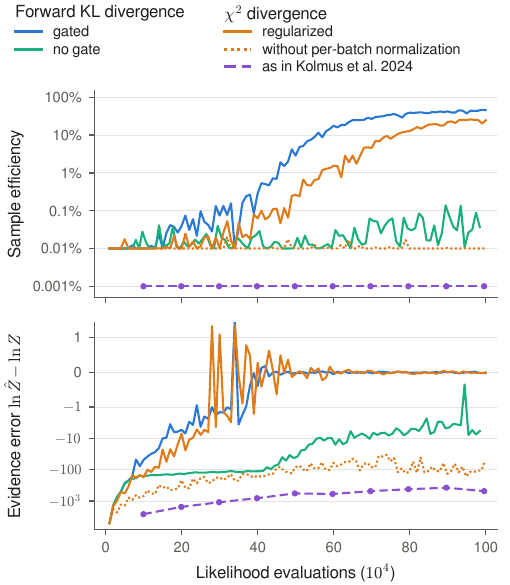}
    \caption{
    Performance of a \dingo network (13D, no unchaining) on the simulated signal-to-noise ratio 1000 event.
    We compare different TTT objectives in terms of sample efficiency (top, measured on the training samples) and log evidence error (bottom).
    To isolate the effect of the training objective, we here do not use a replay buffer.
    For the forward Kullback-Leibler divergence, the gate is crucial.
    The loss and training schedule from Ref.~\cite{Kolmus:2024scm} does not recover the posterior. 
    An improved configuration (orange; per-batch normalization of the weights, removing the bias in the $\chi^2$ estimate, smaller rounds) is competitive with our objective.
}
    \label{fig:loss_ablation}
\end{figure}

Ref.~\cite{Kolmus:2024scm} nevertheless obtains high efficiencies with this loss, although in a simplified setup using a waveform model without precession and higher modes.
While we find that this configuration does not scale to some of the more complex analyses considered here, a $\chi^2$ loss can be competitive with a few adjustments (Fig.~\ref{fig:loss_ablation}).
We keep rounds small ($10^4$ samples instead of $10^5$) and scale with more rounds instead of larger ones, and we use mini-batch optimization steps with per-batch weight normalization.
We further fix a bias in the objective by updating only $c_i$ during a round, whereas Ref.~\cite{Kolmus:2024scm} also recomputes $\bar w_i$.

\begin{figure}
    \centering
\includegraphics{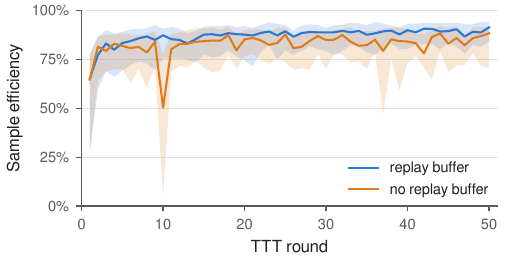}
    \caption{
    Sample efficiency of the training samples in each TTT round for the 48 O3 events, with (blue) and without (orange) replay.
    Lines show the median across events and bands the range between the quartiles.
}
    \label{fig:replay_buffer}
\end{figure}

\emph{Replay buffer.}
The buffer collects draws from the networks $q_{0},\dots,q_{r-1}$, which we interpret as samples from a mixture model~\cite{owen2000safe,cornuet2012adaptive} with weights
\begin{equation}\label{eq:mixture_weights}
    w_i = \frac{\like(d_o|\theta_i)\pi(\theta_i)}{\frac{1}{r}\sum_{s=0}^{r-1} q_s(\theta_i|d_o)}.
\end{equation}
All weights are updated each round. A sample from an initially undercovered region thus stays in the buffer, but its weight decreases once later networks better cover that region.
Updating the weights requires the density of all samples under all networks. To limit memory and compute, we restrict the mixture to the last 30 rounds, in which case the density evaluation remains cheap compared to the likelihood evaluations.
The buffer stabilizes TTT, with mild efficiency gains (Fig.~\ref{fig:replay_buffer}).
The gate uses the mean of the weights~\eqref{eq:mixture_weights} as the evidence estimate $\hat Z$. 

The buffer provides a posterior estimate, but it is biased since networks depend on samples from earlier rounds~\cite{cornuet2012adaptive}. Final results are therefore always generated with fresh samples from the final network.

\emph{Combination with unchaining.}
With unchaining, the intrinsic network is trained as above, with the extrinsic estimate $\hat Z^n$ in place of the likelihood.
The extrinsic network is trained on the pairs of the current round, drawn in proportion to their weights $w^{nm}$.
Its gate uses $\hat Z^n$ as the evidence estimate for each intrinsic sample.

\section{Related work}
GW inference with machine learning has been extensively explored in the literature~\cite{Gabbard:2019rde,Green:2020hst,Delaunoy:2020zcu,Green:2020dnx,Dax:2021tsq,Williams:2021qyt,Dax:2022pxd,Alvey:2023naa,Crisostomi:2023tle,Bhardwaj:2023xph,Wildberger2023flow,Kolmus:2024scm,Chatterjee:2024pbj,Dax:2024mcn,vanStraalen:2024xiq,Kofler:2025dux,Roulet:2026mzz,Pinchbeck:2026hup}.

Our version of TTT can be viewed as adaptive IS~\cite{cornuet2012adaptive,midgley2022flow} that starts from a pretrained network.
In GW inference, several works train normalizing flows from scratch during sampling~\cite{Williams:2023ppp,Wong:2022xvh,Wong:2023lgb}, while Ref.~\cite{Kolmus:2024scm} first proposed to start from a pretrained network, using a $\chi^2$ loss~\cite{muller2019neural}.
Ref.~\cite{Williams:2025aar} instead fits a flow to an existing posterior of the same event and transports it to a modified model with sequential Monte Carlo.
There is also a vast literature on specializing simulation-based inference~\cite{cranmer2020frontier,deistler2025simulation} networks to individual observations, and some of these methods have been applied to GWs~\cite{Bhardwaj:2023xph,Alvey:2023naa}.
In particular, sequential neural posterior estimation~\cite{papamakarios2016fast,lueckmann2017flexible,greenberg2019automatic,deistler2022truncated} retrains the network over several rounds on simulations drawn from its current estimate. 
These methods only require a simulator and are thus more broadly applicable. 
TTT instead uses the likelihood, which is more informative for a specific observation.
Likelihood evaluations are also used by self-consistency losses~\cite{schmitt2024selfconsistency,mishra2026robust}.

Unchaining builds on the separation of intrinsic and extrinsic parameters, which is a well-established idea in GW inference.
Previous versions of \dingo reconstruct the phase on a grid during IS~\cite{Dax:2022pxd}, and draw new extrinsic parameters for each waveform in every training epoch~\cite{Green:2020dnx}.
In LALInference~\cite{Veitch:2014wba} and Bilby~\cite{Ashton:2018jfp,Romero-Shaw:2020owr}, individual extrinsic parameters are routinely marginalized, the phase analytically~\cite{veitch2013analytic}, and time and distance numerically~\cite{farr2014marginalisation,Thrane:2018qnx}.
Conventional samplers can also reuse the waveform when updating only extrinsic parameters~\cite{Yallup:2026nqc}.
RIFT~\cite{Pankow:2015cra,Lange:2018pyp} is built around Monte Carlo integration over the extrinsic parameters.
Cogwheel~\cite{Roulet:2022kot,Islam:2022afg,Roulet:2024hwz} marginalizes over extrinsic parameters by IS with an adaptive proposal built from the matched-filter time series of each detector.
Unchaining replaces such hand-crafted proposals with a pretrained network.

\section{Implementation}
\begin{table*}
\centering
\setlength{\tabcolsep}{6pt}
\caption{
Pretrained networks. 
For BBH, mass priors are uniform in the components, while for NSBH, chirp mass is log-uniform and mass ratio is uniform in components.
Spin tilts and inclination are uniform in cosine, the declination is uniform in sine, and all other parameters are uniform. Ranges marked with $^\dagger$ are tapered in training, i.e., the prior decays exponentially beyond the bounds. Phase and polarization are not modeled by the networks but reconstructed numerically. For the flows we list the number of flow steps, the hidden dimension, and the number of residual blocks per step. Square brackets give the number of parameters. All networks are trained on $2.5\times10^7$ waveforms with O3 noise spectra.}
\label{tab:networks}
\begin{tabular}{llll}
\toprule
 & BBH & Eccentric BBH & NSBH \\
\midrule
Waveform model & IMRPhenomXPHM & SEOBNRv6EPHM & IMRPhenomXPHM \\
Reference frequency & 20\,Hz & 10\,Hz & 20\,Hz \\
Data segment & 8\,s, $20$--$1810$\,Hz & 8\,s, $20$--$1810$\,Hz & 64\,s, $20$--$1792$\,Hz \\
\midrule
\emph{Intrinsic parameters} $\thint$ & & & \\
Component masses $m_1, m_2$ [$M_\odot$] & $[10, 120]^\dagger$ & $[10, 120]^\dagger$ & $m_1\in[2.5, 60]$, $m_2\in[1, 3.5]$ \\
Chirp mass $\mathcal{M}$ [$M_\odot$] & $[15, 150]^\dagger$ & $[15, 150]^\dagger$ & $[2.4, 10]$ \\
Mass ratio $q$ & $[0.125, 1]^\dagger$ & $[0.125, 1]^\dagger$ & $[0.05, 1]$ \\
Spin magnitudes $a_1, a_2$ & $[0, 0.99]$ & $[0, 0.99]$ & $[0, 0.99]$ \\
Spin tilts $\theta_1, \theta_2$ & $[0, \pi]$ & $[0, \pi]$ & $[0, \pi]$ \\
Spin azimuths $\phi_{12}, \phi_{JL}$ & $[0, 2\pi]$ & $[0, 2\pi]$ & $[0, 2\pi]$ \\
Inclination $\theta_{JN}$ & $[0, \pi]$ & $[0, \pi]$ & $[0, \pi]$ \\
Eccentricity $e$ & -- & $[0, 0.8]^\dagger$ & -- \\
Mean anomaly $\ell$ & -- & $[0, 2\pi]$ & -- \\
\addlinespace
\emph{Extrinsic parameters} $\thext$ & & & \\
Luminosity distance $d_L$ [Mpc] & $[10, 6000]^\dagger$ & $[10, 6000]^\dagger$ & $[50, 1000]$ \\
Right ascension $\alpha$ & $[0, 2\pi]$ & $[0, 2\pi]$ & $[0, 2\pi]$ \\
Declination $\delta$ & $[-\pi/2, \pi/2]$ & $[-\pi/2, \pi/2]$ & $[-\pi/2, \pi/2]$ \\
Coalescence time $t_c$ [s] & $[-0.1, 0.1]$ & $[-0.1, 0.1]$ & $[-0.1, 0.1]$ \\
Polarization $\psi$ & $[0, \pi]$ & $[0, \pi]$ & $[0, \pi]$ \\
Phase $\phi_c$ & $[0, 2\pi]$ & $[0, 2\pi]$ & $[0, 2\pi]$ \\
\midrule
Embedding network & \dingot, frozen [68\,M] & \dingot, frozen [68\,M] & Residual network [121\,M] \\
$\qint$ flow & 9D, $30\times512\times5$ [91\,M] & 11D, $30\times512\times5$ [91\,M] & 9D, $30\times1024\times5$ [413\,M] \\
$\qext$ flow & 4D, $8\times256\times3$ [4\,M] & 4D, $8\times256\times3$ [4\,M] & 4D, $8\times256\times3$ [5\,M] \\
Learning rate ($\qint$ / $\qext$) & $10^{-4}$ / $3\times10^{-5}$ & $10^{-4}$ / $3\times10^{-5}$ & $3\times10^{-5}$ / $3\times10^{-5}$ \\
Batch size ($\qint$ / $\qext$) & 16384 / 4096 & 16384 / 4096 & 4096 / 4096 \\
Epochs & 300 & 300 & 450 \\
\bottomrule
\end{tabular}
\end{table*}
 
\emph{Pretraining.}
We pretrain following standard \dingo practice (Tab.~\ref{tab:networks}).
We use an embedding network to compress the data followed by a neural spline flow~\cite{durkan2019neural} that estimates the posterior.
For the binary black hole (BBH) configurations, we use the transformer-based \dingot embedding network with frozen weights and only train the normalizing flows.
Neutron star--black holes (NSBH) require a longer signal duration than that of \dingot, so we train a new dense embedding network from scratch.
The extrinsic flow $\qext(\thext|d,\thint)$ additionally uses a dense residual network for the conditioning on $\thint$.
Following Refs.~\cite{Dax:2024mcn,Kofler:2025dux}, our networks operate on data in a multi-banded frequency domain~\cite{Vinciguerra:2017ngf,Morisaki:2021ngj} which is designed to compress the data without discarding signal information.

For the BBH networks, the priors follow Ref.~\cite{Kofler:2025dux}, except for a lower distance bound of $10$\,Mpc and a taper at the bounds.
The reduced distance bound accommodates the high signal-to-noise ratio injection.
The taper allows us to extend the prior at test time (Fig.~\ref{fig:prior_ext_init}a), which a sharp cutoff learned in pretraining would prevent.
Beyond each bound, the training priors on masses, distance, and eccentricity decay exponentially instead of directly dropping to zero.
The decay is cut off after three decay lengths, e.g., at $150\,M_\odot$ for the component masses and at $6600$\,Mpc for the distance.

\emph{Test-time training.}
TTT updates only the flows, so the embedding of $d_o$ is computed once.
Each round draws $N=10^4$ intrinsic samples with $M=1024$ extrinsic samples each.
By default, we then train $\qint$ for 200 steps on the replay buffer (batch size 1024, learning rate $10^{-6}$) and $\qext$ for 500 steps on the samples of the current round (batch size 4096, learning rate $10^{-6}$).
Each batch is drawn in proportion to the weights, with replacement, which accounts for the weights $\bar w_i$ in Eq.~\eqref{eq:loss}.
We use the Adam optimizer~\cite{Kingma:2014vow} and keep its state across rounds.

\emph{Final evaluation.}
The final results are generated with fresh samples from the optimized networks. 
As in past work~\cite{Dax:2022pxd,Kofler:2025dux}, we report the sample efficiency at $N=10^5$ samples.
To reduce the scatter between runs, we take the median over five blocks of $10^5$ samples.
Bayes factors compare the signal hypothesis with Gaussian noise.

\emph{Likelihood.}
We evaluate the likelihood on the multibanded frequency domain of the network input, with $(\phi_c,\psi)$ marginalized on a grid ($256\times128$ points by default).
TTT trains on this likelihood, and sample efficiencies refer to it by default, consistent with past work~\cite{Kofler:2025dux}.
They thus measure the accuracy of the networks rather than of the likelihood approximation.
When comparing with GWTC results (GW200115 and the O4b events in Fig.~\ref{fig:bulk_details}b), we remove both approximations.
We then evaluate the likelihood once more for each final sample, on the uniform frequency domain and at the drawn values of $(\phi_c,\psi)$, and reweight accordingly.
Sample efficiencies quoted for these comparisons refer to the reweighted samples.
The reweighting reduces the sample efficiency by about $5\%$ for a typical event.

\emph{Runtimes.}
We benchmark runtimes on one B200 GPU and 64 CPUs (Tab.~\ref{tab:timing}).
Waveforms are generated on the CPUs, while the GPU evaluates the extrinsic stage.
With the default grid for $(\phi_c,\psi)$, unchained IS with $M=1024$ adds only a few seconds to waveform generation.
The finer grid of the O4b analyses adds about 25 seconds per $10^4$ samples, which dominates for the fast waveform models.
In each TTT round, compiled training takes around 18 seconds for $\qint$ and 9 seconds for $\qext$.
Compilation has an upfront cost of 10--15 minutes. Without compilation, a round takes 20--30 seconds longer.

\begin{table}
\centering
\footnotesize
\setlength{\tabcolsep}{2.5pt}
\caption{
Runtimes for one TTT round with $N=10^4$, on one B200 GPU and 64 CPUs, in seconds.
We report the times for IS with $M=1$ (dominated by waveform generation) and with $M=1024$ extrinsic samples (unchained IS), compiled training of $\qint$ and $\qext$, and the full round with $M=1024$.}
\label{tab:timing}
\begin{tabular}{@{}llrrrrr@{}}
\toprule
 & & \multicolumn{2}{c}{IS, $M=$} & \multicolumn{2}{c}{Training} & \\
\cmidrule(lr){3-4}\cmidrule(lr){5-6}
Waveform model & Grid & 1 & 1024 & $\qint$ & $\qext$ & Round \\
\midrule
IMRPhenomXPHM (O3) & $256{\times}128$ & 4 & 8 & 18 & 9 & 35 \\
IMRPhenomXPHM (O4b) & $1024{\times}512$ & 9 & 31 & 19 & 9 & 60 \\
IMRPhenomPv2 (O4b) & $1024{\times}512$ & 2 & 31 & 18 & 8 & 59 \\
SEOBNRv5PHM (O4b) & $1024{\times}512$ & 35 & 37 & 19 & 9 & 66 \\
SEOBNRv6EPHM & $256{\times}128$ & 23 & 27 & 19 & 9 & 56 \\
\bottomrule
\end{tabular}
\end{table}
 
\section{Main experiments}
We here provide additional information on the experiments from the main text. Unless stated otherwise, we use the BBH network from Tab.~\ref{tab:networks} and the default inference settings from above.

\begin{figure*}
    \centering
    \hfill\panel{a}{\includegraphics{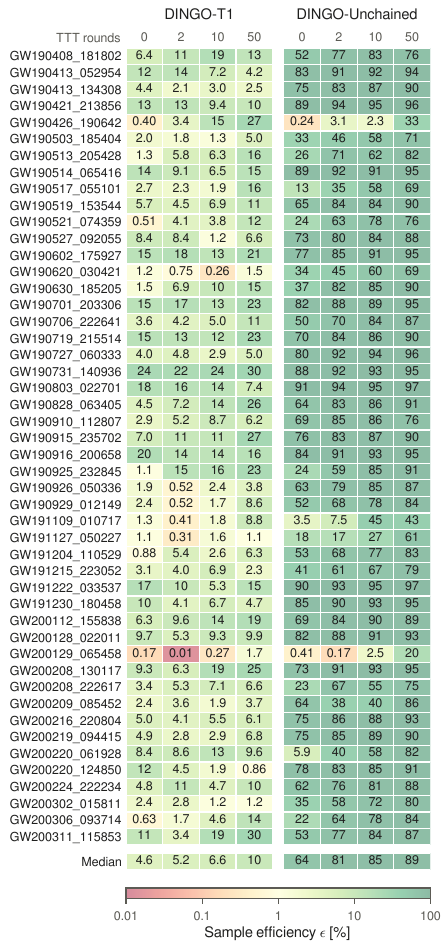}}\hfill
    \panel{b}{\includegraphics{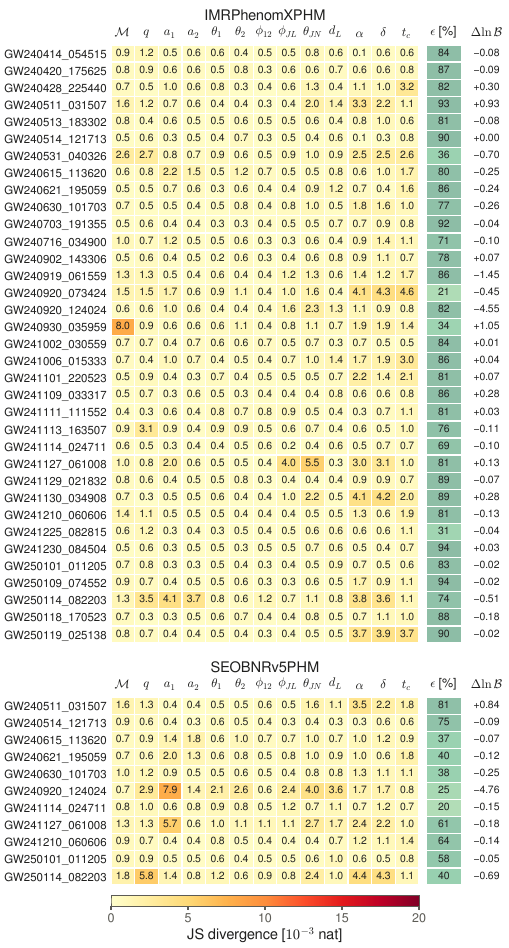}}\hfill\null
    \caption{
    Performance on catalogs of binary black hole mergers. 
    (a) Sample efficiencies for the O3 events from the \dingot main analysis, with 0/2/10/50 rounds of TTT. 
    (b) Comparison of \dingou results after 10 rounds of TTT with GWTC-5.0~\cite{LIGOScientific:2026wfs} in terms of Jensen--Shannon divergences (JSD) between one-dimensional marginals.
    Results for GW241127\_061008 with SEOBNRv5PHM are shown after 100 rounds, since the sample efficiency after 10 rounds was below 5\%.
    The last columns list the sample efficiency $\epsilon$ and the difference $\Delta\ln\mathcal{B}$ of the log Bayes factor to GWTC-5.0 (GWTC-5.0 uncertainties: $0.13$--$0.21$; \dingou uncertainties: below $0.01$).
    All quantities in (b) refer to the likelihood on the uniform frequency domain (see Implementation).
    }
    \label{fig:bulk_details}
\end{figure*}

\emph{O3 catalog.}
Fig.~\ref{fig:bulk_details}a lists the \dingou sample efficiencies for the O3 events from the main analysis.
Without TTT, \dingou exceeds 5\% efficiency (i.e., 5000 effective samples) on all events except GW190426, GW200129, and GW191109.
All three lie outside the training distribution, so low efficiency is plausible.
For GW190426, the mass posterior extends far outside the training prior (see also Fig.~\ref{fig:prior_ext_init}a).
GW200129 and GW191109 are both affected by glitches~\cite{KAGRA:2021vkt}, and GW200129 is additionally a candidate for eccentricity. 
These effects are not modeled by the pretrained networks.

\emph{O4b catalog.}
We consider the 35 events from GWTC-5.0~\cite{LIGOScientific:2026wfs} that are compatible with our prior bounds.
We use the same data, noise spectra, priors, and waveform settings as GWTC-5.0, but do not marginalize over the calibration uncertainty.
Phase and polarization are reconstructed on a grid of $1024\times512$ points.
Figure~\ref{fig:bulk_details}b shows the Jensen--Shannon divergences (JSD) of the one-dimensional marginals for IMRPhenomXPHM and SEOBNRv5PHM after 10 rounds of TTT.
For SEOBNRv5PHM, we only show the 11 events that GWTC-5.0 analyzes with bilby.
IMRPhenomPv2 has no counterpart in GWTC-5.0.
The mean JSD across events and parameters is $0.9\times10^{-3}$\,nat for IMRPhenomXPHM and $1.2\times10^{-3}$\,nat for SEOBNRv5PHM, and $91\%$ of the marginals are below the threshold of $2\times10^{-3}$\,nat~\cite{Romero-Shaw:2020owr}.
The largest value is $8\times10^{-3}$\,nat.

For a few events, the differences in the Bayes factor are larger than the statistical uncertainties.
As \dingou achieves consistently high efficiency, we attribute these deviations to remaining differences between the setups and not to inaccurate posteriors.
This is further supported by the observation that deviations in the Bayes factor are similar for the two waveform models (e.g., GW240511\_031507: $+0.93$ and $+0.84$; GW240920\_124024: $-4.55$ and $-4.76$; GW250114\_082203: $-0.51$ and $-0.69$).

\begin{figure}
    \centering
\includegraphics{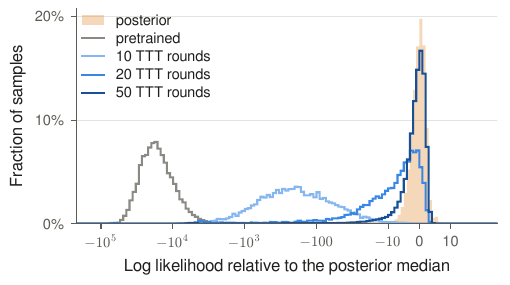}
    \caption{
    Log likelihood of the network samples for the simulated signal with signal-to-noise ratio 1000, before and after TTT, compared with its distribution over the posterior.
    The likelihood is marginalized over the extrinsic parameters.
    The horizontal axis is linear within $\pm10$ and logarithmic beyond.
    }
    \label{fig:high_snr_likelihood}
\end{figure}

\emph{High-SNR signal.}
We inject an IMRPhenomXPHM signal ($\mathcal{M}=25\,M_\odot$, $q=0.25$) with a strongly precessing spin configuration ($\chi_p=0.8$, $\chi_\mathrm{eff}\approx0$) into Gaussian noise with O3 noise spectra in the three-detector setup.
The luminosity distance of $18.9$\,Mpc is chosen such that the network signal-to-noise ratio is 1000.
We quantify the volume ratio of prior $\pi$ and a distribution $p$ via $\exp[-D_\mathrm{KL}(p\,\|\,\pi)]$, computed over the 13 sampled parameters.
The posterior occupies $10^{-35.2}$ of the prior volume, and the pretrained networks $10^{-15.8}$.
TTT tightens the network predictions to $10^{-30.0}$, $10^{-32.8}$, and $10^{-34.3}$ after 10, 20 and 50 TTT rounds, with efficiencies $0.01\%$, $16\%$, and $31\%$.
Figure~\ref{fig:high_snr_likelihood} shows how the likelihoods of the network samples approach those of the posterior.

To adapt to the extremely tight posterior, we reduce the TTT learning rates to $2\times10^{-7}$ to avoid overshooting the target.
We evaluate the likelihood on the uniform frequency domain and use a two-level grid for the phase/polarization marginalization.
For each sample, we evaluate the likelihood on $512\times256$ points and then subdivide the 512 cells with the highest likelihood into $16\times16$ sub-cells each.
This resolves the peak at an effective resolution of $8192\times4096$ points, at twice the cost of the coarse grid.

Evaluating the checkpoints saved during pretraining on this injection, the volume ratio between network prediction and prior is $10^{-13.8}$, $10^{-15.3}$ and $10^{-15.8}$ after 25, 100 and 300 epochs of pretraining. 
Clearly, longer pretraining alone would not cover the remaining 20 orders of magnitude.

\begin{figure}
    \centering
    \includegraphics{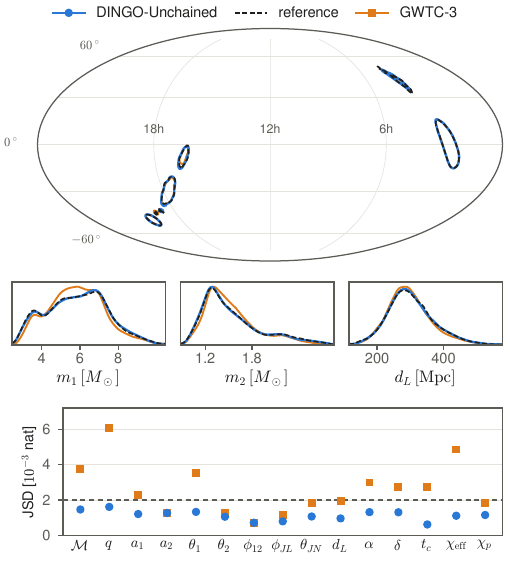}
    \caption{
    GW200115. 
    \dingou after five TTT rounds (blue) matches the reference posterior (black). We find slight deviations from the GWTC-3 result (orange).
    Top: 90\% credible sky regions. The secondary mode (left) has a probability of $0.23$ for \dingou, $0.23$ for the reference, and $0.18$ for GWTC-3.
    Middle: marginals of the source-frame component masses and the luminosity distance.
    Bottom: Jensen--Shannon divergence to the reference for all one-dimensional marginals. 
    The dashed line marks $2\times10^{-3}$\,nat.
    }
    \label{fig:nsbh_references}
\end{figure}

\emph{NSBH.}
We analyze GW200115 with the NSBH networks (Tab.~\ref{tab:networks}) and GWTC-3 priors and data setup~\cite{KAGRA:2021vkt}.
Relative to pretraining, this changes the distance prior to $\propto d_L^2$ on $[10, 10^4]$\,Mpc, restricts the chirp mass to the range of the event, and extends the frequency range to $20$--$2046$\,Hz.
To speed up inference, we use $M=256$, half the number of TTT steps per round with a learning rate of $2\times10^{-6}$, and compile training. A TTT round then takes roughly 40 seconds.
Five TTT rounds raise the sample efficiency from $0.07\%$ to $24\%$.
At this efficiency, 5000 effective samples can be produced in about two minutes, yielding a combined analysis time of less than six minutes (excluding data loading and compilation).

Our results mostly agree with GWTC-3, although with small deviations in the masses and the sky position (Fig.~\ref{fig:nsbh_references}).
In particular, \dingou assigns a probability of $0.23$ to the secondary sky mode, compared to $0.18$ in GWTC-3.
We also find slightly inconsistent Bayes factors (GWTC-3: $25.85\pm0.17$; \dingou: $\ln\mathcal{B}=25.530\pm0.003$).
These deviations are not explained by differences in the likelihood, such as the lack of calibration marginalization in our analysis.
We recompute the likelihood of the GWTC-3 samples with our code and reweight them with $\like_\text{\dingo}/\like_\text{GWTC-3}$.
This changes neither the marginals nor the evidence.

To investigate further, we build a reference based on both results.
We train an unconditional normalizing flow on the $2\times10^4$ GWTC-3 samples and on $3\times10^5$ weighted \dingou samples.
Based on 2000 held-out GWTC-3 samples, we verify that the flow does not overfit and that it covers the GWTC-3 posterior.
The flow thus combines both results and should not miss probability mass captured by either.
We use it as the proposal for IS with our likelihood and prior. With $5\times10^5$ samples, this yields $1.9\times10^4$ effective samples with Pareto smoothing.
This reference agrees with \dingou (Fig.~\ref{fig:nsbh_references}), with a mean JSD of $1.1\times10^{-3}$\,nat, a probability of $0.233\pm0.004$ for the secondary sky mode, and $\ln\mathcal{B}=25.54\pm0.02$.
A proposal trained on only the GWTC-3 samples has a lower efficiency but yields a consistent result, so the agreement does not stem from the \dingou samples in the proposal.

\emph{Eccentricity and glitch.}
We analyze GW200129 with SEOBNRv6EPHM in four configurations, with and without eccentricity, and with and without a glitch model.
The eccentric analyses use the eccentric BBH networks, with eccentricity and mean anomaly defined at $10$\,Hz.
The quasi-circular analyses use the BBH networks, which TTT adapts from IMRPhenomXPHM to SEOBNRv6EPHM with eccentricity $e=0$.
All analyses run for 50 TTT rounds, with the likelihood evaluated on the uniform frequency domain.
The glitch is modeled as a sine-Gaussian wavelet in the LIGO Livingston detector.
Its phase and amplitude are marginalized analytically, with a prior uniform in the signal-to-noise ratio of the wavelet on $[0, 20]$.
Frequency, time, and quality factor have uniform priors on $[20, 60]$\,Hz, $[-0.2, 0.2]$\,s around the trigger time, and $[3, 40]$, and are sampled by an additional flow (5 steps, hidden dimension 256, 2 residual blocks per step).
This flow is randomly initialized and trained in each round for 500 steps with a learning rate of $10^{-4}$.

Without eccentricity, the glitch model is favored with $\Delta\ln\mathcal{B}=+4.8$ and has a signal-to-noise ratio of $5.8$.
With eccentricity, the glitch model is no longer required ($\Delta\ln\mathcal{B}=-0.6$), and the signal-to-noise ratio of the wavelet drops to $3.0$.
Eccentricity is favored with $\Delta\ln\mathcal{B}=+15.0$ without the glitch model and $+9.6$ with it, at $e=0.30^{+0.08}_{-0.07}$.
The median of $\chi_p$ decreases from $0.58$ and $0.63$ for the quasi-circular analyses to $0.37$ and $0.36$.
The sample efficiencies are $9$--$25\%$.

\section{Additional experiments}

\begin{figure*}
    \centering
    \parbox[t]{0.49\textwidth}{\raggedright
        \panel{a}{\includegraphics{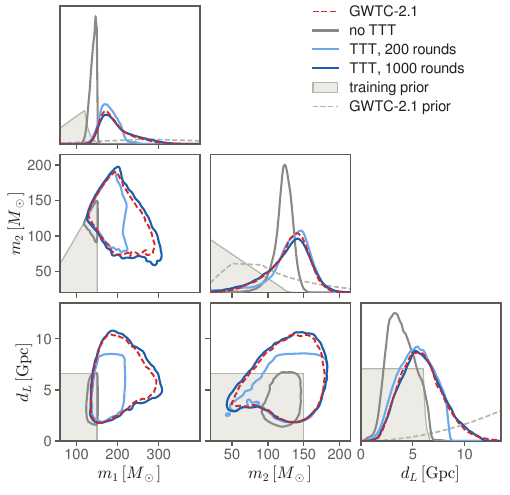}}}\hfill \parbox[t]{0.49\textwidth}{\raggedright
        \panel{b}{\includegraphics{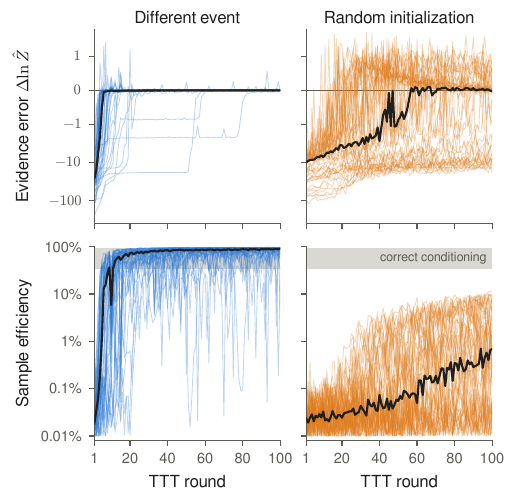}}}
    \caption{
    (a) Prior extension for GW190426\_190642. The GWTC-2.1 posterior (red dashed) extends beyond the training prior (gray). Without TTT, \dingou is confined to the training prior. With TTT under the extended prior, it converges to the GWTC-2.1 posterior. Contours show 90\% credible regions.
    (b) Evidence estimate (top) and sample efficiency (bottom) per TTT round for the 48 O3 events, with the median in black. Left: networks conditioned on the data of a different event. Right: randomly initialized networks. The evidence is shown relative to the correctly conditioned run of the same event, on an axis that is linear within $\pm1$\,nat and logarithmic outside. The gray band is the 5--95\% range of the efficiencies of the correctly conditioned runs.
    }
    \label{fig:prior_ext_init}
\end{figure*}

\emph{Prior extension.}
We use GW190426\_190642 as a case study for extending the prior at test time.
In GWTC-2.1~\cite{LIGOScientific:2021usb}, the detector-frame mass $m_1 = 185^{+85}_{-35}\,M_\odot$ exceeds our training prior ($m_1 \leq 120\,M_\odot$, extended to $150\,M_\odot$ with tapering).
Only $0.003\%$ of the GWTC-2.1 posterior mass lies within our primary prior bounds, and $5\%$ when the taper is included.
The distance bound of $6$\,Gpc excludes another $44\%$.
We therefore run TTT with the GWTC-2.1 prior, which is flat in the component masses up to $m_1 = 1000\,M_\odot$.
The extension relies on the taper.
In pretraining, the flow learns the exponential decay of the tapered prior, and $95\%$ of its initial samples for this event fall in the taper region.
Under the extended prior the target no longer decays there, so the weights increase toward the cutoff.
TTT thus shifts the flow outward.
Due to the tapered pretraining prior, the flow has learned no sharp edge for $m_1$.
Hence, part of its samples then falls beyond the cutoff, and the process repeats in the following rounds.
A sharp prior bound would instead leave only the few samples that leak past it, each with a very large weight.
\dingou converges to the GWTC-2.1 posterior (Fig.~\ref{fig:prior_ext_init}a), with a sample efficiency of $74\%$ and a log Bayes factor of $19.69$, compared to $19.81\pm0.11$ in GWTC-2.1.
This requires $10^6$ likelihood evaluations and adapted TTT settings.
We reduce the round size to a tenth of the samples ($10^3$) and of the training steps (20 for $\qint$, 50 for $\qext$), which yields more frequent updates.
In addition, we draw $20\%$ of the samples from the flow with a base distribution widened by a factor of $1.5$. This helps to explore the region beyond the current edge.
Extending the prior by a large margin with TTT is therefore not efficient for routine analyses. It is useful for small extensions, or as a fallback when no network with a suitable prior is available.

\emph{Mis-initialization.}
To test TTT dynamics, we provide the networks with incorrect data. For example, to analyze GW190408\_181802, the networks receive the data of GW190413\_052954, while the likelihood uses the correct data.
The initial proposal is then far from the posterior, in many cases without overlap, resulting in low efficiency and an underestimated evidence.
Nevertheless, TTT recovers the posterior at high efficiency and with evidences matching the reference results (Fig.~\ref{fig:prior_ext_init}b).
In contrast, randomly initialized networks fail.
This demonstrates that TTT leverages general posterior structure learned in pretraining, even if the initial proposal is off.
 
\end{document}